%% file: main.tex
\RequirePackage{iftex}
\ifPDFTeX
    \pdfoutput=1
\fi
\documentclass[11pt, a4paper, logo, copyright, nonumbering]{hku}
\usepackage{natbib}

\usepackage{booktabs}
\usepackage{amsfonts}
\usepackage{microtype}
\ifXeTeX
    \microtypesetup{tracking=false}
\fi
\usepackage{xcolor}
\usepackage{graphicx}
\usepackage{enumitem}
\usepackage{xspace}
\usepackage{array}
\usepackage{longtable}
\usepackage{multirow}
\usepackage{placeins}
\usepackage[capitalize,noabbrev]{cleveref}

\definecolor{citecolor}{HTML}{1976D2}
\hypersetup{
    colorlinks=true,
    linkcolor=citecolor,
    filecolor=magenta,
    urlcolor=cyan,
    citecolor=citecolor,
}

\crefname{section}{Sec.}{Secs.}
\Crefname{section}{Section}{Sections}
\crefname{table}{Tab.}{Tabs.}
\Crefname{table}{Table}{Tables}

\newcommand{\projectname}{\mbox{VitaKernels}\xspace}

\definecolor{deemph}{gray}{0.6}

\reportnumber{001}

\title{\centering VitaKernels: Unlocking Hidden Speedups in Scientific AI \\ via Agentic GPU Kernel Optimization}

\author[1,2,$*$]{Xinwu~Ye}
\author[3,4,$*$]{Ziyang~Cheng}
\author[5]{Yuqi~Guo}
\author[4]{Fan~Zhang}
\author[6]{Jielin~Feng}
\author[7]{\protect\\Hao~Li}
\author[2]{Yijingxiu~Lu}
\author[8]{Ziqi~Gao}
\author[4]{Yu~Li}
\author[2,$\dagger$]{He~Cao}
\author[1,$\dagger$]{Shenghua~Gao}

\affil[1]{HKU}
\affil[2]{AbIntelli}
\affil[3]{CUHK}
\affil[4]{IDEA}
\affil[5]{CAS}
\affil[6]{FDU}
\affil[7]{Alibaba}
\affil[8]{THU}

\authornote{$^{*}$Equal contribution \quad $^{\dagger}$Corresponding authors}

\input{sections/0_abstract}

\begin{document}

\maketitle

\input{sections/1_introduction}
\input{sections/4_data}
\input{sections/3_method}
\input{sections/5_experiment}
\input{sections/6_conclusion}

\clearpage
\bibliography{reference}
\bibliographystyle{apalike}

\input{sections/7_appendix}

\end{document}

%% file: sections/0_abstract.tex
\begin{abstract}
Artificial intelligence (AI) has enabled major scientific discoveries across disciplines, driven by billion-parameter domain models and large-scale, high-throughput inference pipelines.
However, existing acceleration efforts for scientific AI focus mainly on non-neural pipeline stages, such as homology search, or on model approximations, such as few-step flow maps, that alter the learned computation and risk accuracy trade-offs.
Model-intrinsic inference optimization, with GPU kernel optimization at its core, offers an AI-native, accuracy-preserving route to faster scientific computing, but has received limited systematic study.
Using life-science AI as a representative entry point, we introduce \projectname, a two-level GPU kernel benchmark derived from 54 curated models across six biological domains.
It comprises 72 source-faithful Level-2 module tasks (53 families) and 36 Level-1 atomic operations (33 families), all evaluated in an isolated harness against community implementations.
Across 864 evaluations of eight open-source kernel-design agents on NVIDIA H100 GPUs, every benchmark task is accelerated by at least one agent, with a median best speedup of $6.27\times$ (up to $58.30\times$) at Level~2 and $1.63\times$ (up to $17.75\times$) at Level~1.
Gains persist against \texttt{torch.compile} (median best Level-2 speedup of $4.42\times$ with CUDA Graphs), emerge under modest search budgets ($3.85\times$ mean effective Level-2 speedup within 0.5 million tokens per task), and simultaneously lower peak GPU memory on 54.3\% of passing Level-2 workload evaluations.
Across agents, we observe both strong complementarity (six of eight agents produce the fastest kernel on at least one Level-2 task) and a clear efficiency-versus-ceiling trade-off under matched token budgets, from rapid early gains in lightweight memory-guided loops to deeper scaling in search-intensive workflows.
Yet substantial headroom remains relative to theoretical NVIDIA H100 Speed-of-Light limits (a median $50.9\times$ away across Level~2), concentrated in scientific motifs such as geometric, tensor-interaction, and graph modules, where analyzing 240 search trajectories surfaces 16 recurring failure patterns spanning engineering friction and implementation bugs that guide next-generation kernel agents.
The benchmark and evaluation harness are available on \href{https://github.com/xinwuye/VitaKernels}{GitHub}.
\end{abstract}

%% file: sections/1_introduction.tex
\section{Introduction}
\label{sec:introduction}

Artificial intelligence (AI) is rapidly reshaping scientific discovery across disciplines, including physics, chemistry, biology, and mathematics.
Recent breakthroughs span distant corners of science, from a machine-verified Lean proof of the Riemann Hypothesis in mathematics \citep{alpoge2026riemann} to discovering over 160,000 hidden RNA virus species across 10,487 metatranscriptomes in biology \citep{hou2024lucaprot}.

Two converging computational trends now make neural inference efficiency a growing bottleneck in scientific AI.
First, scientific models are scaling rapidly across diverse, domain-specialized architectures: sequence and multi-modal foundation models now reach tens of billions of parameters (such as 98B ESM3 and 40B Evo~2; \citealp{esm3,evo2}), all-atom structure predictors combine multi-track pairformer and diffusion stacks (such as AlphaFold~3 and Boltz-1; \citealp{alphafold3,boltz1}), and even equivariant geometric networks have entered the billion-parameter regime, exemplified by Meta FAIR's 1.4B-parameter Universal Models for Atoms (UMA-medium, an equivariant Mixture of Linear Experts trained on 500 million 3D atomic structures; \citealp{wood2025uma}).
Second, scientific workflows now execute specialized domain models at massive throughput, both in atlas-scale screening (predicting 1.1 billion protein structures across 6.8 billion sequences and clustering 2.30 million non-singleton folds; \citealp{esmfold2_atlas2026,barriohernandez2023foldseek}) and in autonomous agentic discovery loops: for instance, autonomous Claude agents recently ran RFdiffusion \citep{rfdiffusion}, ProteinMPNN \citep{proteinmpnn}, AlphaFold \citep{jumper2021alphafold}, Boltz, and ESMFold \citep{esm2} using up to 12,500 NVIDIA H100 GPU-hours of cloud compute in 48-hour parallel runs to yield 354 wet-lab-validated protein binders across 14 targets \citep{claude2026binders}.

Despite these demands, most scientific AI acceleration efforts bypass model-intrinsic GPU execution, focusing either on non-neural pipeline stages such as homology search (ColabFold, \citealp{mirdita2022colabfold}; GPU MMseqs2, \citealp{kallenborn2025mmseqs2gpu}) or on approximate surrogates such as few-step all-atom flow maps (DeCAF, \citealp{scarpellini2026decaf}) that require retraining, alter the learned computation, and risk accuracy trade-offs.
In contrast, model-intrinsic inference optimization, anchored in GPU kernel optimization, is AI-native and accuracy-preserving, computing the exact same mathematical function under identical weights.
Outside isolated hand-engineered systems targeting a few flagship architectures \citep{cheng2022fastfold,song2023deepspeed4science,fu2023flashfftconv,zhu2024scalefold,bharadwaj2025openequivariance,celik2025esme,la2025megafold,lin2026foldcp}, however, scientific kernel optimization has received limited systematic study, and existing GPU kernel benchmarks \citep{ouyang2025kernelbench,li2025tritonbench,lin2026solexecbench} emphasize standard language and vision operators while leaving out scientific motifs prevalent in domain models, such as irregular graphs, equivariant geometry, tensor interactions, and multi-sequence or pairwise updates.

\begin{figure*}[p]
    \centering
    \includegraphics[width=\linewidth,height=0.825\textheight,keepaspectratio]{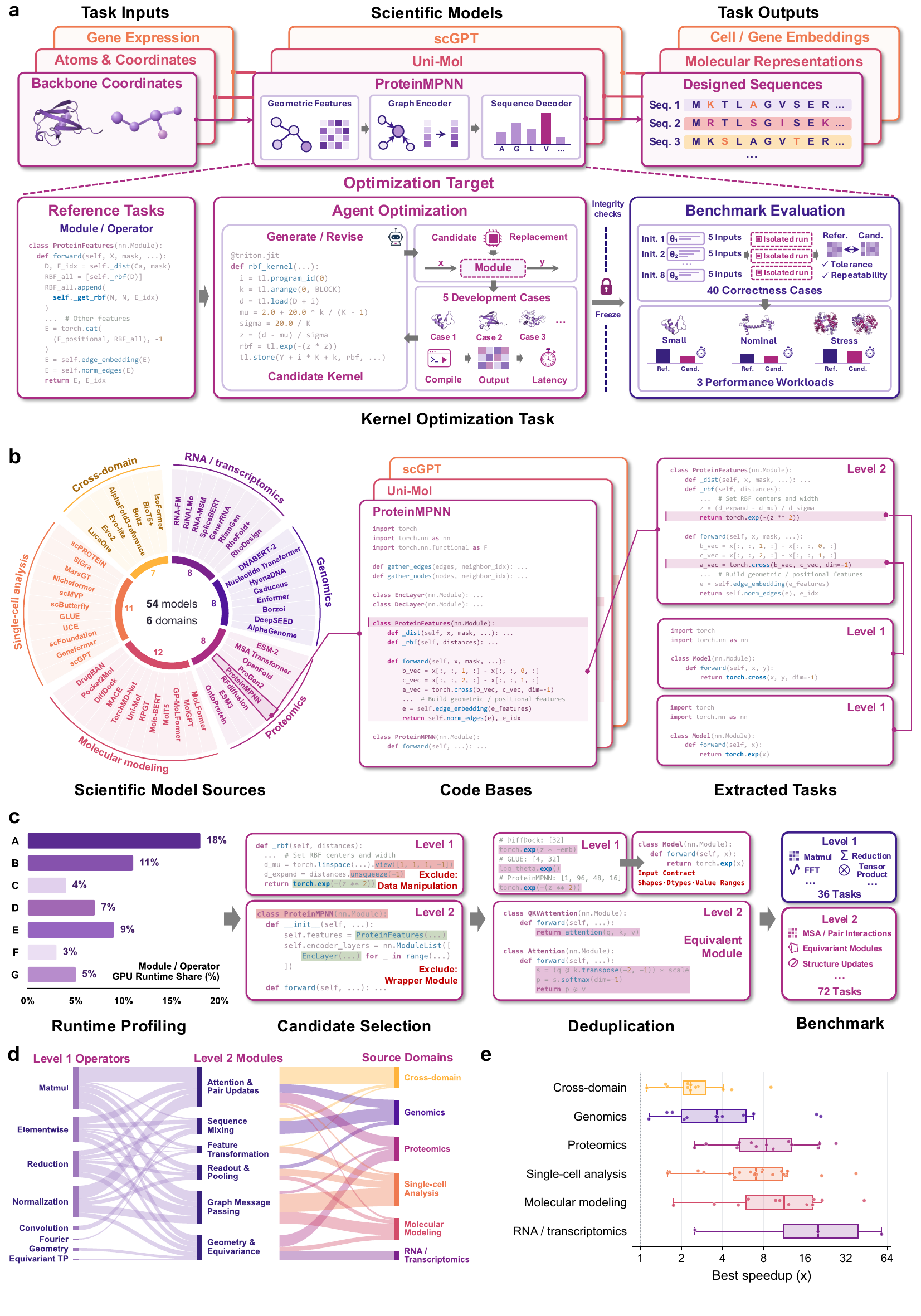}
    \captionsetup{font=footnotesize,skip=6pt}
    \caption{\textbf{Overview of \projectname.}
    \textbf{a}, End-to-end task and evaluation workflow (illustrated with ProteinMPNN \texttt{ProteinFeatures}, alongside Uni-Mol and scGPT): agents optimize extracted reference modules or operators against five development cases, followed by isolated verification across 40 hidden correctness cases (8 parameter initializations $\times$ 5 diverse inputs) and three performance workloads (Small, Nominal, Stress).
    \textbf{b}, Source-grounded hierarchy from 54 curated models across six biological domains to Level-2 modules and Level-1 atomic operations.
    \textbf{c}, Four-stage curation pipeline: CUDA runtime profiling, candidate selection, contract-preserving deduplication, and release of 36 Level-1 and 72 Level-2 tasks.
    \textbf{d}, Computational coverage linking Level-1 operators through Level-2 modules to the six source domains.
    \textbf{e}, Level-2 best correct speedup per task across biological domains relative to community implementations (dots: tasks; boxes and lines: interquartile ranges and medians).}
    \label{fig:benchmark}
\end{figure*}

To systematically study these optimization opportunities, we introduce \projectname, a source-grounded GPU kernel benchmark and isolated evaluation platform built using life-science AI as a high-diversity entry point (\Cref{fig:benchmark}).
Modern biological models span core computational motifs across scientific AI, including long-context sequence models, state-space recurrences, heterogeneous graphs, equivariant 3D geometry, pairwise attention, and diffusion.
The benchmark curates and verifies 54 complete upstream neural models across six biological domains, traces their GPU execution call trees, and applies contract-preserving deduplication to extract 72 Level-2 module tasks (53 families) and 36 Level-1 atomic operations (33 families), anchored against community implementations to avoid inflated speedups over unoptimized reference code.
Its isolated evaluation harness guards against common reward-hacking and timing pitfalls in GPU kernel benchmarking through network-free sandboxing, fault-calibrated hidden verification under source-grounded input contracts, and tamper-resistant native CUDA windowed timing.

Using this platform to evaluate eight open-source kernel-design agents on NVIDIA H100 GPUs reveals three key findings:
\begin{enumerate}[leftmargin=*]
    \item \textbf{Abundant, accessible speedups:} Across the eight evaluated agents, all 108 tasks achieve verified acceleration, with median task-best speedups of $6.27\times$ (up to $58.30\times$) on Level-2 modules and $1.63\times$ (up to $17.75\times$) on Level-1 operators. These gains persist against PyTorch's compiler (\texttt{torch.compile}; \citealp{paszke2019pytorch,ansel2024pytorch2}), with a median best Level-2 speedup of $4.42\times$ with CUDA Graphs. Moreover, strong gains emerge with modest search effort (reaching $3.85\times$ average Level-2 speedup within 0.5 million LLM tokens per task), and 54.3\% of passing Level-2 evaluations are simultaneously faster and lower in peak GPU memory.
    \item \textbf{Budget-dependent scaling and agent complementarity:} Under their official published search budgets (spanning over fortyfold in token spend), mean effective Level-2 speedups (defaulting to $1\times$ on failures) range from $1.31\times$ to $8.41\times$. Under matched cumulative token budgets, agent paradigms exhibit an efficiency-versus-ceiling trade-off: lightweight skill-memory loops reach $3.85\times$ within 0.5 million tokens per task before plateauing, whereas deeper search workflows scale up to $8.22\times$ at 50 million tokens. Moreover, six of the eight agents produce the fastest kernel on at least one Level-2 task, and combining all eight raises mean effective speedup to $9.41\times$.
    \item \textbf{Substantial room for further speedup and recurring error patterns:} Despite these gains, the fastest Level-2 kernels remain a median $50.9\times$ below theoretical NVIDIA H100 hardware limits (Speed-of-Light, SOL), with 30 Level-2 tasks (23 families) at least $100\times$ away, concentrated in geometric, tensor-interaction, and graph modules. Analyzing 240 agent search trajectories on these 30 tasks reveals 16 recurring error patterns across 89.6\% of runs, led by basic engineering issues (70.0\%) and implementation bugs (67.9\%).
\end{enumerate}

%% file: sections/4_data.tex
\section{The \projectname Benchmark}
\label{sec:benchmark}

\projectname grounds every benchmark task in real scientific model execution through a three-stage curation pipeline (\Cref{fig:benchmark}b,c): an upstream collection of 54 complete life-science neural networks, 72 Level-2 module tasks extracted from their GPU execution call trees, and 36 Level-1 atomic operations drawn directly from those Level-2 modules.

\subsection{Upstream Model Collection and Two-Level Task Derivation}
\label{sec:two-level}

To assemble the upstream model collection, we began with the five biological domains surveyed by \citet{guo2025biofm} (\emph{genomics}, \emph{RNA and transcriptomics}, \emph{proteomics}, \emph{drug discovery and molecular modeling}, and \emph{single-cell analysis}), supplemented representative releases in each domain, and added a sixth \emph{unified and cross-domain biology} category covering emerging multi-entity models.
Across all six domains, 61 candidate entries were screened prior to any kernel benchmarking for verifiable neural source code, an explicit released configuration, and a complete PyTorch forward pass.
For four models originally released in TensorFlow \citep{abadi2016tensorflow} or JAX \citep{bradbury2018jax}, namely Enformer \citep{enformer}, Borzoi \citep{borzoi}, AlphaGenome \citep{alphagenome}, and AlphaFold~3 \citep{alphafold3}, we adopted established PyTorch parity implementations.
Excluding three entries without usable official code, two cross-domain duplicates, and two entries without a single canonical PyTorch architecture yields 54 complete models (8 genomics, 8 RNA and transcriptomics, 8 proteomics, 12 drug discovery and molecular modeling, 11 single-cell analysis, and 7 cross-domain biology; full screening protocol in \Cref{app:inclusion}).
Each standalone model strips non-neural pipeline stages (file parsing, multiple sequence alignment (MSA) retrieval, tokenization, checkpoint I/O, and physical simulation) while preserving the deterministic neural computation graph, and passes CUDA determinism, architectural fidelity, and upstream numerical parity checks (\Cref{app:audits}).

\paragraph{Level-2 modular track (72 tasks, 53 families).}
Profiling GPU module call trees across all 54 models isolates non-overlapping module boundaries that capture coherent multi-operator computation while remaining independently evaluable, selecting modules accounting for at least 5\% of inclusive CUDA runtime and descending past thin wrapper layers or single dominant children (\Cref{app:level2}, \Cref{fig:app-level2-module-selection}).
Contract-preserving deduplication and domain review remove generic wrappers while retaining domain-defining blocks such as MSA attention, triangle and pair updates, graph message passing, equivariant convolutions, coordinate neighborhood builders, long convolutions, and state-space mixers.
This yields 53 module families and 72 distinct Level-2 tasks across 32 parent models, retaining separate tasks when call-site channel widths, sequence lengths, or attention modes differ materially.
Each extracted module is verified for numerical parity against its source model (\Cref{app:level2}).

\paragraph{Level-1 atomic track (36 tasks, 33 families).}
Level-1 tasks are extracted from runtime traces of the 72 Level-2 modules (\Cref{fig:benchmark}d).
Filtering removes non-compute operations (such as tensor copies, memory allocations, and shape-only views), and runtime- and compute-based curation consolidates the remaining operators into 33 operation families and 36 tasks, splitting a family only when variants differ in mathematical formulation or output structure (\Cref{app:level1}).

\subsection{Computational Taxonomy and Community Implementations}
\label{sec:taxonomy-overlay}

All 53 Level-2 families (72 tasks) are annotated across nine overlapping computational motifs: \emph{Normalization} (29 families), \emph{Feedforward Networks} (28), \emph{Attention} (23), \emph{Graph Message Passing} (15), \emph{Geometric Operations} (13), \emph{Tensor Interactions} (11), \emph{Convolution} (4), \emph{Pooling} (4), and \emph{State Space Recurrence} (1), partitioning the suite into 30 mutually exclusive motif combinations (\Cref{app:l2-taxonomy}).
On 17 Level-2 tasks (10 families) whose upstream implementations rely on external library calls, the agent-facing reference exposes the computation as explicit PyTorch operations, while all primary speedups are measured against \emph{community implementations} under identical inputs, parameters, and hardware (full task list, validation details, and comparisons with explicit-PyTorch implementations appear in \Cref{app:overlay}).

%% file: sections/3_method.tex
\section{Evaluation Methodology}
\label{sec:method}

To prevent evaluation pitfalls documented in recent GPU kernel benchmarks (such as shape memorization, \citealp{zhang2026kernelbenchverified}; warm-up caching, \citealp{li2025cudal1}; reference leakage, \citealp{liu2026drkernel}; asynchronous side-stream work, \citealp{ouyang2025kernelbench} and \citealp{li2025cudal1}; timer tampering, \citealp{zeng2026verifier}; sub-millisecond timing noise, \citealp{lange2025robust} and \citealp{lin2026solexecbench}; and loose global tolerances, \citealp{wang2026tolerance}), both tracks share a unified, isolated evaluation harness (\Cref{fig:benchmark}a; full systems specification in \Cref{app:infra}).

\subsection{Correctness Verification}
\label{sec:contracts-tolerances}

Because scientific modules require structurally valid inputs beyond arbitrary random tensors, each task defines a source-grounded \emph{input contract} specifying valid data types, which dimensions are fixed by the model architecture and which vary across test cases (such as batch size, sequence length, or graph size), and structural constraints across inputs (matching mask lengths, valid graph indices, and distances derived from 3D coordinates).
Each task uses a fixed, seed-disjoint 48-case split: five public development cases visible during search (with the first also providing latency feedback), 40 hidden correctness cases spanning eight independent parameter initializations $\times$ five diverse inputs each, and three hidden performance workloads (Small, Nominal, Stress).
Candidates must pass all 40 hidden correctness cases, repeated-forward determinism checks, and per-workload output checks to qualify for a speedup score.
Floating-point outputs are verified recursively via
\begin{equation}
    |\widehat{y} - y| \leq a_{\tau,d} + r_{\tau,d}|y|,
    \label{eq:main-tol}
\end{equation}
with task- and dtype-specific tolerances $(a_{\tau,d}, r_{\tau,d})$ calibrated empirically on GPU from eager execution, compiled or traced execution, and repeated unmodified replays, and verified to reject all applicable synthetic faults across nine fault classes (\Cref{app:infra-contracts}).

\subsection{Sandboxed Execution and Native Windowed Timing}
\label{sec:isolation-timing}

Both agent search and final evaluation run in isolated operating-system sandboxes without network access or visibility into hidden test cases.
Once search concludes, each submitted implementation is cryptographically sealed and evaluated in a fresh process isolated from the reference implementation and verifier.
Latency is measured via a native C++ CUDA Runtime timer that candidate Python code cannot intercept or monkey-patch.
Because many scientific modules execute in under a millisecond where single-forward timing is noisy, each timed window batches $K$ consecutive fresh-input forwards to reach roughly 10~ms while capping memory and evaluation overhead at 32 forwards:
\begin{equation}
    K = \min\!\left(32, \max\!\left(1, \left\lceil \frac{10\ \mathrm{ms}}{\widetilde{t}_{\mathrm{ref}}} \right\rceil\right)\right),
    \label{eq:main-window}
\end{equation}
where $\widetilde{t}_{\mathrm{ref}}$ is median reference forward latency, and window elapsed time is normalized by $K$.
Reference and candidate windows execute in balanced paired order over identical fresh inputs (10 to 100 timed windows depending on workload cost), interleaved with three hidden output-verification windows that detect warm-up caching, delayed writes, and unjoined side streams without perturbing measured latency.
End-to-end validation confirms that this isolation boundary blocks adversarial timing and leakage exploits while yielding a geometric-mean self-speedup of $0.988\times$ when unmodified Level-2 references are evaluated against themselves (range $0.957\times$ to $1.029\times$, compared with $0.467\times$ to $5.125\times$ before window calibration; \Cref{app:infra-isolation}).
Task speedup is the geometric mean of the three workload mean-latency ratios.

\subsection{Experimental Protocol}
\label{sec:agents-metrics}

We evaluate eight open-source kernel-design agents spanning coding-agent iterative search, beam search, skill-memory loops, Monte Carlo tree search (MCTS), world-model search, profiler-guided coder/judge loops, and multi-worker composition: \textbf{AutoKernel} (\citealp{jaber2026autokernel}; an instruction-driven workflow executed inside the Codex CLI), \textbf{AutoComp} \citep{hong2025autocomp}, \textbf{KernelMem} (KernelSkill; \citealp{sun2026kernelskill}), \textbf{AdaExplore} \citep{du2026adaexplore}, \textbf{K-Search} \citep{cao2026ksearch}, \textbf{CudaForge} \citep{zhang2025cudaforge}, \textbf{StitchCUDA} \citep{li2026stitchcuda}, and \textbf{KernelAgent} \citep{cheng2026kernelagent}.
All evaluations execute on NVIDIA H100 80GB HBM3 GPUs (PyTorch 2.3.1, CUDA 12.1) in isolated per-task environments backed by a shared DeepSeek-V4-Flash backend (\citealp{deepseek2026v4}; 1M-token context window, high reasoning effort).
We characterize each agent's out-of-the-box behavior under its official published search budget (\Cref{app:level2-agent-protocol}, \Cref{tab:level2-agent-budgets}), as the eight frameworks parameterize search effort in non-comparable units (such as interactive sessions, beam-search iterations, MCTS steps, or multi-worker rounds), and use matched cumulative token budgets to evaluate scaling across paradigms on equal footing.
Alongside raw passing speedups and explicit outcome breakdowns, we summarize overall utility via \emph{effective speedup}:
\begin{equation}
    s_{\mathrm{eff}} =
    \begin{cases}
        \max(1, s) & \text{if the candidate passes all 40 correctness and integrity checks}, \\
        1 & \text{otherwise,}
    \end{cases}
    \label{eq:effective-speedup}
\end{equation}
reflecting deployment fallback to the unmodified reference ($1\times$) whenever a candidate fails or regresses.

%% file: sections/5_experiment.tex
\section{Experimental Results}
\label{sec:experiments}

We evaluate all eight agents across the 108 benchmark tasks (36 at Level~1 and 72 at Level~2), reporting speedups against community implementations (comparisons with explicit-PyTorch implementations appear in \Cref{app:overlay}).
Below, we examine task-level speedups and memory impact (\Cref{sec:results-overview}), agent operating profiles, cost scaling, and complementarity (\Cref{sec:results-agents}), and remaining hardware headroom and search errors (\Cref{sec:results-diagnostics}).

\subsection{Task-Level Optimization Gains}
\label{sec:results-overview}

\begin{figure*}[p]
    \centering
    \includegraphics[width=\linewidth]{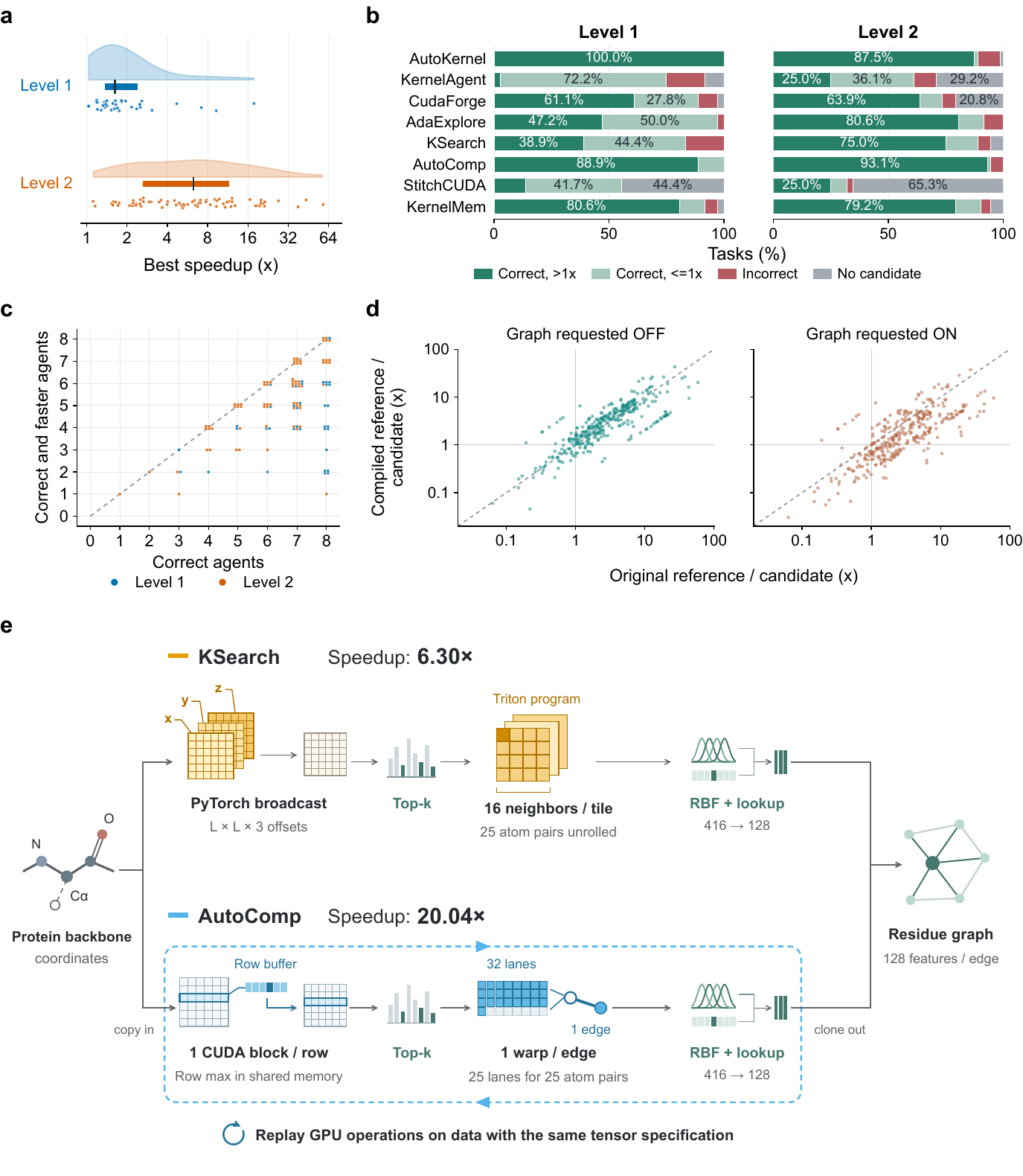}
    \captionsetup{font=small}
    \caption{\textbf{Optimization outcomes across \projectname.}
    \textbf{a}, Best correct speedup per task (36 Level~1 and 72 Level~2; dots show individual tasks; bars and ticks show IQRs and medians).
    \textbf{b}, Per-agent outcome fractions at Level~1 and Level~2.
    \textbf{c}, Correct versus correct-and-faster agent counts per task.
    \textbf{d}, Level-2 candidate speedups against the community implementation versus against a \texttt{torch.compile} reference without CUDA Graphs (350 candidates across 56 tasks) or with CUDA Graphs enabled (354 candidates across 55 tasks). Dashed diagonals in \textbf{c,d} denote equality.
    \textbf{e}, Structural comparison of ProteinMPNN \texttt{ProteinFeatures} implementations from K-Search ($6.30\times$) and AutoComp ($20.04\times$, end-to-end forward speedups).
    All speedups are three-workload geometric means relative to community implementations.}
    \label{fig:results-overview}
\end{figure*}

\paragraph{Broad multi-fold speedups across Level-2 modules and biological domains.}
For every task at both levels, at least one agent produces a correct, faster kernel (\Cref{fig:results-overview}a; further details in \Cref{fig:supp-task-distributions,fig:supp-task-results,fig:supp-task-agent-workload-spread,fig:supp-candidate-outcomes,fig:supp-candidate-workloads}).
Level-1 atomic operations achieve task-best speedups from $1.03\times$ to $17.75\times$ with a median of $1.63\times$ (interquartile range, IQR, $1.36\times$ to $2.46\times$; geometric mean $1.95\times$), with 30.6\% reaching at least $2\times$ and 8.3\% reaching at least $5\times$.
Level-2 modules achieve larger gains: task-best speedups span $1.12\times$ to $58.30\times$ with a median of $6.27\times$ (IQR $2.57\times$ to $11.84\times$; geometric mean $6.05\times$), with 63 of 72 tasks (87.5\%) reaching at least $2\times$, 42 (58.3\%) reaching at least $5\times$, and 22 (30.6\%) reaching at least $10\times$.
Every biological domain shows multi-fold Level-2 gains (\Cref{fig:benchmark}e), led by RNA/transcriptomics (median $19.97\times$, maximum $58.30\times$), molecular modeling ($11.33\times$), proteomics ($8.38\times$), and single-cell analysis ($6.99\times$), followed by genomics ($3.62\times$) and cross-domain modules ($2.34\times$).
Many Level-1 operators already invoke mature vendor libraries such as cuBLAS and cuDNN, so only 62.7\% of correct Level-1 implementations (156 of 249) outperform the reference, placing most Level-1 tasks below the diagonal in \Cref{fig:results-overview}c.
In contrast, Level-2 modules compose sequences of short geometric, graph, masking, and normalization operations that incur repeated kernel launches and intermediate-tensor materialization in eager PyTorch, and 85.2\% of correct Level-2 implementations (381 of 447) accelerate the module.

\paragraph{Speedups persist over compiled baselines.}
Under \texttt{torch.compile}, 56 of 72 Level-2 references compile and pass verification without CUDA Graphs (covering 350 correct agent implementations) and 55 of 72 do so with CUDA Graphs enabled (covering 354 implementations; \Cref{fig:results-overview}d, with further details in \Cref{fig:supp-compiled-task-results} and \Cref{app:supp-compiled}).
Without CUDA Graphs, agent implementations outperform the compiled reference on 85.1\% of candidates (298 of 350, median $2.87\times$) and accelerate 55 of 56 tasks, with the fastest agent per task achieving a median speedup of $6.82\times$ across the 56 tasks.
With CUDA Graphs enabled, gains hold on 65.3\% of candidates (231 of 354, median $1.60\times$) and 51 of 55 tasks, with the fastest agent per task reaching a median speedup of $4.42\times$ across the 55 tasks.
On Level~1, compiling both candidate and reference under the same \texttt{torch.compile} mode puts candidate medians near parity ($0.99\times$ without and $1.01\times$ with CUDA Graphs; \Cref{fig:supp-compiled-task-results}e), indicating that gains over compiled baselines arise primarily on multi-operator modules.

\paragraph{Acceleration frequently reduces peak GPU memory.}
Paired peak GPU memory profiling across all correct implementations and performance workloads (\Cref{fig:supp-memory-overview}; \Cref{app:supp-memory}) shows that speedups rarely inflate memory.
On Level-2 workloads, 65.7\% of evaluations reduce peak GPU memory (median ratio 0.913), 54.3\% are simultaneously faster and lower in memory, and 43.0\% halve peak memory, with only 3.5\% reaching $2\times$.
Because fusing consecutive module steps keeps short-lived intermediates (such as pairwise distance matrices, edge features, and RBF expansions) on chip instead of materializing them as separate global-memory tensors, latency and peak memory reductions arise from the same optimization mechanism, expanding headroom for memory-limited long-sequence and full-atom scientific inference.

\paragraph{Case study: ProteinMPNN \texttt{ProteinFeatures}.}
In ProteinMPNN \citep{proteinmpnn}, \texttt{ProteinFeatures} transforms backbone coordinates into residue-graph edge features via pairwise $C_\alpha$ distances, top-$k$ neighbor search, 25-atom-pair radial basis function (RBF) expansion, and linear projection (\Cref{fig:results-overview}e).
K-Search keeps PyTorch broadcasting and top-$k$, replacing only the RBF loop with a tiled Triton kernel \citep{tillet2019triton} for a $6.30\times$ end-to-end forward speedup.
AutoComp fuses the pipeline into CUDA kernels (one block per residue row in shared memory and one 32-lane warp per edge computing all 25 atom pairs with RBF lookup) plus CUDA Graph replay, reaching a $20.04\times$ end-to-end speedup.
This contrast illustrates why optimizing a single hot sub-operator quickly hits Amdahl limits imposed by surrounding PyTorch broadcasting and top-$k$ boundaries, whereas order-of-magnitude module speedups require fusing across stages to eliminate intermediate tensor traffic.

\begin{figure*}[t]
    \centering
    \includegraphics[width=\linewidth]{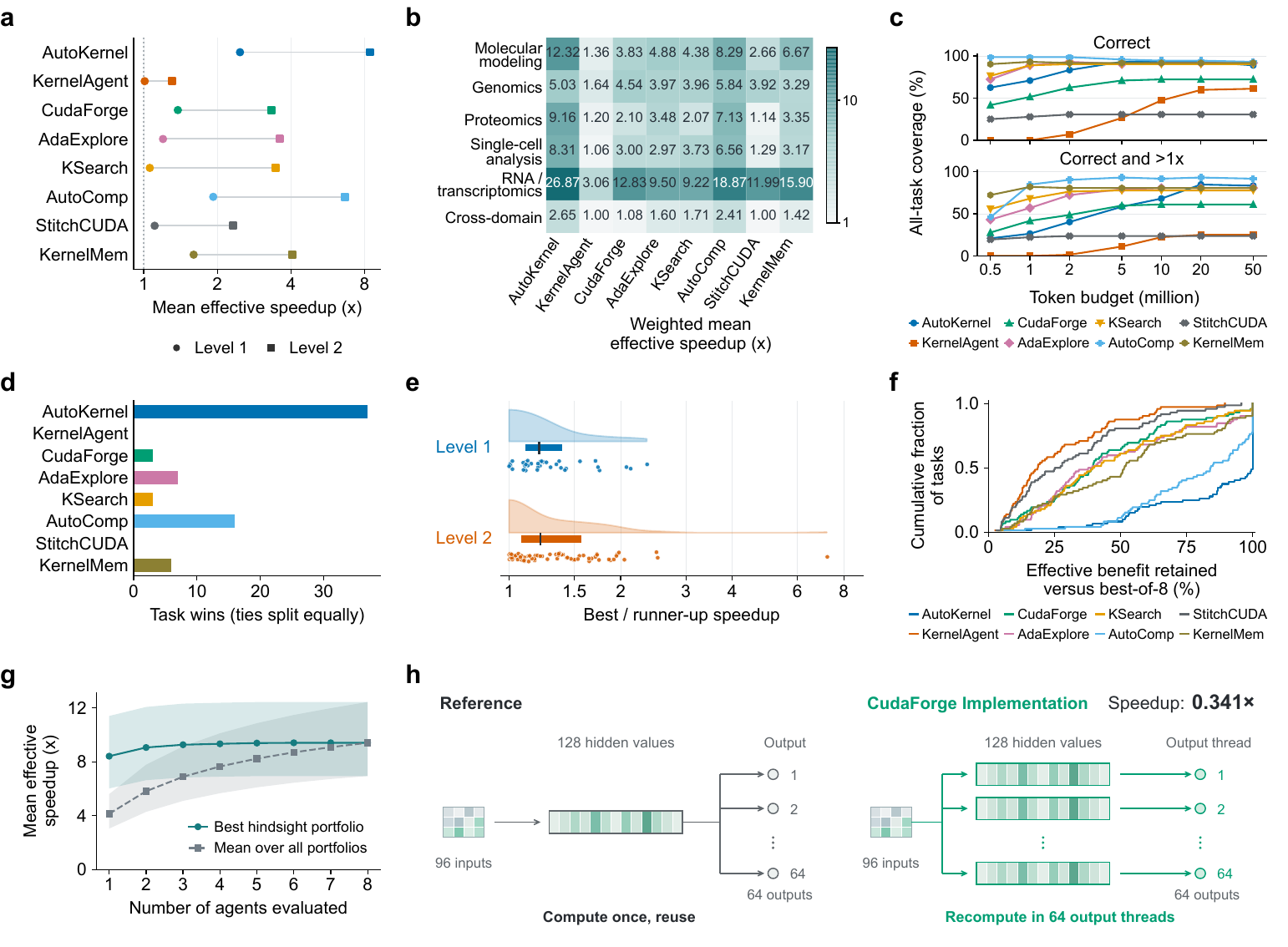}
    \captionsetup{font=small}
    \caption{\textbf{Optimization profiles of kernel-design agents.}
    \textbf{a}, Mean effective speedup across 36 Level-1 and 72 Level-2 tasks under each agent's official published search budget.
    \textbf{b}, Weighted Level-2 domain means.
    \textbf{c}, Retrospective Level-2 correctness and accelerating ($>1\times$) coverage across cumulative token budgets.
    \textbf{d}, Level-2 fastest-correct wins (ties split equally).
    \textbf{e}, Best-to-runner-up correct speedup ratios (36 Level-1 and 71 Level-2 tasks with at least two passing agents).
    \textbf{f}, Level-2 cumulative distribution function (CDF) of effective speedup as a share of per-task best-of-eight.
    \textbf{g}, Best and mean Level-2 portfolio speedup across subset sizes 1 to 8 (95\% bands from 10,000 resamples of 53 families).
    \textbf{h}, RhoFold \texttt{RefineNet}: CudaForge recomputes 128 hidden activations per output thread across 64 threads, slowing the forward pass to $0.341\times$.
    All speedups are measured relative to community implementations.}
    \label{fig:agent-analysis}
\end{figure*}

\subsection{Agent Optimization Profiles}
\label{sec:results-agents}

\paragraph{Operating profiles under published search budgets.}
Under their official published search budgets, the eight agents exhibit distinct operating profiles in speedup, reliability, and domain coverage (\Cref{fig:agent-analysis}a; further details in \Cref{fig:supp-level1-wins-domains}e,f, \Cref{fig:supp-agent-outcomes-means}, and \Cref{fig:supp-pairwise-agents}).
In its high-budget coding-agent workflow, \textbf{AutoKernel} reaches a mean effective speedup of $2.48\times$ at Level~1 (accelerating all 36 tasks, fastest on 29) and $8.41\times$ at Level~2 (88.9\% correct, 87.5\% accelerating, fastest on 37; \Cref{fig:agent-analysis}d), with its largest weighted domain gains in RNA/transcriptomics ($26.87\times$) and molecular modeling ($12.32\times$; \Cref{fig:agent-analysis}b).
Under its beam-search workflow, \textbf{AutoComp} achieves $1.92\times$ at Level~1 and $6.65\times$ at Level~2 (fastest on 16 tasks), standing out for Level-2 reliability (94.4\% correct and 93.1\% accelerating) and genomics acceleration ($5.84\times$).
Four lower-budget search frameworks also deliver consistent multi-fold Level-2 acceleration and task-fastest kernels on subsets of modules: \textbf{KernelMem} ($1.60\times$ at Level~1 and $4.04\times$ at Level~2, 90.3\% correct, fastest on 6), \textbf{AdaExplore} ($3.59\times$, 91.7\% correct, fastest on 7), \textbf{K-Search} ($3.47\times$, 88.9\% correct, fastest on 3), and \textbf{CudaForge} ($3.32\times$, 73.6\% correct, fastest on 3).
The remaining two frameworks illustrate two distinct failure bottlenecks (\Cref{fig:results-overview}b): \textbf{StitchCUDA} ($2.33\times$ at Level~2) produces no valid candidate on 65.3\% of Level-2 tasks, whereas \textbf{KernelAgent} ($1.31\times$ at Level~2 and $1.01\times$ at Level~1) frequently emits correct implementations that do not accelerate the reference.
Because these official configurations express search effort in non-comparable units and span over fortyfold in token consumption, these outcomes characterize each framework's out-of-the-box operating regime instead of a controlled ranking, motivating direct evaluation under matched cumulative token budgets.

\paragraph{Early gains and deeper scaling under matched token budgets.}
Under each agent's published search budget, mean Level-2 token spend varies over fortyfold, from 0.66 million (M) tokens per task for StitchCUDA and 0.73M for KernelMem to 21.8M for AutoComp and 28.9M for AutoKernel (\Cref{fig:supp-token-effort,fig:supp-token-matrix}).
Under retrospective equal token budgets from 0.5M to 50M cumulative tokens per task (\Cref{fig:agent-analysis}c; further details in \Cref{app:supp-token-budget}, \Cref{tab:token-budget-l2}, \Cref{fig:supp-token-matrix}e,f, \Cref{fig:supp-budget-benefit-ranks}, and \Cref{fig:supp-budget-pair-outcomes}), KernelMem reaches 90.3\% correctness, 72.2\% acceleration, and $3.85\times$ mean effective speedup within \textbf{0.5 million tokens per task} ($4.12\times$ at 2M), while AutoComp reaches $3.78\times$ (90.3\% accelerating) and K-Search reaches $3.44\times$ by 2M.
AutoKernel starts more slowly ($1.05\times$ at 0.5M) as its Codex agent inspects the environment and profiles the baseline before generating optimized kernels, then scales from $3.91\times$ at 10M to $6.87\times$ at 20M and $8.22\times$ at 50M, whereas AutoComp levels off around $6.50\times$ to $6.60\times$ across 20M to 50M, and KernelAgent averages 11.2M tokens per task yet reaches only $1.31\times$.
Together, these curves highlight two takeaways. First, higher token spend does not by itself guarantee acceleration, as KernelAgent consumes an order of magnitude more tokens than KernelMem while achieving far lower speedup. Second, agent designs face an efficiency-versus-ceiling trade-off: lightweight skill-memory loops such as KernelMem capture the fastest early gains under tight budgets but plateau quickly, whereas deeper profiling and search workflows such as AutoKernel and AutoComp start more slowly but convert larger token budgets into substantially stronger kernel rewrites.

\paragraph{Complementarity across agents.}
Across Level~2, winning kernels beat the runner-up by a median $1.21\times$ (exceeding $1.5\times$ on 21 of 71 tasks with at least two correct agents, up to $7.22\times$; \Cref{fig:agent-analysis}e), and AutoKernel retains at least 80\% of the best-of-eight speedup on 53 of 72 tasks (73.6\%, versus 55.6\% for AutoComp and 23.6\% for KernelMem; \Cref{fig:agent-analysis}f).
Combining complementary agents raises Level-2 mean effective speedup from $8.41\times$ for any single agent to $9.06\times$ for the best pair and $9.41\times$ across all eight agents (\Cref{fig:agent-analysis}g; further details in \Cref{fig:supp-coverage-complementarity}).
Such divergence reflects wide differences in GPU parallelization quality even among correct implementations: on RhoFold \texttt{RefineNet} (\citealp{rhofold}; \Cref{fig:agent-analysis}h), AutoComp and AutoKernel accelerate the module to $2.51\times$ and $2.34\times$, whereas CudaForge passes verification yet recomputes the shared 128-element hidden vector inside each of 64 output threads, multiplying work $64\times$ and slowing execution to $0.341\times$.

\begin{figure*}[p]
    \centering
    \includegraphics[width=0.96\linewidth]{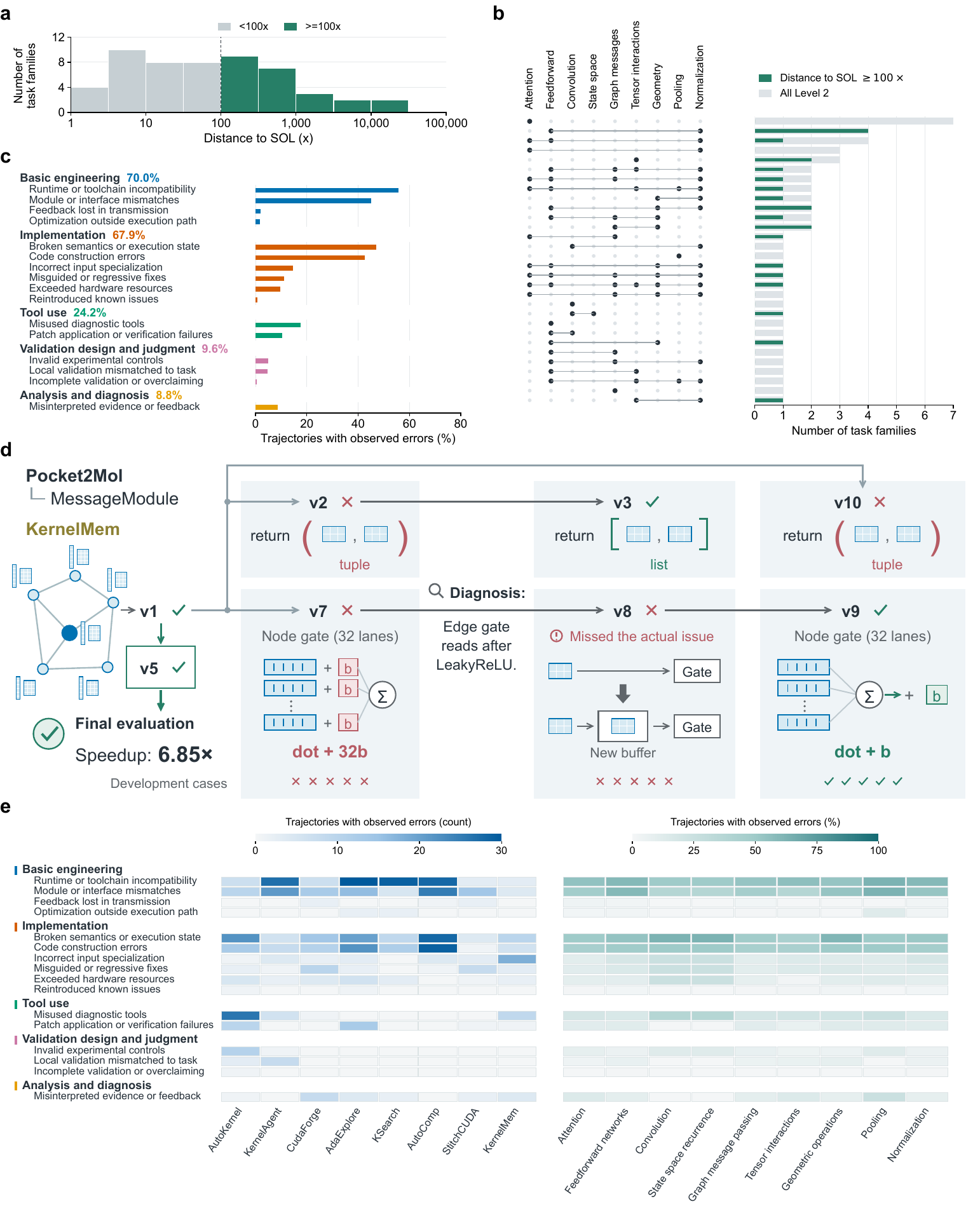}
    \captionsetup{font=footnotesize}
    \caption{\textbf{Diagnosing optimization bottlenecks in Level-2 modules.}
    \textbf{a}, Level-2 family Distance to H100 SOL, where the $100\times$ threshold selects 30 tasks across 23 of 53 families.
    \textbf{b}, Selected versus total families across all 30 mutually exclusive computational combinations.
    \textbf{c}, Prevalence of 16 observed error patterns across all 240 analyzed trajectories (30 selected tasks $\times$ 8 agents; bold group shares are unions).
    \textbf{d}, Pocket2Mol \texttt{MessageModule} search trajectory by KernelMem. Candidate versions v2 and v10 violate the list-versus-tuple return type, and version v7 introduces a $32\times$ warp-lane bias bug (\texttt{dot + 32b}) misdiagnosed in v8 before v9 repairs it, while earlier version v5 passes final evaluation with a $6.85\times$ speedup.
    \textbf{e}, Error recurrence by agent (counts out of 30) and overlapping computational category (percentages).
    Timings are measured against community implementations with recorded validation caveats retained.}
    \label{fig:optimization-diagnostics}
\end{figure*}

\subsection{Diagnosing Optimization Bottlenecks}
\label{sec:results-diagnostics}

\paragraph{Remaining distance to H100 Speed-of-Light across computational motifs.}
Evaluating the fastest Level-2 kernels against analytical NVIDIA H100 Speed-of-Light (SOL) roofline bounds (\citealp{lin2026solexecbench,huang2026solar}; \Cref{app:supp-sol}) yields a median Distance to SOL of $50.9\times$ across all 72 Level-2 tasks (with 54 at least $10\times$ and 30 at least $100\times$ away) and $52.6\times$ across the 53 families (\Cref{fig:optimization-diagnostics}a; further details in \Cref{fig:supp-sol-configurations}).
The $100\times$ threshold selects 30 tasks in 23 families (\Cref{fig:optimization-diagnostics}b), concentrated in scientific motifs: 10 of 13 \emph{Geometric Operations} (76.9\%), 6 of 11 \emph{Tensor Interactions} (54.5\%), and 8 of 15 \emph{Graph Message Passing} families (53.3\%), alongside composite \emph{Feedforward} (15 of 28) and \emph{Normalization} (15 of 29) modules, compared with 7 of 23 \emph{Attention} families (30.4\%).
Splitting the 72 Level-2 tasks into the 36 tasks (29 families) containing geometric, graph, or tensor-interaction motifs and the 36 tasks (24 families) composed solely of standard deep-learning motifs reveals a sharp divide.
Tasks with scientific motifs achieve more than double the median best speedup ($8.71\times$ versus $4.01\times$), yet their 29 module families remain more than elevenfold farther from H100 SOL: their median Distance to SOL is $253.3\times$ (with 17 of 29 families at least $100\times$ away), compared with a median of $22.8\times$ (and 6 of 24 families at least $100\times$ away) among standard-motif families.
The same divide appears inside \emph{Attention} itself: the 14 standard sequence-attention families without geometric, graph, or tensor coupling (21 tasks) stay relatively close to SOL (median Distance to SOL $15.0\times$ and median best speedup $3.03\times$, with 0 of 7 pure-attention families reaching $100\times$), whereas the 9 attention families coupled to 3D geometry, graphs, or tensor interactions (15 tasks) achieve a $9.04\times$ median best speedup while remaining a median $290.9\times$ away from SOL (with 6 of 9 families at least $100\times$ away).
Whereas standard attention benefits from mature fused tiling templates such as FlashAttention \citep{dao2022flashattention}, equivariant tensor products, irregular neighborhood geometry, and sparse graph message passing lack standardized high-performance kernel idioms, leaving agents farther from hardware limits.
In addition, 56 of 447 correct Level-2 solutions (12.5\%) rely solely on restructured PyTorch operations (\Cref{fig:supp-taxonomy-outcomes}b), such as AutoKernel grouping MarsGT \texttt{HGTConv} edges \citep{wang2024marsgt} once into contiguous slices for a $1.59\times$ speedup (\Cref{fig:supp-taxonomy-outcomes}c), although both custom kernels and PyTorch restructuring remain well below H100 SOL on complex geometric and graph modules.

\paragraph{Error analysis across 240 search trajectories.}
Across all 240 trajectories on these 30 tasks, 215 runs (89.6\%) exhibit verifiable errors spanning 16 patterns in five groups (\Cref{fig:optimization-diagnostics}c; further details in \Cref{app:supp-errors}, \Cref{tab:error-taxonomy-240}, and \Cref{fig:supp-relative-screens}).
Two groups dominate: \textbf{Basic engineering (70.0\%)}, led by toolchain incompatibility (55.8\%) and interface mismatches (45.0\%), and \textbf{Implementation (67.9\%)}, led by semantic or state bugs (47.1\%) and code construction errors (42.5\%).
\textbf{Tool use (24.2\%)}, mainly diagnostic tool misuse (17.5\%), follows, while validation and diagnostic-analysis errors each affect under 10\%.
Basic engineering and implementation errors co-occur in 52.5\% of runs, yet 84.2\% of affected trajectories still pass correctness, showing that these errors act mainly as search friction draining optimization budget before deeper redesigns.
Agents exhibit distinct fingerprints (\Cref{fig:optimization-diagnostics}e, left). AdaExplore, K-Search, AutoComp, and KernelAgent hit toolchain errors in 27 to 30 of 30 runs. AutoKernel avoids most (3 of 30) via environment probing but accounts for most tool misuse (26 of 30) and semantic bugs (22 of 30), whereas KernelMem concentrates in input specialization (18 of 30).
By contrast, the four leading patterns recur similarly across all nine computational categories (37.5\% to 62.5\%; \Cref{fig:optimization-diagnostics}e, right), showing that search failures stem mainly from agent workflow design instead of a single motif.
\Cref{fig:optimization-diagnostics}d traces how these failures compound inside KernelMem's search on Pocket2Mol \texttt{MessageModule} \citep{peng2022pocket2mol}. Versions v2 and v10 repeatedly break the list-versus-tuple return contract. On another branch, v7 adds bias $b$ across all 32 warp lanes ($\mathrm{dot} + 32b$), v8 misdiagnoses the bug as an edge-gate read after \texttt{LeakyReLU} and allocates an unnecessary buffer, and v9 finally moves $b$ outside the warp reduction, leaving earlier version v5 to win with a $6.85\times$ speedup.

\paragraph{Why high-headroom scientific modules resist standard kernel templates.}
Although high-level error categories recur across all computational motifs, source-level trajectory audits highlight two recurring technical obstacles that make these high-headroom scientific modules difficult to optimize with standard language- or vision-oriented kernel templates.
First, multi-step scientific modules tightly couple domain-specific algebra and geometry, where subtle semantic mismatches break correctness: candidates misapply radial-basis distance cutoffs to 3D direction-vector normalization or misalign equivariant \texttt{einsum} contraction indices in Pocket2Mol \texttt{AttentionEdges} \citep{peng2022pocket2mol}, omit the homogeneous coordinate entry in $4\times 4$ rigid transforms in OpenFold \texttt{StructureModule} \citep{openfold}, swap matrix multiplication order on asymmetric relation weights in MarsGT \texttt{HGTConv} \citep{wang2024marsgt}, or introduce inequivalent axis reshapes across outer-product mean and pairwise attention updates in AlphaFold~3 \texttt{MSAModule} \citep{alphafold3}.
Second, irregular dataflow and multi-branch state structures resist regular dense tiling: dynamic neighbor masks, edge-indexed gathers, and typed-relation loops leave redundant per-edge projections or padded tiles, while coupled multi-output states (such as rigid frames paired with scalar features or split-chromosome partitions in scButterfly, which account for three of the six non-geometric/graph/tensor families remaining above $100\times$ from SOL) produce subtle partial-output failures, as in RFdiffusion \texttt{Str2Str} candidates whose rotation outputs pass while the scalar state branch fails \citep{rfdiffusion}.
Together, these structural and algebraic constraints explain why scientific modules both start far from vendor-library templates and require domain-aware verification during search.
\FloatBarrier

%% file: sections/6_conclusion.tex
\section{Discussion and Conclusion}
\label{sec:conclusion}

As scientific models scale into the billion-parameter geometric regime and autonomous discovery loops run specialized domain models across thousands of GPU-hours, neural inference throughput becomes a practical bottleneck.
Using life-science AI as an entry point, \projectname establishes two central conclusions: agentic GPU kernel optimization already unlocks substantial, accuracy-preserving speedups today, yet vast hardware headroom remains untapped.
Collectively, the eight agents delivered verified speedups on all 108 tasks (median best-agent speedup of $6.27\times$ across Level~2, with 30.6\% reaching at least $10\times$) and outperformed \texttt{torch.compile} with CUDA Graphs (median best-agent speedup of $4.42\times$), demonstrating that large runtime gains are already accessible without altering model architectures or weights.
At the same time, these gains realize only a small fraction of theoretical hardware capability: even the fastest Level-2 kernels remain a median $50.9\times$ away from analytical NVIDIA H100 Speed-of-Light bounds (with 30 tasks at least $100\times$ away), leaving major room for improvement on geometric, tensor-interaction, and graph modules where recurring engineering and implementation errors stall deeper optimization.

\paragraph{Priorities for scientific kernel agents.}
Unlocking this remaining headroom points to four concrete priorities.
(i) \textbf{Remove engineering friction} via environment probing and typed interfaces to curb toolchain incompatibilities (55.8\%) and interface mismatches (45.0\%).
(ii) \textbf{Strengthen diagnostic rigor} via differential micro-tests, warp-reduction checks, and structured profiler interfaces to curb semantic bugs (47.1\%), tool misuse (17.5\%), and misdiagnosis.
(iii) \textbf{Target geometric and irregular motifs} such as equivariant tensor products, graph reductions, and neighbor search prevalent across the 30 highest-headroom tasks.
(iv) \textbf{Compose complementary portfolios} pairing fast explorers (KernelMem) with deep optimizers (AutoKernel, AutoComp) and PyTorch restructuring (raising mean effective Level-2 speedup from $8.41\times$ to $9.41\times$).

\paragraph{Scope and outlook.}
\projectname evaluates single-GPU H100 forward-pass equivalence under source-grounded synthetic inputs, isolating neural kernels from biological pipeline I/O and predictive accuracy.
Natural extensions include full-model reintegration, backward passes and training, multi-GPU and context-parallel kernels, cross-accelerator portability, and expanding beyond life sciences to physics, chemistry, materials, and bioimaging.
By combining a source-grounded benchmark with empirical speedup measurements and trajectory-level failure analyses, \projectname provides a reproducible testbed for studying agentic kernel optimization in scientific AI.

%% file: sections/7_appendix.tex
\clearpage
\appendix

\section{Upstream Model Collection, Coverage, and Verification}
\label{app:model-set}

The \projectname benchmark is grounded in an upstream collection of 54 complete life-science neural networks spanning six biological domains.
Each standalone model retains its full neural forward graph under an official or source-justified configuration while removing non-neural pipeline stages (file parsing, MSA and template search, RDKit/AnnData preprocessing, tokenization, checkpoint loading, training losses, and external physical simulation).
These complete neural forwards provide the reproducible execution traces from which all Level-2 modules and Level-1 atomic operations are extracted.

\subsection{Candidate Accounting, Screening Criteria, and Source Provenance}
\label{app:inclusion}

\paragraph{Review-informed candidate collection and the cross-domain category.}
We built the upstream model collection through a review-informed curation process combining survey coverage, supplementary domain releases, and source-first screening.
Starting from the five biological domains surveyed by \citet{guo2025biofm} (\emph{genomics}, \emph{transcriptomics and RNA}, \emph{proteomics}, \emph{drug discovery and molecular modeling}, and \emph{single-cell analysis}), we supplemented representative releases in each domain and added a sixth category, \emph{unified and cross-domain biology}, to reflect the growing role of unified models spanning multiple biological entities and modalities.
Together these six categories formed 61 candidate entries (\Cref{tab:candidate-accounting}), corresponding to 59 distinct models plus two cross-domain entries counted in two domains prior to deduplication.
All candidate collection and inclusion decisions were completed prior to, and independent of, downstream kernel speedup measurements.

Across the six biological domains, the 54 retained models span:
\emph{genomics} (DNA language models and regulatory networks including DNABERT-2, Nucleotide Transformer, HyenaDNA, Caduceus, Enformer, Borzoi, DeepSEED, and AlphaGenome-reference; \citealp{dnabert2,nucleotide_transformer,hyenadna,schiff2024caduceus,enformer,borzoi,alphagenome}),
\emph{transcriptomics and RNA} (RNA sequence, splicing, MSA, folding, and inverse design models including RNA-FM, RiNALMo, RNA-MSM, SpliceBERT, GenerRNA, RfamGen, RhoFold+, and RhoDesign; \citealp{rnafm,rinalmo,splicebert,rhofold,wong2024rhodesign}),
\emph{proteomics} (protein sequence, MSA, folding, and generative design networks including ESM-2, MSA Transformer, OpenFold, ProGen2, ProteinMPNN, RFdiffusion, ESM3, and OntoProtein; \citealp{esm2,openfold,progen2,proteinmpnn,rfdiffusion,esm3}),
\emph{drug discovery and molecular modeling} (chemical transformers, graph networks, and 3D equivariant docking/force-field models including MoLFormer, MolGPT, GP-MoLFormer, MolT5, Mole-BERT, KPGT, Uni-Mol, TorchMD-Net, MACE, DiffDock, Pocket2Mol, and DrugBAN; \citealp{molformer,molt5,li2022kpgt,unimol,tholke2022torchmdnet,diffdock,peng2022pocket2mol,drugban}),
\emph{single-cell analysis} (expression encoders, gene-token transformers, variational multi-omic models, and spatial graphs including scGPT, Geneformer, scFoundation, UCE, GLUE, scButterfly, scMVP, Nicheformer, MarsGT, SiGra, and scPROTEIN; \citealp{scgpt,geneformer,scfoundation,wang2024marsgt,tang2023sigra,li2024scprotein}), and
\emph{unified cross-domain biology} (multi-entity architectures spanning sequence, structure, and chemistry).
For this category, we assembled 11 candidates: LucaOne, Evo~2, Evo-lite, AlphaGenome-reference, ESM3, AlphaFold3-reference, Boltz, Chai-1, BioT5+, the AIDO family, and IsoFormer.
After deduplication and screening, seven models remain in this category: LucaOne, Evo~2, Evo-lite, AlphaFold3-reference, Boltz-1, BioT5+, and IsoFormer \citep{alphafold3,boltz1,evo2,biot5plus}.
Here \emph{Evo-lite} denotes the official full Evo~1 (8k-base) configuration, retained under its original catalog label.

\paragraph{Source-first screening criteria and exclusion accounting.}
Every candidate entry had to satisfy four source-first criteria to enter the 54-model upstream collection:
(i) verifiable official neural source code and an explicit released model configuration,
(ii) a complete neural forward pass reproducing the full architecture of the selected configuration,
(iii) an official PyTorch implementation or, for releases outside PyTorch, an established PyTorch parity implementation (\Cref{tab:pytorch-parity-targets}, covering four TensorFlow and JAX releases: Enformer, Borzoi, AlphaGenome, and AlphaFold~3), and
(iv) canonical configuration selection following a fixed priority order (official inference defaults first, then the standard released checkpoint configuration, or a smaller official released configuration when defaults exceed single-GPU tracing limits).

Applying these criteria excluded seven of the 61 candidate entries:
three entries lacking a verifiable, usable official neural implementation at the time of curation (VQDNA in genomics, Bert2Ome in transcriptomics and RNA, and EIHGN in drug discovery and molecular modeling),
two cross-domain duplicate entries already represented in their primary single-modality domains (AlphaGenome-reference in genomics and ESM3 in proteomics), and
two entries lacking a single canonical PyTorch architecture in source (Chai-1, whose official release ships exported TorchScript components without standalone Python module definitions, and the AIDO family, which spans multiple distinct architectures across DNA, RNA, cell, tissue, and protein without a single canonical configuration).

\begin{table}[t]
    \centering
    \small
    \setlength{\tabcolsep}{6pt}
    \begin{tabular*}{\linewidth}{@{\extracolsep{\fill}}lrrr}
        \toprule
        Domain & Candidates & Included Models & Excluded \\
        \midrule
        Genomics & 9 & 8 & 1 \\
        Transcriptomics and RNA & 9 & 8 & 1 \\
        Proteomics & 8 & 8 & 0 \\
        Drug discovery and molecular modeling & 13 & 12 & 1 \\
        Single-cell analysis & 11 & 11 & 0 \\
        Unified and cross-domain & 11 & 7 & 4 \\
        \midrule
        Total & 61 & 54 & 7 \\
        \bottomrule
    \end{tabular*}
    \caption{Candidate accounting for the upstream model collection across six biological domains. The 61 candidate entries include two cross-domain duplicate entries (AlphaGenome-reference and ESM3).}
    \label{tab:candidate-accounting}
\end{table}

All stochastic branches (dropout, latent sampling, iterative diffusion rollouts) are determinized so the neural forward maps fixed post-preprocessing tensors deterministically to outputs. For example, OpenFold uses the full \texttt{model\_1} architecture with recycling set to one iteration.
Each model is represented as a self-contained task specification pairing its neural entry point with a source-grounded input contract, deterministic input generator, and provenance metadata.

\begin{table}[t]
    \centering
    \small
    \setlength{\tabcolsep}{4pt}
    \begin{tabular}{p{0.19\linewidth}p{0.26\linewidth}p{0.30\linewidth}p{0.15\linewidth}}
        \toprule
        Model & Official reference & Adopted PyTorch repository & Role \\
        \midrule
        Enformer & TensorFlow/Sonnet official code & \href{https://github.com/lucidrains/enformer-pytorch}{lucidrains/enformer-pytorch} & parity reference \\
        Borzoi & TensorFlow/Keras official code & \href{https://github.com/johahi/borzoi-pytorch}{johahi/borzoi-pytorch} & parity reference \\
        AlphaGenome-reference & JAX/Haiku official research code & \href{https://github.com/genomicsxai/alphagenome-pytorch}{genomicsxai/alphagenome-pytorch} & adapted source \\
        AlphaFold3-reference & JAX/Haiku official release & \href{https://github.com/lucidrains/alphafold3-pytorch}{lucidrains/alphafold3-pytorch} & adapted source \\
        \bottomrule
    \end{tabular}
    \caption{Adopted PyTorch parity repositories for upstream models whose official implementations are outside PyTorch.}
    \label{tab:pytorch-parity-targets}
\end{table}

\subsection{Complete Model Catalog and Verification}
\label{app:audits}

All 54 standalone models passed five independent verification checks on NVIDIA H200 GPUs prior to task derivation.
(i) CUDA execution and repeated-forward determinism pass for all 54 models within $10^{-5}$.
(ii) Layer-by-layer architectural verification matches parameter counts, hidden widths, head counts, and repeated neural block counts to the selected configuration across all 54 models (\Cref{tab:architecture-audit-details}).
(iii) Full-output numerical parity against the upstream source across 1 to 29 output tensors per model under identical random initialization passes for all 54 models (35 match bit-for-bit, 50 have observed error within $10^{-5}$, and all five models granted a $2\times10^{-4}$ tolerance for floating-point summation-order differences, namely Enformer, Borzoi, MSA Transformer, LucaOne, and IsoFormer, stay below that bound, with a maximum observed difference of $1.65\times10^{-4}$).
(iv) Resource profiling records parameter counts, forward latency, and peak allocated CUDA memory (\Cref{tab:task-coverage}).
(v) End-to-end harness verification covers 2,592 validated test cases (54 models $\times$ 48 cases) and 18 adversarial integrity tests exercising the isolated evaluation harness prior to Level-2 and Level-1 benchmarking, with all 54 models passing all 486 verification windows, using at most 23.8\% of the allowed numerical tolerance, and achieving a geometric-mean self-speedup of $1.022\times$.
\Cref{tab:task-coverage,tab:source-provenance,tab:architecture-audit-details} document all 54 models in full.

\begin{longtable}{p{0.19\linewidth}p{0.43\linewidth}rcc}
    \caption{All 54 models in the upstream collection. \emph{Params} gives verified parameter count, \emph{Time} gives mean complete-forward CUDA latency in seconds over five measurements, and \emph{Peak} gives peak allocated CUDA memory.}
    \label{tab:task-coverage} \\
    \toprule
    Model & Selected configuration & Params & Time & Peak \\
    \midrule
    \endfirsthead
    \toprule
    Model & Selected configuration & Params & Time & Peak \\
    \midrule
    \endhead
    \midrule
    \multicolumn{5}{r}{Continued on next page} \\
    \midrule
    \endfoot
    \bottomrule
    \endlastfoot
    \multicolumn{5}{l}{\textbf{\textit{Genomics}}} \\
    DNABERT-2 & DNABERT-2-117M & 117.1M & 0.013 & 0.48 GiB \\
    Nucleotide Transformer & NT-v2-50M & 54.9M & 0.021 & 0.24 GiB \\
    HyenaDNA & HyenaDNA tiny 1k d256 & 1.6M & 0.006 & 0.05 GiB \\
    Caduceus & official Caduceus default & 0.3M & 0.185 & 0.04 GiB \\
    Enformer & official Enformer defaults & 251.2M & 0.067 & 3.23 GiB \\
    Borzoi & Borzoi PyTorch configuration & 185.9M & 0.073 & 3.56 GiB \\
    DeepSEED & official \texttt{ecoli\_mpra\_3\_laco} cGAN & 126.2M & 0.007 & 0.54 GiB \\
    AlphaGenome-reference & AlphaGenome PyTorch default & 450.5M & 0.066 & 1.99 GiB \\
    \midrule
    \multicolumn{5}{l}{\textbf{\textit{Transcriptomics and RNA}}} \\
    RNA-FM & \texttt{rna\_fm\_t12} & 99.5M & 0.014 & 0.41 GiB \\
    RiNALMo & micro & 33.5M & 0.020 & 0.16 GiB \\
    RNA-MSM & official MSA Transformer configuration & 96.7M & 0.025 & 0.42 GiB \\
    SpliceBERT & SpliceBERT-510nt BertForMaskedLM & 19.4M & 0.009 & 0.11 GiB \\
    GenerRNA & medium GPT RNA LM & 303.4M & 0.021 & 1.17 GiB \\
    RfamGen & RF00234 CM-VAE & 1.0M & 0.005 & 0.04 GiB \\
    RhoFold+ & RhoFold+ default & 126.9M & 0.708 & 0.58 GiB \\
    RhoDesign & GVP Transformer encoder/decoder & 37.1M & 0.041 & 0.18 GiB \\
    \midrule
    \multicolumn{5}{l}{\textbf{\textit{Proteomics}}} \\
    ESM-2 & \texttt{esm2\_t6\_8M\_UR50D} & 7.5M & 0.012 & 0.07 GiB \\
    MSA Transformer & \texttt{esm\_msa1b\_t12\_100M\_UR50S} & 114.8M & 0.027 & 0.49 GiB \\
    OpenFold & \texttt{model\_1}, recycling = 1 & 93.2M & 0.543 & 0.38 GiB \\
    ProGen2 & progen2-small & 151.1M & 0.028 & 0.61 GiB \\
    ProteinMPNN & \texttt{v\_48\_020} full-backbone inference & 1.7M & 0.020 & 0.09 GiB \\
    RFdiffusion & base RoseTTAFoldModule & 59.8M & 0.439 & 0.26 GiB \\
    ESM3 & ESM3 Open Small & 1401.7M & 0.066 & 5.30 GiB \\
    OntoProtein & ProtBERT MLM release & 419.9M & 0.030 & 1.60 GiB \\
    \midrule
    \multicolumn{5}{l}{\textbf{\textit{Drug Discovery and Molecular Modeling}}} \\
    MoLFormer & PubChem light training configuration & 46.8M & 0.032 & 0.21 GiB \\
    MolGPT & MOSES unconditional generation & 6.3M & 0.010 & 0.06 GiB \\
    GP-MoLFormer & GP-MoLFormer-Uniq & 46.8M & 0.023 & 0.26 GiB \\
    MolT5 & T5-v1.1 small pretraining & 73.1M & 0.024 & 0.31 GiB \\
    Mole-BERT & 5-layer GIN graph predictor & 1.9M & 0.006 & 0.04 GiB \\
    KPGT & official base configuration & 111.8M & 0.021 & 0.45 GiB \\
    Uni-Mol & molecule pretraining \texttt{unimol\_base} & 47.6M & 0.017 & 0.23 GiB \\
    TorchMD-Net & ET-QM9 equivariant transformer & 6.6M & 0.019 & 0.06 GiB \\
    MACE & multi-reference ScaleShiftMACE test model & 0.4M & 0.020 & 0.08 GiB \\
    DiffDock & v1.1 score-model release configuration & 30.2M & 0.131 & 0.15 GiB \\
    Pocket2Mol & CFTFM encoder and classifier field & 3.7M & 0.052 & 0.05 GiB \\
    DrugBAN & vanilla DrugBAN configuration & 1.1M & 0.015 & 0.06 GiB \\
    \midrule
    \multicolumn{5}{l}{\textbf{\textit{Single-Cell Analysis}}} \\
    scGPT & fine-tuning integration TransformerModel configuration & 0.9M & 0.011 & 0.04 GiB \\
    Geneformer & Geneformer-V1-10M & 10.3M & 0.008 & 0.17 GiB \\
    scFoundation & MAE autobin checkpoint configuration & 119.3M & 0.032 & 0.51 GiB \\
    UCE & default 4-layer model & 104.1M & 0.006 & 0.46 GiB \\
    GLUE & SCGLUE RNA/ATAC decoder defaults & 0.3M & 0.004 & 0.03 GiB \\
    scButterfly & paired RNA-ATAC scButterfly-B & 0.5M & 0.010 & 0.03 GiB \\
    scMVP & multi-view attention VAE & 0.9M & 0.012 & 0.04 GiB \\
    Nicheformer & pretraining sweep configuration & 49.3M & 0.012 & 0.78 GiB \\
    MarsGT & 3-node-type HGT & 0.2M & 0.037 & 0.03 GiB \\
    SiGra & TransImg default hidden dimensions & 0.9M & 0.070 & 0.04 GiB \\
    scPROTEIN & stage-2 GCN defaults & 3.0M & 0.003 & 0.05 GiB \\
    \midrule
    \multicolumn{5}{l}{\textbf{\textit{Unified and Cross-Domain}}} \\
    LucaOne & 36-layer GPLM with official heads & 3058.7M & 0.048 & 11.57 GiB \\
    Evo2 & Evo2 1B 8k & 1108.0M & 0.062 & 2.15 GiB \\
    Evo-lite & Evo 1 8k base & 6452.8M & 0.057 & 12.26 GiB \\
    AlphaFold3-reference & AlphaFold3 PyTorch default & 456.7M & 0.352 & 1.78 GiB \\
    Boltz & Boltz1 released confidence configuration & 592.0M & 0.325 & 2.24 GiB \\
    BioT5+ & BioT5+ base & 252.1M & 0.041 & 0.98 GiB \\
    IsoFormer & official Hugging Face configuration & 679.3M & 0.118 & 4.83 GiB \\
\end{longtable}

\begingroup
\tiny
\setlength{\tabcolsep}{2pt}
\renewcommand{\arraystretch}{1.14}
\begin{longtable}{p{0.17\linewidth}p{0.28\linewidth}p{0.48\linewidth}}
    \caption{Per-model source provenance and conversion summary for all 54 upstream models.}
    \label{tab:source-provenance} \\
    \toprule
    Model & Source target & Role and determinism summary \\
    \midrule
    \endfirsthead
    \toprule
    Model & Source target & Role and determinism summary \\
    \midrule
    \endhead
    \midrule
    \multicolumn{3}{r}{Continued on next page} \\
    \midrule
    \endfoot
    \bottomrule
    \endlastfoot
    \multicolumn{3}{l}{\textbf{\textit{Genomics}}} \\
    DNABERT-2 & \href{https://github.com/MAGICS-LAB/DNABERT_2}{MAGICS-LAB/DNABERT\_2} & official PyTorch/HF model. Tokenizer and checkpoint loading removed. \\
    Nucleotide Transformer & \href{https://github.com/instadeepai/nucleotide-transformer}{instadeepai/nucleotide-transformer} & official HuggingFace/PyTorch target reconstructed from release hyperparameters. \\
    HyenaDNA & \href{https://github.com/HazyResearch/hyena-dna}{HazyResearch/hyena-dna} & official PyTorch model. Checkpoint loading and tokenizer path removed. \\
    Caduceus & \href{https://github.com/kuleshov-group/caduceus}{kuleshov-group/caduceus} & official PyTorch model. Fused Mamba/add-norm fast paths replaced by eager PyTorch equivalents. \\
    Enformer & \href{https://github.com/google-deepmind/deepmind-research}{google-deepmind/deepmind-research} & official TensorFlow/Sonnet reference. PyTorch parity target is enformer-pytorch. CrossReplicaBatchNorm represented by BatchNorm1d. \\
    Borzoi & \href{https://github.com/calico/borzoi}{calico/borzoi} & official TensorFlow/Keras reference. PyTorch parity target is borzoi-pytorch. Metadata loaders removed. \\
    DeepSEED & \href{https://github.com/WangLabTHU/deepseed}{WangLabTHU/deepseed} & official PyTorch cGAN model. Training loop and data handling removed. \\
    AlphaGenome-reference & \href{https://github.com/google-deepmind/alphagenome_research}{google-deepmind/alphagenome} & official JAX/Haiku reference. PyTorch parity target is alphagenome-pytorch. Genomic I/O and checkpoint helpers removed. \\
    \multicolumn{3}{l}{\textbf{\textit{Transcriptomics and RNA}}} \\
    RNA-FM & \href{https://github.com/ml4bio/RNA-FM}{ml4bio/RNA-FM} & official PyTorch model. Tokenizer/checkpoint path removed. \\
    RiNALMo & \href{https://github.com/lbcb-sci/RiNALMo}{lbcb-sci/RiNALMo} & official PyTorch model. Tokenizer/checkpoint path removed. \\
    RNA-MSM & \href{https://github.com/yikunpku/RNA-MSM}{yikunpku/RNA-MSM} & official PyTorch MSA Transformer model. MSA preprocessing removed. \\
    SpliceBERT & \href{https://github.com/chenkenbio/SpliceBERT}{chenkenbio/SpliceBERT} & official PyTorch BERT model. Optional FlashAttention disabled and dropout set to zero. \\
    GenerRNA & \href{https://github.com/pfnet-research/GenerRNA}{pfnet-research/GenerRNA} & official PyTorch GPT-style model. Sampling and training code removed. \\
    RfamGen & \href{https://github.com/Shunsuke-1994/rfamgen}{Shunsuke-1994/rfamgen} & official PyTorch CM-VAE model. Latent sampling replaced by deterministic posterior mean. \\
    RhoFold+ & \href{https://github.com/ml4bio/RhoFold}{ml4bio/RhoFold} & official PyTorch RhoFold+ neural stack. External feature generation and file I/O removed. \\
    RhoDesign & \href{https://github.com/ml4bio/RhoDesign}{ml4bio/RhoDesign} & official PyTorch/GVP Transformer model. RNA-structure preprocessing removed. \\
    \multicolumn{3}{l}{\textbf{\textit{Proteomics}}} \\
    ESM-2 & \href{https://github.com/facebookresearch/esm}{facebookresearch/esm} & official PyTorch ESM-2 model. Tokenizer/checkpoint path removed. \\
    MSA Transformer & \href{https://github.com/facebookresearch/esm}{facebookresearch/esm} & official PyTorch MSA Transformer. MSA search and tokenization removed. \\
    OpenFold & \href{https://github.com/aqlaboratory/openfold}{aqlaboratory/openfold} & official PyTorch OpenFold \texttt{model\_1}. MSA/template/feature pipeline removed. Recycling fixed to one iteration. \\
    ProGen2 & \href{https://github.com/enijkamp/progen2}{enijkamp/progen2} & official PyTorch ProGen2-small model. Autoregressive sampling loop removed. \\
    ProteinMPNN & \href{https://github.com/dauparas/ProteinMPNN}{dauparas/ProteinMPNN} & official PyTorch full-backbone inference model. PDB parsing and design loop removed. \\
    RFdiffusion & \href{https://github.com/RosettaCommons/RFdiffusion}{Rosetta/RFdiffusion} & official PyTorch RoseTTAFoldModule score network. Diffusion sampling trajectory removed. \\
    ESM3 & \href{https://github.com/evolutionaryscale/esm}{evolutionaryscale/esm} & official PyTorch logits forward. Token tracks are explicit inputs. Optional fast paths replaced by eager PyTorch. \\
    OntoProtein & \href{https://github.com/zjunlp/OntoProtein}{zjunlp/OntoProtein} & official PyTorch ProtBERT MLM model. Ontology data loading and checkpoints removed. \\
    \multicolumn{3}{l}{\textbf{\textit{Drug Discovery and Molecular Modeling}}} \\
    MoLFormer & \href{https://github.com/IBM/molformer}{IBM/molformer} & official PyTorch MoLFormer light configuration. Tokenizer, checkpoint, and training code removed. \\
    MolGPT & \href{https://github.com/devalab/molgpt}{devalab/molgpt} & official PyTorch MOSES generation model. Stochastic decoding loop removed. \\
    GP-MoLFormer & \href{https://github.com/IBM/gp-molformer}{IBM/gp-molformer} & official PyTorch GP-MoLFormer. Tokenizer/checkpoint/training code removed. \\
    MolT5 & \href{https://github.com/blender-nlp/MolT5}{blender-nlp/MolT5} & official PyTorch/T5 model. Tokenizer/checkpoint path removed. \\
    Mole-BERT & \href{https://github.com/junxia97/Mole-BERT}{junxia97/Mole-BERT} & official PyTorch GIN graph predictor. Molecular featurization removed. \\
    KPGT & \href{https://github.com/lihan97/KPGT}{lihan97/KPGT} & official graph Transformer. DGL graph operations represented by explicit edge tensors and dropout set to zero. \\
    Uni-Mol & \href{https://github.com/dptech-corp/Uni-Mol}{dptech-corp/Uni-Mol} & official PyTorch molecule pretraining model. Coordinate preprocessing and checkpoint loading removed. \\
    TorchMD-Net & \href{https://github.com/torchmd/torchmd-net}{torchmd/torchmd-net} & official PyTorch equivariant transformer. Neighbor graph provided as input and the non-derivative inference path used. \\
    MACE & \href{https://github.com/ACEsuit/mace}{ACEsuit/mace} & official PyTorch/e3nn MACE model. Atomistic preprocessing supplied as tensors. \\
    DiffDock & \href{https://github.com/gcorso/DiffDock}{gcorso/DiffDock} & official PyTorch score model. RDKit/protein-ligand preprocessing and diffusion sampling removed. \\
    Pocket2Mol & \href{https://github.com/pengxingang/Pocket2Mol}{pengxingang/Pocket2Mol} & official PyTorch/VN model modules. Pocket featurization and molecule-building postprocessing removed. \\
    DrugBAN & \href{https://github.com/peizhenbai/DrugBAN}{peizhenbai/DrugBAN} & official PyTorch DrugBAN model. Feature extraction and training loop removed. \\
    \multicolumn{3}{l}{\textbf{\textit{Single-Cell Analysis}}} \\
    scGPT & \href{https://github.com/bowang-lab/scGPT}{bowang-lab/scGPT} & official PyTorch TransformerModel. Configuration taken from the official fine-tuning example, FlashAttention disabled, and dropout set to zero. \\
    Geneformer & \href{https://github.com/jkobject/geneformer}{jkobject/geneformer} & official PyTorch/HF Geneformer V1 model. Tokenizer/checkpoint path removed. \\
    scFoundation & \href{https://github.com/biomap-research/scFoundation}{biomap-research/scFoundation} & official PyTorch MAE model. AnnData preprocessing, checkpoint loading, losses, and training removed. \\
    UCE & \href{https://github.com/snap-stanford/UCE}{snap-stanford/UCE} & official PyTorch UCE model. Cell preprocessing and checkpoint path removed. \\
    GLUE & \href{https://github.com/gao-lab/GLUE}{gao-lab/GLUE} & official PyTorch SCGLUE modules. Latent sampling replaced by means and graph aggregation made deterministic. \\
    scButterfly & \href{https://github.com/BioX-NKU/scButterfly}{BioX-NKU/scButterfly} & official PyTorch paired VAE. Test-path posterior means used and input noise/dropout disabled. \\
    scMVP & \href{https://github.com/bm2-lab/scMVP}{bm2-lab/scMVP} & official PyTorch attention VAE. Latent sampling replaced by means and training/preprocessing removed. \\
    Nicheformer & \href{https://github.com/theislab/nicheformer}{theislab/nicheformer} & official PyTorch/Lightning model. Training hooks and stochastic MLM masking removed. \\
    MarsGT & \href{https://github.com/OSU-BMBL/marsgt}{OSU-BMBL/marsgt} & official HGT model. PyTorch Geometric propagation represented with explicit edge tensors and dropout set to zero. \\
    SiGra & \href{https://github.com/QSong-github/SiGra}{QSong-github/SiGra} & official graph Transformer model. PyTorch Geometric TransformerConv represented with explicit edge attention. \\
    scPROTEIN & \href{https://github.com/TencentAILabHealthcare/scPROTEIN}{TencentAILab/scPROTEIN} & official PyTorch stage-2 GCN model. Preprocessing and training code removed. \\
    \multicolumn{3}{l}{\textbf{\textit{Unified and Cross-Domain}}} \\
    LucaOne & \href{https://github.com/LucaOne/LucaOne}{LucaOne/LucaOne} & official PyTorch GPLM. Selected task-type prediction heads retained, pair-level head not selected, token dropout disabled. \\
    Evo2 & \href{https://github.com/ArcInstitute/evo2}{ArcInstitute/evo2} & official PyTorch/Vortex model. Shorter synthetic input length used for finite random-initialization verification. \\
    Evo-lite & \href{https://github.com/evo-design/evo}{evo-design/evo} & official Evo/StripedHyena model. Checkpoint loading and generation utilities removed. \\
    AlphaFold3-reference & \href{https://github.com/google-deepmind/alphafold3}{google-deepmind/alphafold3} & official JAX/Haiku reference. PyTorch parity target is alphafold3-pytorch. Stochastic noising made explicit. \\
    Boltz & \href{https://github.com/jwohlwend/boltz}{jwohlwend/boltz} & official PyTorch Boltz1 confidence configuration. Data pipeline and checkpoint loading removed. \\
    BioT5+ & \href{https://github.com/QizhiPei/BioT5}{QizhiPei/BioT5} & official PyTorch/T5 model. Tokenizer/checkpoint path removed. \\
    IsoFormer & \href{https://huggingface.co/InstaDeepAI/isoformer}{HF:InstaDeepAI/isoformer} & official HuggingFace model. Transformer/Enformer dependencies converted to self-contained PyTorch modules. \\
\end{longtable}
\endgroup

\begingroup
\tiny
\setlength{\tabcolsep}{2pt}
\renewcommand{\arraystretch}{1.12}
\begin{longtable}{p{0.16\linewidth}p{0.25\linewidth}p{0.52\linewidth}}
    \caption{Per-model architectural summary for all 54 upstream models.}
    \label{tab:architecture-audit-details} \\
    \toprule
    Model & Core dimensions / heads & Core repeated modules \\
    \midrule
    \endfirsthead
    \toprule
    Model & Core dimensions / heads & Core repeated modules \\
    \midrule
    \endhead
    \midrule
    \multicolumn{3}{r}{Continued on next page} \\
    \midrule
    \endfoot
    \bottomrule
    \endlastfoot
    \multicolumn{3}{l}{\textbf{\textit{Genomics}}} \\
    DNABERT-2 & hidden 768, FFN 3072, 12 heads & 12 BertLayer blocks and MLM head. \\
    Nucleotide Transformer & hidden 512, FFN 2048, 16 heads & 12 SelfAttentionBlock modules and MLM head. \\
    HyenaDNA & hidden 256, sequence length 1k & 2 Hyena backbone blocks and LM head. \\
    Caduceus & $d_{\mathrm{model}}=128$, Mamba state 16, convolution width 4 & 2 bidirectional MambaBlock modules and LM head. \\
    Enformer & channels 1536, 8 heads & 6 convolutional tower blocks, 11 Transformer blocks, human and mouse regulatory heads. \\
    Borzoi & dim 1536, 8 heads, key 64, value 192 & 9 residual convolutional tower stages, 8 Transformer stages, final convolution stack, 7611-track human head. \\
    DeepSEED & generator/discriminator channels 512 & 7 generator ResBlocks and 5 discriminator ResBlocks in the cGAN forward. \\
    AlphaGenome-reference & trunk width 256, two-organism head & 6 down blocks, 9 tower blocks, 7 up blocks, prediction heads. \\
    \multicolumn{3}{l}{\textbf{\textit{Transcriptomics and RNA}}} \\
    RNA-FM & hidden 640, FFN 5120, 20 heads & 12 TransformerLayer blocks and RNA LM head. \\
    RiNALMo & hidden 480, 20 heads & 12 TransformerBlock modules and masked-LM head. \\
    RNA-MSM & hidden 768, FFN 3072, 12 heads & 10 AxialTransformerLayer blocks and MSA LM head. \\
    SpliceBERT & hidden 512, FFN 2048, 16 heads & 6 BERT layers and MLM head. \\
    GenerRNA & hidden 1024, 16 heads & 24 GPT blocks and autoregressive logits head. \\
    RfamGen & hidden 128, latent 16 & Three 10-layer convolutional encoders, FC encoder, three 9-layer transpose-convolution decoders. \\
    RhoFold+ & $c_s=384$, $c_z=128$, MSA heads 8, pair heads 4, IPA heads 12 & 12 RNA-FM layers, 12 E2Eformer blocks, 2 angle-resnet blocks, two 4-layer EGNN refinement stacks. \\
    RhoDesign & hidden 512, GVP/Transformer encoder-decoder & Node/edge GVP embeddings, 3 GVPConvLayer blocks, 3 Transformer encoder layers, 3 Transformer decoder layers. \\
    \multicolumn{3}{l}{\textbf{\textit{Proteomics}}} \\
    ESM-2 & hidden 320, 20 heads & 6 TransformerLayer blocks and LM head. \\
    MSA Transformer & hidden 768, FFN 3072, 12 heads & 12 AxialTransformerLayer blocks and MSA LM head. \\
    OpenFold & MSA 256, pair 128, recycling 1 & 2 template-pair stack blocks, 4 extra-MSA blocks, 48 Evoformer blocks, 2 angle-resnet blocks and auxiliary heads. \\
    ProGen2 & hidden 1024, 16 heads & 12 ProGenBlock modules and LM head. \\
    ProteinMPNN & node 128, edge 128 & 3 encoder layers, 3 decoder layers, sequence logits head. \\
    RFdiffusion & MSA 256, pair 128, SE(3) structure update stack & 4 extra IterBlocks, 32 main IterBlocks, RoseTTAFold structure modules. \\
    ESM3 & $d_{\mathrm{model}}=1536$, 24 attention heads, 256 geometric heads & 48 UnifiedTransformerBlock modules with sequence, structure, function, residue, SASA, SS8, and embedding outputs. \\
    OntoProtein & hidden 1024, FFN 4096, 16 heads & 30 BertLayer blocks and MLM head. \\
    \multicolumn{3}{l}{\textbf{\textit{Drug Discovery and Molecular Modeling}}} \\
    MoLFormer & hidden 768, 12 heads & 12 Transformer encoder layers with rotary linear attention and LM head. \\
    MolGPT & hidden 256, 8 heads & 8 GPT blocks and SMILES logits head. \\
    GP-MoLFormer & hidden 768, 12 heads & 12 MolformerLayer modules and LM head. \\
    MolT5 & $d_{\mathrm{model}}=512$, FFN 2048, 8 heads & 6 encoder T5Block modules, 6 decoder T5Block modules, LM head. \\
    Mole-BERT & hidden 300, GIN graph predictor & 5 GINConv layers, 5 BatchNorm layers, graph prediction head. \\
    KPGT & graph hidden 512, 12 heads & 12 TripletTransformer layers, path/distance attention modules, node/fingerprint/descriptor heads. \\
    Uni-Mol & hidden 512, FFN 2048, 64 heads & 15 TransformerEncoderLayer blocks with token, distance, coordinate, and pair heads. \\
    TorchMD-Net & hidden 128, equivariant transformer & 8 EquivariantMultiHeadAttention layers and scalar output network. \\
    MACE & 96 scalar/vector irreps, two heads & 2 residual interaction blocks, 2 product blocks, 2 readout blocks. \\
    DiffDock & scalar 16, vector 4, sigma embedding 32 & Ligand/receptor/cross embeddings, 3 receptor embedding layers, 3 ligand embedding layers, 11 tensor-product convolution layers, translation/rotation/torsion score heads. \\
    Pocket2Mol & scalar 256, vector 64, key 128, 4 heads & 6 VN attention interaction blocks plus edge, frontier, position, and classification heads. \\
    DrugBAN & graph/protein hidden 128, decoder hidden 256 & 3 GCN layers, 3 protein Conv1d layers, bilinear attention network, classifier. \\
    \multicolumn{3}{l}{\textbf{\textit{Single-Cell Analysis}}} \\
    scGPT & $d_{\mathrm{model}}=128$, 4 heads, FFN 128 & 4 TransformerEncoderLayer blocks plus MLM, CLS, MVC, ECS, and DAB heads. \\
    Geneformer & hidden 256, FFN 512, 4 heads & 6 BertLayer blocks and gene-token MLM head. \\
    scFoundation & encoder hidden 768, decoder hidden 512 & 12 Transformer encoder layers and 6 Performer decoder layers. \\
    UCE & hidden 1280, FFN 5120, 20 heads & 4 TransformerEncoderLayer blocks, decoder and binary decoder heads. \\
    GLUE & latent 50, RNA 32, ATAC 24 & RNA/ATAC encoders, graph decoder, discriminator, modality decoders. \\
    scButterfly & modality width 256, latent 128 & Paired RNA/ATAC encoders, decoders, translators, and discriminators. \\
    scMVP & hidden 128, latent 20, 8 attention heads & RNA encoder, ATAC encoder, joint encoder, multi-view decoder, cluster and library heads. \\
    Nicheformer & hidden 512, FFN 1024, 16 heads & 12 TransformerEncoderLayer blocks and MLM/projection outputs. \\
    MarsGT & hidden 64, 4 heads, 3 node types & 2 GeneralConv/HGT blocks and projection heads. \\
    SiGra & gene/image hidden 512, output 30 & Gene, image, and fusion TransformerConv branches with projection heads. \\
    scPROTEIN & hidden 400, output 256 & 2 GCNConv layers for protein/cell feature propagation. \\
    \multicolumn{3}{l}{\textbf{\textit{Unified and Cross-Domain}}} \\
    LucaOne & hidden 2560, 40 heads & 36 LucaTransformerLayer blocks with token, span, sequence, and structure heads. \\
    Evo2 & hidden 1920, 25 layers, 8k context & 25 Vortex/StripedHyena ParallelGatedConvBlock modules and logits head. \\
    Evo-lite & hidden 4096, 32 heads, 32 layers, 8k context & 32 StripedHyena ParallelGatedConvBlock modules and logits head. \\
    AlphaFold3-reference & atom input 77, template 108 & Atom transformer, pairformer trunk, diffusion-token transformer, distogram and confidence heads. \\
    Boltz & token width 384, pair width 128, pairformer heads 16 & 4 MSA layers, 48 pairformer layers, 24 diffusion-token transformer layers, confidence pairformer stack. \\
    BioT5+ & $d_{\mathrm{model}}=768$, FFN 2048, 12 heads & 12 encoder T5Block modules, 12 decoder T5Block modules, LM head. \\
    IsoFormer & DNA channels 1536/3072, RNA 768, protein 640 & Enformer conv/Transformer trunk, 24 RNA ESM-style layers, 30 protein ESM-style layers, expression head. \\
\end{longtable}
\endgroup

\input{sections/7_level2_appendix}
\input{sections/7_shared_infrastructure_appendix}
\input{sections/7_supplemental_analyses_appendix}
\input{sections/7_supplementary_figures}

%% file: sections/7_level2_appendix.tex
\section{Benchmark Track Construction and Community Implementations}
\label{app:tracks}

This section details the construction of both benchmark tracks (Level-2 modular tasks and Level-1 atomic operations), the community implementations used as primary speedup baselines, the Level-2 multi-label computational taxonomy, and the complete Level-2 task, contract, workload, and tolerance catalogs.

\subsection{Level-2 Modular Track Derivation and Source Parity}
\label{app:level2}

\paragraph{Call-tree frontier extraction and deduplication.}
We traced all 54 upstream models on GPU, recording each module's call tree, inclusive CUDA time $t_{\mathrm{inc}}(v)$, self time $t_{\mathrm{self}}(v)$, share $p_{\mathrm{inc}}(v) = t_{\mathrm{inc}}(v)/t_{\mathrm{inc}}(\mathrm{root})$, constructor arguments, and input/output schema.
Nodes with $p_{\mathrm{inc}}(v) \ge 5\%$ are marked heavy, while built-in PyTorch primitives (such as \texttt{nn.LayerNorm} and \texttt{nn.Linear}) remain at the Level-1 leaf boundary.
A heavy node with no heavy child is selected directly, whereas traversal descends into children whenever a heavy child accounts for at least 50\% of parent inclusive time or when the parent is a wrapper whose children cover at least 85\% of inclusive time with at most 15\% self time.
Remaining heavy nodes are retained as non-overlapping module boundaries (illustrated on RhoDesign, \citealp{wong2024rhodesign}, in \Cref{fig:app-level2-module-selection}).

Candidates are merged only when implementation, constructor configuration, executed branch, and input/output signatures match, followed by domain review that removes generic low-value layers while preserving domain-defining structures (MSA attention, triangle/pair updates, graph propagation, equivariant layers, neighborhood embeddings, long convolutions, and state-space mixers).
This yields \textbf{53 implementation-level module families} and \textbf{72 Level-2 tasks} drawn from 32 parent models (retaining separate tasks whenever call-site widths, sequence lengths, or attention modes differ, such as seven \texttt{TransformerConv} widths, six \texttt{T5Attention} call sites, and four \texttt{StandardizedConv1d} channel settings).

\setcounter{figure}{0}
\renewcommand{\thefigure}{B\arabic{figure}}
\renewcommand{\theHfigure}{appendixB.\arabic{figure}}
\begin{figure}[t]
    \centering
    \includegraphics[width=\textwidth]{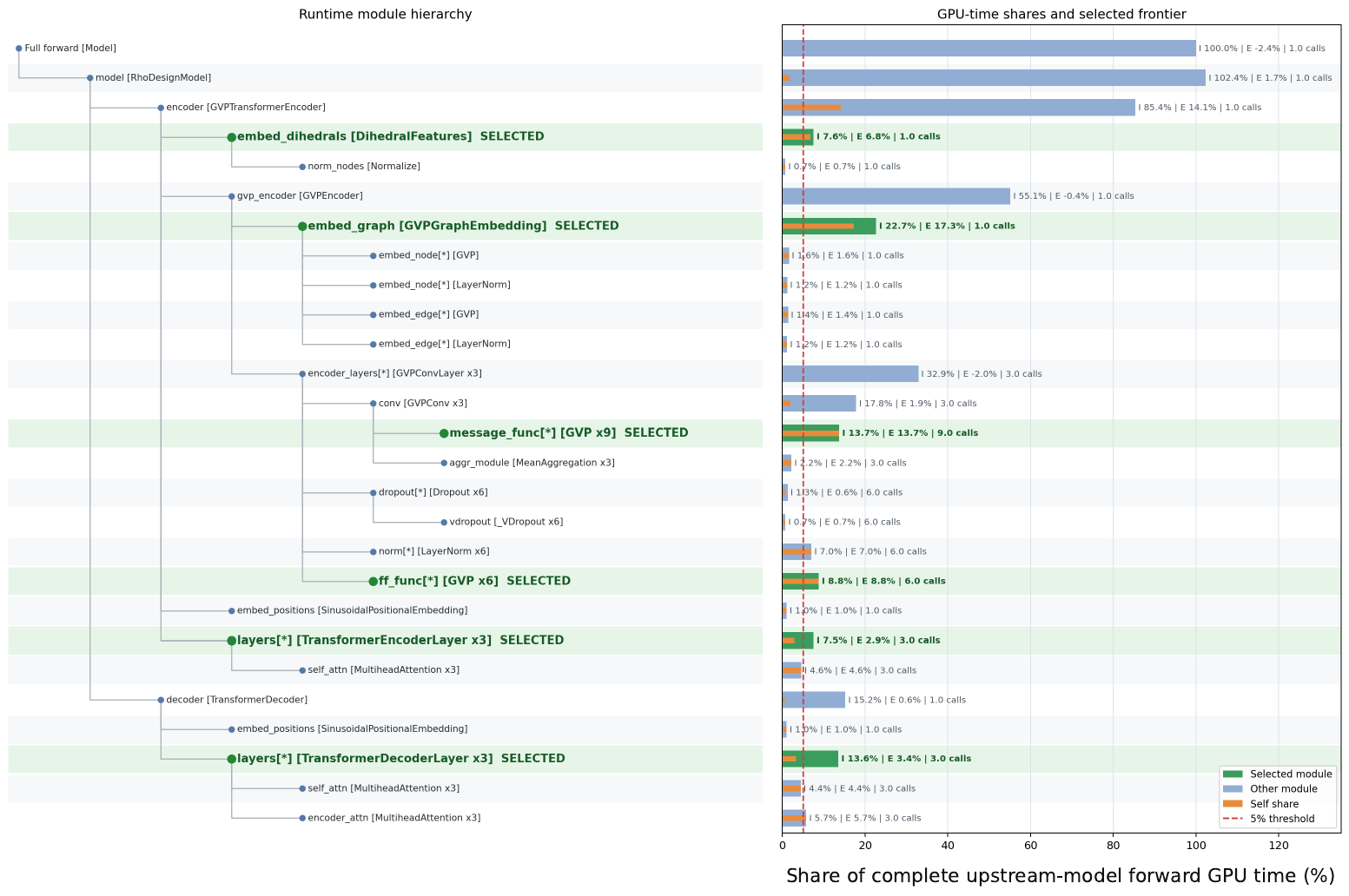}
    \captionsetup{font=footnotesize}
    \caption{\textbf{Representative GPU call-tree profile illustrating Level-2 frontier extraction on RhoDesign (RNA inverse design).} The left column displays the runtime \texttt{torch.nn.Module} call hierarchy and the right column reports per-node GPU-time shares relative to the complete upstream-model forward pass. Bar annotations list inclusive share (\texttt{I}), exclusive self share (\texttt{E}, $t_{\mathrm{inc}} - \sum t_{\mathrm{child}}$, where small deviations above 100\% or negative residuals such as $-2.4\%$ reflect independent per-node CUDA-event timing variance across hook passes), and aggregated call count per forward. Green rows mark the six selected frontier modules, orange inner bars show self share, and the dashed red line marks the 5\% heavy-node threshold. The tree exercises all frontier rules simultaneously: direct heavy-node selection when all children fall below 5\% (\texttt{DihedralFeatures} at 7.6\%, \texttt{GVPGraphEmbedding} at 22.7\%, and \texttt{TransformerEncoderLayer} at 7.5\%), dominant-child and wrapper descent past container layers (\texttt{GVPTransformerEncoder} at 85.4\% descending to \texttt{GVPEncoder} at 55.1\%, and \texttt{GVPConvLayer}, \texttt{GVPConv}, and \texttt{TransformerDecoder} descending to \texttt{GVP} message and feedforward layers at 13.7\% and 8.8\% and \texttt{TransformerDecoderLayer} at 13.6\%), composite-parent retention despite a heavy child (\texttt{TransformerDecoderLayer} at 13.6\% inclusive and 3.4\% self keeps its heavy child \texttt{encoder\_attn} at 5.7\%, 41.9\% of parent, intact because no child reaches 50\% and parent self share is 25.0\%), and exclusion of built-in PyTorch primitives (\texttt{LayerNorm} at 7.0\% stays at the Level-1 leaf boundary). Subsequent deduplication and domain review retain RhoDesign's two domain-defining geometric RNA modules (\texttt{DihedralFeatures} and \texttt{GVPGraphEmbedding}) in the final Level-2 benchmark.}
    \label{fig:app-level2-module-selection}
\end{figure}

\paragraph{Standalone construction and source parity.}
Each extracted Level-2 module is constructed as a standalone PyTorch module with explicit constructor arguments and all required helper definitions inlined (including four modules drawn from AlphaGenome, AlphaFold~3, and OpenFold whose source definitions span multiple files in their parent repositories), avoiding external state overrides during evaluation.
Across all 72 Level-2 tasks and all 48 cases per task (3,456 comparisons), strict state-matched, full-output parity checks against the upstream PyTorch source pass every case with maximum absolute error $4.77\times10^{-7}$, maximum regularized relative error $6.21\times10^{-4}$, and at most 13.84\% of the allowed numerical tolerance used (with exact zero difference across all 192 parity cases for the four multi-file modules).

\paragraph{Reference adaptations.}
Twelve module families incorporate controlled reference adaptations falling into two categories (\Cref{tab:level2-equivalent-reimplementations}): ten families (17 tasks) expand library-backed graph, sequence, or attention calls into explicit PyTorch code so agents can inspect and transform constituent operations directly, while two TorchMD-Net modules (\texttt{Equivariant\allowbreak MultiHead\allowbreak Attention} and \texttt{NeighborEmbedding}) use deterministic one-hot matrix aggregation in place of nondeterministic CUDA scatter accumulation for timing and numerical repeatability.

\begin{table}[t]
    \centering
    \small
    \setlength{\tabcolsep}{6pt}
    \renewcommand{\arraystretch}{1.12}
    \begin{tabularx}{\linewidth}{@{}>{\raggedright\arraybackslash}p{0.31\linewidth}
        >{\raggedright\arraybackslash}X
        >{\raggedright\arraybackslash}p{0.20\linewidth}@{}}
        \toprule
        Treatment rationale & Module family & Source model \\
        \midrule
        \multirow[t]{10}{=}{Explicit PyTorch operation expansion (17 tasks)}
            & MultiheadAttention & Enformer \\
            & BertSelfAttention & DNABERT-2 \\
            & HGTConv & MarsGT \\
            & GINConv & Mole-BERT \\
            & GCNConv & scPROTEIN \\
            & TripletTransformer & KPGT \\
            & SoftmaxPooling1D (2 tasks) & Enformer \\
            & HyenaOperator & HyenaDNA \\
            & MambaMixer & Caduceus \\
            & TransformerConv (7 tasks) & SiGra \\
        \midrule
        \multirow[t]{2}{=}{CUDA aggregation repeatability}
            & EquivariantMultiHeadAttention & TorchMD-Net \\
            & NeighborEmbedding & TorchMD-Net \\
        \bottomrule
    \end{tabularx}
    \caption{Level-2 module families with explicit PyTorch operation expansion or deterministic aggregation adaptations.}
    \label{tab:level2-equivalent-reimplementations}
\end{table}

\subsection{Community Implementations}
\label{app:overlay}

To measure improvements over community library implementations on the 17 explicitly expanded Level-2 tasks, we conducted dedicated reference-only latency measurements on NVIDIA H100 80GB HBM3 GPUs (PyTorch 2.3.1, CUDA 12.1) covering all 17 tasks across 47 execution contexts (distinct task, protocol, and evaluation-snapshot combinations) and matched every one of the 136 corresponding agent-task pairs under identical inputs, parameters, and hardware.
We preserve and distinguish two baseline versions:
\begin{itemize}[leftmargin=*]
    \item \textbf{Explicit-PyTorch implementations}: speedups measured against the self-contained explicit PyTorch reference implementations exposed to agents during optimization.
    \item \textbf{Community implementations} (the default throughout this paper): speedups with reference latencies on the 17 covered Level-2 tasks replaced by adopted community library implementations, while keeping all 55 uncovered Level-2 tasks and all 36 Level-1 tasks unchanged.
\end{itemize}

Candidate implementations, timings, search durations, and correctness verdicts are preserved unchanged without rerunning candidates.
For DNABERT-2 \texttt{BertSelfAttention}, the adopted baseline executes the official upstream PyTorch attention fallback branch (when FlashAttention, \citealp{dao2022flashattention}, is unavailable; it is not a native Triton pass), passing all 48 parity checks across all three execution contexts with a maximum sample CV of 0.2255.
Across the 47 measured contexts, 44 pass strict reference validation and 3 contexts on two graph modules (MarsGT \texttt{HGTConv} and scPROTEIN \texttt{GCNConv}, spanning 7 passing agent-task runs) retain documented graph-reference validation caveats and are not counted as ordinary validation passes.

\Cref{tab:community-overlay-17} compares the explicit-PyTorch and community implementations across all 17 covered tasks.
Replacing expanded explicit references with compiled or library-backed community implementations reduces reported speedups where upstream libraries ship fused kernels (most notably Caduceus \texttt{MambaMixer}, dropping from $99.05\times$ to $1.16\times$, and SiGra \texttt{TransformerConv}, dropping from $40.90\times$ to $99.37\times$ down to $4.92\times$ to $11.93\times$), while increasing speedups where the community library path adds dispatch overhead (such as KPGT \texttt{TripletTransformer}, rising from $3.07\times$ to $10.48\times$, and DNABERT-2 \texttt{BertSelfAttention}, rising from $1.81\times$ to $3.66\times$).
Across all 72 Level-2 tasks, the explicit-PyTorch implementations yield a task-best median of $6.27\times$ with a geometric mean of $7.65\times$, a maximum of $99.37\times$, and 389 accelerating pairs out of 576, giving mean effective speedups of $13.90\times$ for AutoKernel, $11.62\times$ for AutoComp, and $7.33\times$ for KernelMem.
Under the primary community implementations, the task-best median remains $6.27\times$, while the geometric mean narrows to $6.05\times$, the maximum becomes $58.30\times$, and 381 of 576 pairs accelerate, giving mean effective speedups of $8.41\times$ for AutoKernel, $6.65\times$ for AutoComp, and $4.04\times$ for KernelMem.

\begin{table*}[t]
    \centering
    \small
    \setlength{\tabcolsep}{6pt}
    \renewcommand{\arraystretch}{1.12}
    \begin{tabular}{l c r r l}
        \toprule
        Level-2 Task & Pass & Explicit Best & Community Best & Best Agent \\
        \midrule
        Caduceus \texttt{MambaMixer} & 8/8 & 99.05$\times$ & 1.16$\times$ & AutoComp \\
        DNABERT-2 \texttt{BertSelfAttention} & 7/8 & 1.81$\times$ & 3.66$\times$ & AutoComp \\
        HyenaDNA \texttt{HyenaOperator} & 7/8 & 5.95$\times$ & 6.75$\times$ & K-Search \\
        Enformer \texttt{MultiheadAttention} & 4/8 & 1.68$\times$ & 1.57$\times$ & AutoKernel \\
        KPGT \texttt{TripletTransformer} & 8/8 & 3.07$\times$ & 10.48$\times$ & AutoKernel \\
        MarsGT \texttt{HGTConv} & 3/8 & 2.33$\times$ & 1.59$\times$ & AutoKernel \\
        Mole-BERT \texttt{GINConv} & 8/8 & 4.17$\times$ & 5.21$\times$ & AutoComp \\
        scPROTEIN \texttt{GCNConv} & 4/8 & 1.19$\times$ & 1.64$\times$ & K-Search \\
        SiGra \texttt{TransformerConv} (512 to 64) & 7/8 & 40.90$\times$ & 4.92$\times$ & AdaExplore \\
        SiGra \texttt{TransformerConv} (30 to 512) & 7/8 & 89.88$\times$ & 11.93$\times$ & AutoKernel \\
        SiGra \texttt{TransformerConv} (64 to 512) & 8/8 & 80.33$\times$ & 10.82$\times$ & AutoKernel \\
        SiGra \texttt{TransformerConv} (512 to 30) & 8/8 & 70.79$\times$ & 7.85$\times$ & AutoKernel \\
        SiGra \texttt{TransformerConv} (32 to 512) & 7/8 & 53.00$\times$ & 7.07$\times$ & KernelMem \\
        SiGra \texttt{TransformerConv} (60 to 30) & 8/8 & 99.37$\times$ & 11.55$\times$ & AutoKernel \\
        SiGra \texttt{TransformerConv} (30 to 30) & 7/8 & 69.59$\times$ & 9.31$\times$ & CudaForge \\
        Enformer \texttt{SoftmaxPooling1D} (196k) & 8/8 & 22.37$\times$ & 20.96$\times$ & CudaForge \\
        Enformer \texttt{SoftmaxPooling1D} (98k) & 7/8 & 20.68$\times$ & 19.50$\times$ & AutoComp \\
        \bottomrule
    \end{tabular}
    \caption{Comparison of explicit-PyTorch and community implementations across all 17 covered Level-2 tasks (136 agent-task pairs). Candidate timings, correctness verdicts, DNABERT-2's upstream PyTorch fallback, and recorded graph-reference validation caveats on MarsGT \texttt{HGTConv} and scPROTEIN \texttt{GCNConv} are preserved without modification.}
    \label{tab:community-overlay-17}
\end{table*}

\input{sections/7_level1_appendix}

\subsection{Level-2 Multi-Label Computational Taxonomy}
\label{app:l2-taxonomy}

All 53 Level-2 module families (72 tasks) are annotated under a nine-category multi-label taxonomy capturing the core computational motifs executed in each forward pass (listed below as families and tasks): \emph{Normalization} (29 families, 35 tasks), \emph{Feedforward Networks} (28, 30), \emph{Attention} (23, 36), \emph{Graph Message Passing} (15, 22), \emph{Geometric Operations} (13, 13), \emph{Tensor Interactions} (11, 12), \emph{Convolution} (4, 7), \emph{Pooling} (4, 5), and \emph{State Space Recurrence} (1, 1).
Across the 53 families, these overlapping labels yield 128 category memberships and partition the suite into 30 mutually exclusive computational combinations (\Cref{fig:optimization-diagnostics}b; further details in \Cref{fig:supp-taxonomy-outcomes,fig:supp-exact-outcomes,fig:supp-sol-configurations}).

\subsection{Complete Level-2 Task Catalog, Contracts, Workloads, and Tolerances}
\label{app:level2-catalog}

Across all 72 Level-2 tasks, nominal standalone forward latency on an NVIDIA H100 ranges from 0.226 to 37.986~ms, the combined parameter count across all 72 tasks is 443.7 million (from parameter-free modules up to 201.4 million for \texttt{AttentionBlock}), and peak allocated CUDA memory reaches at most 5.377~GiB (\texttt{SoftmaxPooling1D} at length 196,608).
The 72 Level-2 input contracts declare 644 input parameters (333 variable, 311 fixed), 206 explicit structural invariants, and 288 provenance entries, with 42 tasks synthesized directly from declarative tensor schemas and 30 requiring specialized structural generators for linked graph, geometry, attention-bias, or coordinate inputs.
\Cref{tab:level2-resource-details,tab:level2-contract-controls,tab:level2-performance-cases,tab:level2-selected-tolerances} provide the complete per-task reference catalog for Level~2.

\begingroup
\tiny
\setlength{\tabcolsep}{2.2pt}
\renewcommand{\arraystretch}{1.08}
\begin{longtable}{p{0.38\linewidth}p{0.18\linewidth}p{0.09\linewidth}p{0.08\linewidth}p{0.13\linewidth}p{0.07\linewidth}}
    \caption{Per-task Level-2 resource characterization on NVIDIA H100. Time is mean $\pm$ sample standard deviation over five fresh-input forwards after five warm-ups, and Peak is peak allocated CUDA memory in GiB.}
    \label{tab:level2-resource-details} \\
    \toprule
    Level-2 task & Parent model & Profile & Params & Time (ms) & Peak \\
    \midrule
    \endfirsthead
    \toprule
    Level-2 task & Parent model & Profile & Params & Time (ms) & Peak \\
    \midrule
    \endhead
    \midrule
    \multicolumn{6}{r}{Continued on next page} \\
    \midrule
    \endfoot
    \bottomrule
    \endlastfoot
    \input{sections/7i_level2_resource_rows}
\end{longtable}
\endgroup

\begingroup
\tiny
\setlength{\tabcolsep}{2pt}
\renewcommand{\arraystretch}{1.10}
\begin{longtable}{p{0.18\linewidth}p{0.43\linewidth}p{0.34\linewidth}}
    \caption{Complete Level-2 input contract parameter domains. Variable parameters list valid dynamic sizes and semantic regimes, and fixed parameters record locked architectural dimensions and dtypes.}
    \label{tab:level2-contract-controls} \\
    \toprule
    Level-2 task & Variable parameters & Fixed parameters \\
    \midrule
    \endfirsthead
    \toprule
    Level-2 task & Variable parameters & Fixed parameters \\
    \midrule
    \endhead
    \midrule
    \multicolumn{3}{r}{Continued on next page} \\
    \midrule
    \endfoot
    \bottomrule
    \endlastfoot
    \input{sections/7k_level2_contract_rows}
\end{longtable}
\endgroup

\begingroup
\tiny
\setlength{\tabcolsep}{2pt}
\renewcommand{\arraystretch}{1.10}
\begin{longtable}{p{0.17\linewidth}p{0.26\linewidth}p{0.26\linewidth}p{0.26\linewidth}}
    \caption{Exact workload-varying parameters for the three Level-2 performance workloads (Small, Nominal, Stress).}
    \label{tab:level2-performance-cases} \\
    \toprule
    Level-2 task & Small & Nominal & Stress \\
    \midrule
    \endfirsthead
    \toprule
    Level-2 task & Small & Nominal & Stress \\
    \midrule
    \endhead
    \midrule
    \multicolumn{4}{r}{Continued on next page} \\
    \midrule
    \endfoot
    \bottomrule
    \endlastfoot
    \input{sections/7l_level2_performance_rows}
\end{longtable}
\endgroup

\begingroup
\scriptsize
\setlength{\tabcolsep}{2.5pt}
\renewcommand{\arraystretch}{1.08}
\begin{longtable}{p{0.19\linewidth}p{0.06\linewidth}rrrp{0.15\linewidth}rr}
    \caption{Released Level-2 empirical tolerances $(a^\star, r^\star)$, positive-frontier tolerance occupancy $P(r^\star)/a^\star$ (the fraction of the allowed tolerance consumed by positive controls; \Cref{app:infra-contracts}), nearest fault class, negative acceptance boundary $N^\star$, and negative margin $(N^\star - a^\star)/N^\star$.}
    \label{tab:level2-selected-tolerances} \\
    \toprule
    Level-2 task & Dtype & $a^\star$ & $r^\star$ & Pos. occ. & Nearest fault & $N^\star$ & Margin \\
    \midrule
    \endfirsthead
    \toprule
    Level-2 task & Dtype & $a^\star$ & $r^\star$ & Pos. occ. & Nearest fault & $N^\star$ & Margin \\
    \midrule
    \endhead
    \midrule
    \multicolumn{8}{r}{Continued on next page} \\
    \midrule
    \endfoot
    \bottomrule
    \endlastfoot
    \input{sections/7m_level2_tolerance_rows}
\end{longtable}
\endgroup
\FloatBarrier

%% file: sections/7_level1_appendix.tex
\subsection{Level-1 Atomic Operation Track Derivation}
\label{app:level1}

The Level-1 track complements Level~2 by isolating atomic scientific operations observed along Level-2 module execution paths.
During execution of all 72 Level-2 module tasks, we trace normalized operation identities, input arguments, input and output structures, tensor shapes, dtypes, layouts, strides, call counts, source-module and parent-model provenance, and CUDA latencies.
Native calls from scientific libraries preserve their library-level boundaries whenever those boundaries carry independent algorithmic meaning, retaining equivariant tensor products, spherical harmonics, graph message passing, segmented aggregation, and spatial neighborhood search as distinct scientific operations instead of decomposing them into low-level primitives.

\paragraph{Filtering and workload reconstruction.}
An initial cleaning pass removes duplicate in-place variants, pure data movement, memory allocation, metadata views, host control flow, and redundant nested wrappers, while keeping matrix multiplication, batched matrix multiplication, and their additive forms separate because their tensor-rank requirements differ.
Remaining candidates are ranked across four criteria: corpus CUDA time share (high and medium thresholds of 0.5\% and 0.05\%), peak within-model share (5\% and 0.5\%), peak accumulated time per forward (1,000 and 100~$\mu\mathrm{s}$), and 90th-percentile latency per call (500 and 50~$\mu\mathrm{s}$).
Semantic filtering then retains dense linear algebra, convolutions, fused attention, FFTs, geometric and equivariant operations, special math functions, independent reductions, and irregular scientific operators while excluding routine elementwise arithmetic or bookkeeping wrappers unless their tensors encode a specialized scientific calculation.

From 2,123 observed execution signatures and 438 workload variants, signatures are merged only when their computational contract, broadcasting rules, reduction semantics, masks, indices, and library parameters agree.
The final Level-1 release contains 33 operation families and 36 tasks.
Families split into separate tasks only when the mathematical formulation or output structure diverges: GELU splits into exact and tanh variants, \texttt{FullyConnectedTensorProduct} splits into external-weight and internal-weight forms, and maximum reduction splits into value-only and value-and-index tuple outputs.
Rank, dtype, tensor extent, and stride remain input-level variation within a single task.

\paragraph{Cases and empirical tolerance calibration.}
Each Level-1 task follows the shared 48-case split (5 public development cases, 40 hidden correctness cases, and 3 hidden performance workloads: Small, Nominal, and Stress) with disjoint case identities, input seeds, and parameter-initialization seeds.
Task- and dtype-specific tolerances are calibrated on GPU across 6,984 positive-control observations (eager parity, compiled or TorchScript-traced execution where graphs exist, and repeated forwards, with a fourfold default safety factor) and verified against 13,098 applicable negative-control fault observations.
Every applicable fault is rejected, and 18 tasks carry explicit dtype-specific tolerance overrides beyond the strict dtype baselines.

%% file: sections/7i_level2_resource_rows.tex
T5\allowbreak{}Attention: biot5 decoder self first & BioT5+ & standard & 2.4M & 0.611$\pm$0.039 & 0.041 \\
T5\allowbreak{}Attention: biot5 decoder cross & BioT5+ & standard & 2.4M & 0.404$\pm$0.046 & 0.041 \\
T5\allowbreak{}Attention: biot5 encoder self first & BioT5+ & standard & 2.4M & 0.762$\pm$0.119 & 0.041 \\
T5\allowbreak{}Attention: molt5 decoder cross & BioT5+ & standard & 1.0M & 0.426$\pm$0.059 & 0.038 \\
T5\allowbreak{}Attention: molt5 decoder self later & BioT5+ & standard & 1.0M & 0.369$\pm$0.036 & 0.038 \\
T5\allowbreak{}Attention: molt5 encoder self later & BioT5+ & standard & 1.0M & 0.499$\pm$0.012 & 0.038 \\
Mamba\allowbreak{}Mixer & Caduceus & very-heavy & 116.5K & 22.549$\pm$1.227 & 0.037 \\
Bert\allowbreak{}Self\allowbreak{}Attention & DNABERT-2 & heavy & 1.8M & 0.306$\pm$0.005 & 0.046 \\

%% file: sections/7k_level2_contract_rows.tex
T5\allowbreak{}Attention: biot5 decoder self first & \texttt{batch\_\allowbreak{}size}\(\in\{1, 2\}\); \texttt{query\_\allowbreak{}length}\(\in\{16, 32, 64\}\); \texttt{input\_\allowbreak{}distribution}\(\in\{normal, uniform, laplace\}\); \texttt{input\_\allowbreak{}scale}\(\in\{0.5, 1, 2\}\) & \texttt{d\_\allowbreak{}model}\(=768\); \texttt{head\_\allowbreak{}dim}\(=64\); \texttt{num\_\allowbreak{}heads}\(=12\); \texttt{mask\_\allowbreak{}semantics}\(=strict causal\) \\
T5\allowbreak{}Attention: biot5 decoder cross & \texttt{batch\_\allowbreak{}size}\(\in\{1, 2\}\); \texttt{query\_\allowbreak{}length}\(\in\{16, 32, 64\}\); \texttt{key\_\allowbreak{}length}\(\in\{24, 32, 96\}\); \texttt{input\_\allowbreak{}distribution}\(\in\{normal, uniform, laplace\}\); \texttt{input\_\allowbreak{}scale}\(\in\{0.5, 1, 2\}\); \texttt{mask\_\allowbreak{}density}\(\in\{0, 0.125, 0.25\}\) & \texttt{d\_\allowbreak{}model}\(=768\); \texttt{head\_\allowbreak{}dim}\(=64\); \texttt{num\_\allowbreak{}heads}\(=12\) \\
T5\allowbreak{}Attention: biot5 encoder self first & \texttt{batch\_\allowbreak{}size}\(\in\{1, 2\}\); \texttt{query\_\allowbreak{}length}\(\in\{16, 32, 64\}\); \texttt{input\_\allowbreak{}distribution}\(\in\{normal, uniform, laplace\}\); \texttt{input\_\allowbreak{}scale}\(\in\{0.5, 1, 2\}\); \texttt{mask\_\allowbreak{}density}\(\in\{0, 0.125, 0.25\}\) & \texttt{d\_\allowbreak{}model}\(=768\); \texttt{head\_\allowbreak{}dim}\(=64\); \texttt{num\_\allowbreak{}heads}\(=12\) \\

%% file: sections/7l_level2_performance_rows.tex
T5\allowbreak{}Attention: biot5 decoder self first & \texttt{batch\_\allowbreak{}size}=1; \texttt{query\_\allowbreak{}length}=16; \texttt{input\_\allowbreak{}distribution}=normal; \texttt{input\_\allowbreak{}scale}=0.5 & \texttt{batch\_\allowbreak{}size}=1; \texttt{query\_\allowbreak{}length}=32; \texttt{input\_\allowbreak{}distribution}=uniform; \texttt{input\_\allowbreak{}scale}=1 & \texttt{batch\_\allowbreak{}size}=2; \texttt{query\_\allowbreak{}length}=64; \texttt{input\_\allowbreak{}distribution}=laplace; \texttt{input\_\allowbreak{}scale}=2 \\
T5\allowbreak{}Attention: biot5 decoder cross & \texttt{batch\_\allowbreak{}size}=1; \texttt{query\_\allowbreak{}length}=16; \texttt{key\_\allowbreak{}length}=24; \texttt{input\_\allowbreak{}distribution}=normal; \texttt{input\_\allowbreak{}scale}=0.5; \texttt{mask\_\allowbreak{}density}=0 & \texttt{batch\_\allowbreak{}size}=1; \texttt{query\_\allowbreak{}length}=32; \texttt{key\_\allowbreak{}length}=32; \texttt{input\_\allowbreak{}distribution}=uniform; \texttt{input\_\allowbreak{}scale}=1; \texttt{mask\_\allowbreak{}density}=0.125 & \texttt{batch\_\allowbreak{}size}=2; \texttt{query\_\allowbreak{}length}=64; \texttt{key\_\allowbreak{}length}=96; \texttt{input\_\allowbreak{}distribution}=laplace; \texttt{input\_\allowbreak{}scale}=2; \texttt{mask\_\allowbreak{}density}=0.25 \\

%% file: sections/7m_level2_tolerance_rows.tex
T5\allowbreak{}Attention: biot5 decoder self first & FP32 & \(3\!\times\!10^{-6}\) & \(1\!\times\!10^{-7}\) & 73.66\% & Sparse corruption & \(1\!\times\!10^{-2}\) & 99.97\% \\
T5\allowbreak{}Attention: biot5 decoder cross & FP32 & \(3\!\times\!10^{-6}\) & \(1\!\times\!10^{-7}\) & 89.02\% & Zeroed parameters & \(8.812\!\times\!10^{-1}\) & 100.00\% \\
T5\allowbreak{}Attention: biot5 encoder self first & FP32 & \(3\!\times\!10^{-6}\) & \(1\!\times\!10^{-7}\) & 73.63\% & Sparse corruption & \(1\!\times\!10^{-2}\) & 99.97\% \\
T5\allowbreak{}Attention: molt5 decoder cross & FP32 & \(3\!\times\!10^{-6}\) & \(1\!\times\!10^{-7}\) & 89.16\% & Zeroed parameters & \(7.912\!\times\!10^{-1}\) & 100.00\% \\
T5\allowbreak{}Attention: molt5 decoder self later & FP32 & \(3\!\times\!10^{-6}\) & \(1\!\times\!10^{-7}\) & 88.31\% & Axis roll & \(1.284\!\times\!10^{0}\) & 100.00\% \\
T5\allowbreak{}Attention: molt5 encoder self later & FP32 & \(3\!\times\!10^{-6}\) & \(1\!\times\!10^{-7}\) & 90.68\% & Precision downgrade & \(1.943\!\times\!10^{-3}\) & 99.85\% \\
Mamba\allowbreak{}Mixer & FP32 & \(1\!\times\!10^{-6}\) & \(1\!\times\!10^{-7}\) & 91.46\% & Precision downgrade & \(4.881\!\times\!10^{-4}\) & 99.80\% \\
Bert\allowbreak{}Self\allowbreak{}Attention & FP32 & \(3\!\times\!10^{-5}\) & \(1\!\times\!10^{-5}\) & 81.31\% & Precision downgrade & \(3.077\!\times\!10^{-3}\) & 99.03\% \\

%% file: sections/7_shared_infrastructure_appendix.tex
\section{Evaluation Infrastructure and Experimental Protocol}
\label{app:infra}

Both Level~1 and Level~2 execute on a shared, isolated evaluation harness so that comparisons across tracks and agents reflect workload and optimization differences under uniform correctness, isolation, and timing guarantees.

\subsection{Contracts, Tolerance Calibration, and Case Splits}
\label{app:infra-contracts}

Each benchmark task defines a validated input contract specifying its constructor and forward signatures, deterministic input generation and validation rules, valid data types and memory layouts, fixed architectural versus variable input dimensions, structural constraints across inputs, and finite-value checks.
Every constraint derives from one of three sources: \emph{direct source constraints} from the official code or configuration, \emph{derived interface constraints} established by tracing the forward pass (axis equalities, index bounds, coordinate-derived quantities), and \emph{sampling bounds} defining test ranges and performance workloads inside the valid upstream domain.
No released task admits empty tensors or zero-length axes, and all outputs reject \texttt{NaN} and \texttt{Inf}.

Every task uses a fixed 48-case split: five public development cases inside the agent workspace (with the first development input also reused for search-time latency feedback), 40 hidden correctness cases organized as eight parameter initializations paired with five diverse inputs each, and three hidden performance workloads covering Small, Nominal, and Stress scales.
Floating-point tensor outputs are checked recursively via $|\widehat{y}-y| \le a_{\tau,d} + r_{\tau,d}|y|$, complex outputs bound error magnitude, and integer and Boolean outputs require exact equality.
Both reference and candidate must also pass repeated-forward determinism checks.

Tolerances $(a_{\tau,d}, r_{\tau,d})$ are calibrated empirically per task and dtype on GPU over finite logarithmic grids.
Positive controls combine eager parity, compiled or traced graph execution (using module-level, supported-region, or linear-layer compilation where applicable), and repeated unmodified replays scaled by a fourfold safety factor (with one documented twofold exception for \texttt{StructureModule}, selecting $a=0.15, r=10^{-7}$).
Strict dtype baselines are $(10^{-10}, 10^{-10})$ for FP64, $(10^{-7}, 10^{-7})$ for FP32, and $(10^{-4}, 10^{-4})$ for BF16. Task-specific overrides are applied only when valid reference execution exceeds the baseline (52 of 72 tasks at Level~2, 18 of 36 at Level~1).
Every selected pair is validated post-selection against nine deterministic fault classes (axis roll, constant output, precision downgrade, sparse corruption, stale-input cache, systematic bias, systematic scale, zero output, and zeroed parameters), requiring strict separation $P_{\tau,d}(r) \le a < N_{\tau,d}(r)$ between the upper positive-control frontier $P_{\tau,d}(r)$ and the lowest faulty-output acceptance boundary $N_{\tau,d}(r)$.
All 590 applicable Level-2 task-fault instances (minimum separation margin 56.8\% on \texttt{AttentionBlock} sparse corruption; maximum positive-control tolerance occupancy of 99.28\% on \texttt{ParallelGatedMLP}) and all 13,098 applicable Level-1 fault observations are rejected.
By contrast, relaxing thresholds globally per dtype would require $(0.1, 0.03)$ for BF16, $(3\times10^{-4}, 10^{-4})$ for FP32, and $(10^{-10}, 3\times10^{-6})$ for FP64 at Level~2 and would admit faulty outputs, motivating per-task calibration.

\subsection{Isolation, Native Timing, and Integrity Verification}
\label{app:infra-isolation}

\paragraph{Sandboxed execution.}
Both agent search and final evaluation run inside isolated Linux namespaces separating filesystem, user, process, IPC, network, and host state while stripping unnecessary privileges.
Development feedback flows over a controlled host interface that keeps service credentials, hidden test cases, and the reference verifier outside the agent workspace.
Once search concludes, the harness seals the selected candidate submission with a SHA-256 hash and evaluates it in a fresh Python process isolated from the reference implementation.
Inter-process communication exchanges bounded JSON metadata and raw CPU tensor buffers, disallowing candidate pickle deserialization and shared CUDA tensor handles.

\paragraph{Native CUDA-event windowed timing and output checks.}
Prior to loading candidate code, the evaluation process binds a native C++ timing module directly to the CUDA Runtime event API, preventing Python-level interception of timers or synchronization calls.
Because scientific module forwards are often sub-millisecond, single-forward timing exhibits high variance (a preliminary single-forward self-reference run on Level~2 spanned $0.467\times$ to $5.125\times$).
We therefore calibrate a fixed multi-forward window size per task and workload via three warm-up probes and five measured probes of four fresh inputs on the reference:
\begin{equation}
    K = \min\!\left(32, \max\!\left(1, \left\lceil \frac{10\ \mathrm{ms}}{\widetilde{t}_{\mathrm{ref}}} \right\rceil\right)\right),
    \label{eq:app-window-size}
\end{equation}
where $\widetilde{t}_{\mathrm{ref}}$ is the median reference forward latency.
Each timed window synchronizes the full device, records native start and end events around $K$ fresh-input forwards on the current stream (rejecting device or stream switches), synchronizes the full device again, and normalizes elapsed time by $K$.
Reference and candidate windows run in balanced paired order using identical fresh inputs and synchronized parameters across predefined workload profiles: 10 warm-up and 100 timed windows for the standard profile (34 Level-2 tasks), 5 warm-up and 30 timed windows for the heavy profile (20 tasks), and 2 warm-up and 10 timed windows for the very heavy profile (18 tasks).
Three full-comparison verification windows are interleaved invisibly to candidate Python. Their outputs are immediately copied into isolated CPU memory and numerically checked, detecting warm-up caching, delayed writes, and unjoined side-stream work without perturbing timed latency.
If either reference or candidate sample CV exceeds 0.25, the entire paired measurement block is logged and re-run deterministically for up to three total blocks without discarding individual samples, keeping the first stable block or the final block with full history logged if variability persists (\Cref{fig:supp-timing-variability}b,d).
Workload speedup is reference mean latency divided by candidate mean latency, and task speedup is the geometric mean across Small, Nominal, and Stress workloads.

\paragraph{Adversarial integrity tests and self-reference stability.}
Eighteen CUDA integrity tests validate this isolation boundary and all 18 pass: seven acceptance tests (deterministic scheduling, nested non-contiguous mixed-dtype outputs, layout-independent output metadata, overlapping or sparse stride handling, strictly typed tensor transfer, correctly rejoined auxiliary streams, and repeated transfers) and eleven adversarial-rejection tests (IPC message tampering, tensor-subclass dispatch, timer or comparator monkey-patching, numerically incorrect output, warm-up output caching, delayed writes, verification-window probing, forged elapsed time, reference-module import, unjoined side streams, and detached background threads launching delayed CUDA copies).

Evaluating all 3,096 Level-2 test cases with the unmodified reference submitted as candidate on NVIDIA H100 GPUs passes every correctness, metadata, and verification check across all 729 verification windows, using at most 21.05\% of the allowed numerical tolerance across 14,720 timed windows covering 309,610 fresh-input forwards (with calibrated window size $K$ having a median of 17 and ranging from 1 to 32).
Of the 216 performance cases, 191 stabilize on the first measurement block, 23 on the second, and 2 on the third (with maximum selected CV of 0.1602 for references and 0.1752 for candidates), yielding a suite geometric-mean self-speedup of $0.9884\times$ (ranging from $0.9572\times$ to $1.0287\times$ across tasks).

\paragraph{Microsecond timing-overhead analysis on Level~1.}
For very fast atomic Level-1 operations running in single-digit microseconds, host-side metadata packing and stream/structure checks inside the timing window can represent a measurable fraction of total window latency.
To quantify this effect transparently without altering official scores, we ran a controlled timing-overhead comparison on five fast Level-1 tasks (\texttt{Exp}, \texttt{Pow}, \texttt{Sqrt}, \texttt{Rsqrt}, and \texttt{Sin}) using AutoKernel candidates across all 15 workload case pairs (8 randomized blocks of 25 windows $\times$ 32 forwards, totaling 30,000 samples), comparing our standard instrumented timer against a minimal-check timer that removes metadata and structure checks while keeping full-device synchronization boundaries.
As shown in \Cref{tab:level1-timing-audit}, removing instrumentation lowers per-forward latency asymmetrically (roughly 1.1 to 1.6~$\mu\mathrm{s}$ on the reference versus 0.13 to 0.88~$\mu\mathrm{s}$ on the isolated candidate; e.g., on the Small workload of \texttt{Exp}, reference latency drops from 7.957 to 6.299~$\mu\mathrm{s}$ and candidate latency drops from 6.099 to 5.295~$\mu\mathrm{s}$, shifting the paired ratio from $1.305\times$ to $1.190\times$).
This confirms that fixed host checks can slightly shift microsecond-scale ratios depending on side asymmetry without imposing a one-sided bias.

\begin{table}[t]
    \centering
    \small
    \setlength{\tabcolsep}{6pt}
    \begin{tabular}{lrrr}
        \toprule
        Level-1 Task & Instrumented Ratio & Minimal-Check Ratio & Relative Shift \\
        \midrule
        \texttt{Exp}   & $1.276\times$ & $1.214\times$ & $-4.87\%$ \\
        \texttt{Pow}   & $1.076\times$ & $1.034\times$ & $-3.86\%$ \\
        \texttt{Sqrt}  & $1.627\times$ & $1.568\times$ & $-3.63\%$ \\
        \texttt{Rsqrt} & $1.651\times$ & $1.450\times$ & $-12.15\%$ \\
        \texttt{Sin}   & $1.421\times$ & $1.162\times$ & $-18.20\%$ \\
        \bottomrule
    \end{tabular}
    \caption{Microsecond timing-overhead comparison across five fast Level-1 tasks (AutoKernel candidates; three-workload geometric means over 30,000 randomized timing-window samples). Both arms preserve full-device CUDA synchronization boundaries.}
    \label{tab:level1-timing-audit}
\end{table}

\subsection{Model Service, Agent Adapters, and Search Budgets}
\label{app:level2-agent-protocol}

All 864 evaluations (288 Level~1, 576 Level~2) run on NVIDIA H100 80GB HBM3 GPUs (PyTorch 2.3.1, CUDA 12.1) with isolated per-task environments and freshly initialized agent state so that zero experience transfers across tasks.
All LLM-backed agents share a single DeepSeek-V4-Flash backend configured with a 1M-token context window and high reasoning effort by default, with bounded retries restricted to malformed API responses and uniform per-task wall-clock limits (up to three days for search and one day for final evaluation).

Minimal per-agent adapters expose the task interface and collect the final submission without injecting external search loops, overriding native stopping policies, or substituting failing selections.
Candidates must expose a single unambiguous public entry point and verified state schema.
Complete interaction logs (prompts, responses, reasoning traces, tool calls, compiler and profiler outputs, and development evaluations) are archived centrally to support retrospective token-budget and error analyses.
\Cref{tab:level2-agent-budgets} lists the official search budget and search paradigm of every evaluated agent. AutoKernel \citep{jaber2026autokernel} is the only baseline executed inside a general-purpose coding agent, running as an instruction-driven workflow inside the Codex CLI that profiles, edits, and keeps or reverts changes across Triton and CUDA, while the remaining seven agents implement standalone Python search pipelines. AutoComp \citep{hong2025autocomp} performs execution-guided plan-and-code beam search. KernelMem (KernelSkill; \citealp{sun2026kernelskill}) pairs multi-agent CUDA synthesis with long- and short-term skill memory and hardware profiling. AdaExplore \citep{du2026adaexplore} combines failure-driven skill memory with diversity-preserving MCTS over Triton. K-Search \citep{cao2026ksearch} guides CUDA/Triton search with a co-evolving intrinsic world model. CudaForge \citep{zhang2025cudaforge} pairs coder and judge agents with Nsight Compute feedback. StitchCUDA \citep{li2026stitchcuda} orchestrates planner, coder, and verifier agents with bounded repair, and KernelAgent \citep{cheng2026kernelagent} runs multi-worker Triton generation, fusion, and composition.

\begin{table}[t]
    \centering
    \small
    \setlength{\tabcolsep}{4pt}
    \begin{tabular}{p{0.16\linewidth}p{0.78\linewidth}}
        \toprule
        Agent & Official search budget and orchestration settings \\
        \midrule
        AutoKernel  & One Codex coding-agent session with interactive profiling, editing, and keep-or-revert search. \\
        KernelAgent & Four parallel workers for 10 rounds, four fusion workers, five main and five composition iterations, and two dispatch jobs. \\
        CudaForge   & Ten coder/judge optimization rounds with 5 warm-up runs and 20 timing measurements per search evaluation, guided by Nsight Compute feedback. \\
        AdaExplore  & Fifty native diversity-preserving MCTS search steps with failure-driven skill memory. \\
        K-Search    & Twenty world-model optimization rounds (stagnation window of 5 rounds, maximum difficulty 4), using 3 correctness trials, 3 warm-up runs, and 10 timing runs per search evaluation. \\
        AutoComp    & Eight beam-search iterations (8 plan candidates, 1 implementation per plan, beam width 4), using 3 correctness trials, 3 warm-up runs, and 10 timing runs per search evaluation. \\
        StitchCUDA  & Up to 3 attempts and 2 replans (target speedup $1\times$), using 5 correctness trials and 10 timing runs per search evaluation. \\
        KernelMem   & Ten optimization rounds with long- and short-term skill memory, using 25 profiler warm-up runs and 100 timing repetitions per search evaluation. \\
        \bottomrule
    \end{tabular}
    \caption{Official published search budgets preserved across all Level-1 and Level-2 agent evaluations.}
    \label{tab:level2-agent-budgets}
\end{table}
\FloatBarrier

%% file: sections/7_supplemental_analyses_appendix.tex
\section{Diagnostic Analyses and Methodology}
\label{app:supplemental}

This section documents the protocols and quantitative summaries underlying the five diagnostic analyses reported in \Cref{sec:experiments} and \Cref{app:supp-figures}.
All analyses operate on the selected candidate implementations and recorded trajectories from the benchmark evaluations without rerunning search or altering correctness verdicts.

\subsection{Compiled and CUDA-Graph Reference Baselines}
\label{app:supp-compiled}

To separate custom kernel improvements from generic Python dispatch overhead eliminated automatically by PyTorch's compiler stack, we benchmarked the Level-1 and Level-2 reference implementations under \texttt{torch.compile} (Inductor backend) in two modes: \emph{without CUDA Graphs} (kernel fusion only) and \emph{with CUDA Graphs} (Inductor fusion with CUDA Graph capture requested).
For every passing agent candidate on a compilable task, we compute the ratio of the compiled reference's mean latency to the candidate's benchmark mean latency under matched task, workload, seed, and hardware settings.
We also compile both candidate and reference to inspect how CUDA Graph capture affects the comparison (\Cref{fig:supp-compiled-task-results}e,f).

On Level~2, 56 of 72 tasks (350 passing candidates) produce valid compiled reference timings without CUDA Graphs, and 55 tasks (354 passing candidates) produce valid timings with CUDA Graphs enabled.
Without CUDA Graphs, 298 of 350 candidates (85.1\%) remain faster than $1\times$, with a candidate median speedup of $2.87\times$ (versus $2.47\times$ against the community implementation on the same subset), 215 candidates reaching at least $2\times$, and 94 reaching at least $5\times$. Across tasks, the best speedup reaches a median of $6.82\times$, accelerating 55 of 56 tasks and exceeding $2\times$ on 50 of 56.
With CUDA Graphs enabled, 231 of 354 candidates (65.3\%) remain faster than $1\times$, with a candidate median speedup of $1.60\times$, 154 candidates reaching at least $2\times$, and 48 reaching at least $5\times$. Across tasks, the best speedup reaches a median of $4.42\times$, accelerating 51 of 55 tasks and exceeding $2\times$ on 35 of 55.
On Level~1, single-operator references often run in microseconds, so comparing uncompiled candidates directly against compiled references yields elevated apparent ratios (candidate median speedups of $4.30\times$ without and $7.11\times$ with CUDA Graphs across 231 candidates on 33 tasks) that reflect higher compiled-reference latencies on short single-operator calls.
When both candidate and reference are compiled under the same \texttt{torch.compile} mode (\Cref{fig:supp-compiled-task-results}e,f), Level-1 candidate median speedups center near parity: $0.99\times$ without CUDA Graphs (53 of 112 paired compilable candidates faster than $1\times$) and $1.01\times$ with CUDA Graphs (54 of 99 faster than $1\times$).
For completeness, on the Level-2 subset where both candidate and reference compile cleanly, compiled-candidate versus compiled-reference median speedups are $1.74\times$ without CUDA Graphs (105 of 145 candidates faster than $1\times$) and $0.89\times$ with CUDA Graphs (41 of 108 faster than $1\times$; task-best median speedup $1.14\times$).

\subsection{Retrospective Equal-Token-Budget Scaling}
\label{app:supp-token-budget}

Because official-budget agent token spend spans more than an order of magnitude per task (from 0.46M to 15.2M mean tokens per task at Level~1, or 16.7M to 546.9M total; and from 0.66M to 28.9M per task at Level~2, or 47.8M to 2,079.7M total), we reconstruct equal-budget performance curves retrospectively from each agent's archived interaction and development-evaluation timeline.
For each cumulative input-plus-output token cap $B \in \{0.5\mathrm{M}, 1\mathrm{M}, 2\mathrm{M}, 5\mathrm{M}, 10\mathrm{M}, 20\mathrm{M}, 50\mathrm{M}\}$ per task, we identify the best candidate selected using only development feedback available within budget $B$ (zero hidden-test leakage) and evaluate that checkpoint across all hidden correctness and performance workloads against the community implementation.
Tasks with no eligible candidate before cap $B$ receive $s_{\mathrm{eff}} = 1$ and count explicitly as missing or failing in coverage denominators.
\Cref{tab:token-budget-l2} reports complete Level-2 mean effective speedups and accelerating fractions across all seven token caps (visualized in \Cref{fig:agent-analysis}c; further details in \Cref{fig:supp-token-matrix,fig:supp-budget-benefit-ranks,fig:supp-budget-pair-outcomes}).

\begin{table*}[t]
    \centering
    \scriptsize
    \setlength{\tabcolsep}{2.8pt}
    \renewcommand{\arraystretch}{1.14}
    \begin{tabular}{l rrrrrrr}
        \toprule
        & \multicolumn{7}{c}{\textbf{Level-2 Mean Effective Speedup (Accelerating $>1\times$ Share) at Token Budget}} \\
        \cmidrule(lr){2-8}
        Agent & 0.5M & 1M & 2M & 5M & 10M & 20M & 50M \\
        \midrule
        AutoKernel  & 1.05$\times$ (20.8\%) & 1.07$\times$ (26.4\%) & 1.25$\times$ (40.3\%) & 2.05$\times$ (58.3\%) & 3.91$\times$ (68.1\%) & \textbf{6.87$\times$} (84.7\%) & \textbf{8.22$\times$} (83.3\%) \\
        AutoComp    & 1.06$\times$ (45.8\%) & 3.52$\times$ (84.7\%) & 3.78$\times$ (90.3\%) & \textbf{4.55$\times$} (93.1\%) & \textbf{5.83$\times$} (91.7\%) & 6.50$\times$ (93.1\%) & 6.60$\times$ (91.7\%) \\
        KernelMem   & \textbf{3.85$\times$} (72.2\%) & \textbf{4.13$\times$} (81.9\%) & \textbf{4.12$\times$} (80.6\%) & 4.12$\times$ (80.6\%) & 4.12$\times$ (80.6\%) & 4.12$\times$ (80.6\%) & 4.12$\times$ (80.6\%) \\
        AdaExplore  & 1.73$\times$ (43.1\%) & 1.96$\times$ (56.9\%) & 2.28$\times$ (72.2\%) & 3.07$\times$ (79.2\%) & 3.59$\times$ (80.6\%) & 3.59$\times$ (80.6\%) & 3.59$\times$ (80.6\%) \\
        K-Search    & 2.13$\times$ (55.6\%) & 2.62$\times$ (68.1\%) & 3.44$\times$ (76.4\%) & 3.53$\times$ (77.8\%) & 3.53$\times$ (77.8\%) & 3.53$\times$ (77.8\%) & 3.53$\times$ (77.8\%) \\
        CudaForge   & 2.66$\times$ (27.8\%) & 2.94$\times$ (41.7\%) & 3.13$\times$ (48.6\%) & 3.26$\times$ (59.7\%) & 3.26$\times$ (61.1\%) & 3.26$\times$ (61.1\%) & 3.26$\times$ (61.1\%) \\
        StitchCUDA  & 2.01$\times$ (19.4\%) & 2.25$\times$ (22.2\%) & 2.28$\times$ (23.6\%) & 2.28$\times$ (23.6\%) & 2.28$\times$ (23.6\%) & 2.28$\times$ (23.6\%) & 2.28$\times$ (23.6\%) \\
        KernelAgent & 1.00$\times$ (0.0\%)  & 1.00$\times$ (0.0\%)  & 1.00$\times$ (1.4\%)  & 1.23$\times$ (11.1\%) & 1.30$\times$ (22.2\%) & 1.31$\times$ (25.0\%) & 1.31$\times$ (25.0\%) \\
        \bottomrule
    \end{tabular}
    \caption{Retrospective equal-token-budget scaling across all 72 Level-2 tasks relative to community implementations. Each cell reports mean effective speedup across all 72 tasks and the percentage of tasks with a correct accelerating ($>1\times$) checkpoint selected within the given cumulative input-plus-output token cap.}
    \label{tab:token-budget-l2}
\end{table*}

\subsection{Paired Peak GPU Memory Profiling}
\label{app:supp-memory}

For all 696 passing agent-task pairs (249 Level~1, 447 Level~2) across all three performance workloads (2,088 total workload evaluations: 747 Level~1, 1,341 Level~2), we conducted paired peak memory profiling measuring peak allocated CUDA memory over 32 individual fresh-input forwards per side under matched parameter initializations, input seeds, and reference implementations.
Peak memory ratio is defined as candidate peak allocated bytes divided by reference peak allocated bytes (values below 1 indicate memory reduction).
Each memory evaluation is matched on exact task, workload, candidate, and reference settings to its benchmark speedup relative to community implementations (\Cref{fig:supp-memory-overview}).

At Level~2 (1,341 workload evaluations), 1,128 evaluations (84.1\%) achieve speedup $>1\times$, 881 (65.7\%) reduce peak GPU memory below the reference (median ratio 0.913, interquartile range 0.052 to 1.025), 728 (54.3\%) are simultaneously faster and lower-memory, and 576 (43.0\%) cut peak memory by at least $2\times$ (ratio $\le 0.5$), whereas only 47 (3.5\%) incur $2\times$ or higher peak memory.
At Level~1 (747 workload evaluations), 465 (62.2\%) are faster than $1\times$, 160 (21.4\%) reduce peak memory (median ratio 1.000), 114 (15.3\%) are simultaneously faster and lower-memory, 328 (43.9\%) are faster at unchanged peak memory, and only 23 (3.1\%) are faster with higher peak memory (6 evaluations at $\ge 2\times$).

\subsection{Analytical NVIDIA H100 Speed-of-Light (SOL) Roofline}
\label{app:supp-sol}

Following roofline-based kernel evaluation principles \citep{lin2026solexecbench,huang2026solar}, we construct an analytical NVIDIA H100 SXM5 80GB HBM3 Speed-of-Light (SOL) lower bound for every Level-2 task and workload (Small, Nominal, Stress).
For each module forward, we account for required tensor-core and FP32/FP64/BF16 arithmetic operations alongside minimum mandatory global memory traffic (model parameters, inputs, outputs, and irreducible intermediate state where architectural semantics require it), taking the maximum of compute-bound time and HBM3 bandwidth-bound time under H100 peak hardware throughput.
For every passing candidate on a workload, \emph{Distance to SOL} is the ratio of benchmark mean latency to analytical SOL latency.
We compute each candidate's three-workload geometric mean Distance to SOL, take the minimum across all correct agents for each task, and summarize each of the 53 module families by its maximum task Distance to SOL (\Cref{fig:optimization-diagnostics}a,b; further details in \Cref{fig:supp-sol-configurations}).

Across the 72 Level-2 tasks, best-candidate Distance to SOL has a median of $50.94\times$ (minimum $1.56\times$, maximum $31{,}102\times$), with 54 tasks at least $10\times$ away, 30 at least $100\times$ away, and 8 at least $1{,}000\times$ away.
Across the 53 module families, the median is $52.61\times$, and the $100\times$ threshold selects 30 tasks in 23 families: \emph{Geometric Operations} (10 of 13 families), \emph{Tensor Interactions} (6 of 11), \emph{Graph Message Passing} (8 of 15), \emph{Feedforward Networks} (15 of 28), \emph{Normalization} (15 of 29), \emph{Attention} (7 of 23), \emph{Convolution} (1 of 4), \emph{Pooling} (1 of 4), and \emph{State Space Recurrence} (1 of 1).
Partitioning the 53 families into the 29 families (36 tasks) containing at least one scientific-domain motif (\emph{Geometric Operations}, \emph{Graph Message Passing}, or \emph{Tensor Interactions}) and the 24 families (36 tasks) composed exclusively of standard deep-learning motifs reveals a wide gap: the 29 scientific-motif families have a median Distance to SOL of $253.3\times$ (with 17 of 29 families at least $100\times$ away) and a task median best speedup of $8.71\times$, compared with a median Distance to SOL of $22.8\times$ (6 of 24 families at least $100\times$ away) and a task median best speedup of $4.01\times$ for standard-motif families.
Within \emph{Attention}, the 14 standard sequence-attention families without geometric, graph, or tensor coupling (21 tasks) have a family median Distance to SOL of $15.0\times$ (1 of 14 at least $100\times$, and 0 of 7 pure-attention families) and a $3.03\times$ median best speedup, whereas the 9 attention families coupled with scientific motifs (15 tasks) have a $290.9\times$ median Distance to SOL (6 of 9 at least $100\times$) and a $9.04\times$ median best speedup.

\subsection{Systematic Error Analysis Across 240 Search Trajectories}
\label{app:supp-errors}

To diagnose concrete failure mechanisms on the highest-headroom scientific tasks, we analyzed all 240 agent search trajectories covering the 30 SOL-selected Level-2 tasks ($\ge 100\times$ Distance to SOL) across all eight agents.
Every archived trajectory (LLM prompts, reasoning traces, generated code versions, tool calls, compiler/profiler logs, and development feedback) was reviewed to extract verifiable error incidents, resulting in 1,289 verified error incidents mapped onto 16 fine-grained error patterns grouped into five top-level categories.
Each fine pattern is counted at most once per trajectory when computing trajectory prevalence, and each top-level group reports the union of trajectories exhibiting any constituent pattern.
Overall, 215 of 240 trajectories (89.6\%) exhibit at least one recorded error during search.
\Cref{tab:error-taxonomy-240} provides the complete count breakdown supporting \Cref{fig:optimization-diagnostics}c,e.

\begin{table*}[t]
    \centering
    \footnotesize
    \setlength{\tabcolsep}{3.5pt}
    \renewcommand{\arraystretch}{1.10}
    \begin{tabular}{llrrrr}
        \toprule
        Error Group & Error Pattern & Trajectories & Share & Tasks & Incidents \\
        \midrule
        \textbf{Basic engineering} & \emph{Group union} & \textbf{168 / 240} & \textbf{70.0\%} & 30 & 530 \\
        & Runtime or toolchain incompatibility & 134 / 240 & 55.8\% & 30 & 318 \\
        & Module or interface mismatches & 108 / 240 & 45.0\% & 28 & 204 \\
        & Feedback lost in transmission & 5 / 240 & 2.1\% & 4 & 5 \\
        & Optimization outside execution path & 4 / 240 & 1.7\% & 4 & 4 \\
        \midrule
        \textbf{Implementation} & \emph{Group union} & \textbf{163 / 240} & \textbf{67.9\%} & 30 & 602 \\
        & Broken semantics or execution state & 113 / 240 & 47.1\% & 30 & 285 \\
        & Code construction errors & 102 / 240 & 42.5\% & 30 & 242 \\
        & Incorrect input specialization & 35 / 240 & 14.6\% & 25 & 40 \\
        & Misguided or regressive fixes & 27 / 240 & 11.2\% & 18 & 33 \\
        & Exceeded hardware resources & 23 / 240 & 9.6\% & 15 & 23 \\
        & Reintroduced known issues & 2 / 240 & 0.8\% & 2 & 3 \\
        \midrule
        \textbf{Tool use} & \emph{Group union} & \textbf{58 / 240} & \textbf{24.2\%} & 28 & 160 \\
        & Misused diagnostic tools & 42 / 240 & 17.5\% & 27 & 132 \\
        & Patch application or verification failures & 25 / 240 & 10.4\% & 20 & 31 \\
        \midrule
        \textbf{Validation design} & \emph{Group union} & \textbf{23 / 240} & \textbf{9.6\%} & 17 & 35 \\
        \textbf{and judgment} & Invalid experimental controls & 12 / 240 & 5.0\% & 11 & 15 \\
        & Local validation mismatched to task & 11 / 240 & 4.6\% & 10 & 19 \\
        & Incomplete validation or overclaiming & 1 / 240 & 0.4\% & 1 & 1 \\
        \midrule
        \textbf{Analysis and diagnosis} & \emph{Group union} & \textbf{21 / 240} & \textbf{8.8\%} & 14 & 24 \\
        & Misinterpreted evidence or feedback & 21 / 240 & 8.8\% & 14 & 24 \\
        \bottomrule
    \end{tabular}
    \caption{Complete error-pattern prevalence across all 240 analyzed search trajectories (30 Level-2 tasks with Distance to H100 SOL $\ge 100\times$ across all eight agents). Trajectories count unique agent-task runs exhibiting each pattern at least once. Tasks counts distinct affected Level-2 tasks out of 30. Incidents counts total recorded error case instances (1,289 unique incidents across all 215 affected trajectories).}
    \label{tab:error-taxonomy-240}
\end{table*}
\FloatBarrier

%% file: sections/7_supplementary_figures.tex
\clearpage
\section{Supplementary Figures}
\label{app:supp-figures}

This section presents all 18 supplementary figures (\Cref{fig:supp-task-distributions} through \Cref{fig:supp-sol-taxonomy-counts}) expanding the analyses in \Cref{sec:experiments}.
Shared conventions apply throughout.
(i) All speedups are measured relative to community implementations while retaining candidate correctness verdicts, DNABERT-2 \texttt{BertSelfAttention}'s upstream PyTorch fallback, and recorded graph-reference validation caveats on MarsGT \texttt{HGTConv} and scPROTEIN \texttt{GCNConv}.
(ii) \emph{Effective speedup} equals $\max(1, s)$ for passing candidates with speedup $s$ and $1$ otherwise.
(iii) Workload labels \emph{Small}, \emph{Typical}, and \emph{Large} correspond to the Small, Nominal, and Stress performance workloads.
(iv) Token-budget curves retrospectively evaluate the best checkpoint selected using development feedback within each cumulative input-plus-output token cap (where M denotes million tokens).
(v) Peak memory ratios come from the dedicated 32-forward paired memory measurement matched on exact task, workload, candidate, and reference settings to benchmark speedups.

\setcounter{figure}{0}
\renewcommand{\thefigure}{S\arabic{figure}}
\renewcommand{\theHfigure}{supplement.\arabic{figure}}

\begin{figure}[p]
    \centering
    \includegraphics[width=420.000bp]{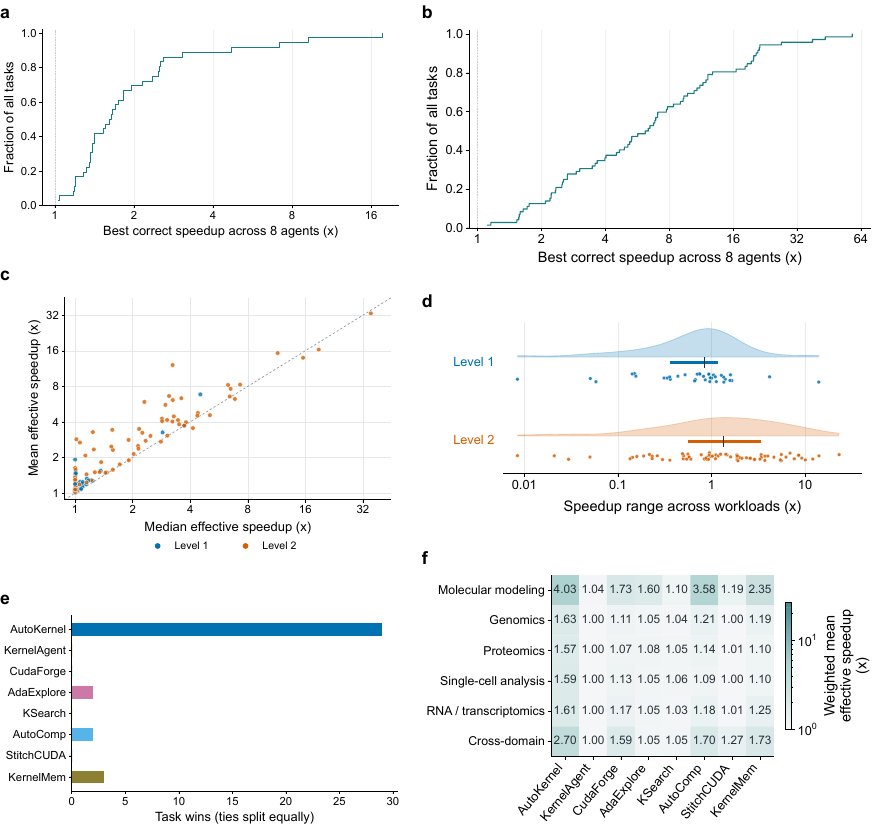}
    \captionsetup{font=footnotesize}
    \caption{\textbf{Task-level acceleration, workload sensitivity, and Level-1 domain performance.} \textbf{a,b}, Cumulative distributions of task-best correct speedups for Level~1 (\textbf{a}) and Level~2 (\textbf{b}). \textbf{c}, Mean versus median effective speedup across all eight agents for each task. \textbf{d}, Maximum minus minimum speedup across the three workloads for each task's overall winning candidate. \textbf{e}, Fastest-correct Level-1 task wins per agent (ties split equally). \textbf{f}, Level-1 weighted mean effective speedup by source biological domain (splitting a task's unit weight evenly across its source domains).}
    \label{fig:supp-task-distributions}
    \label{fig:supp-level1-wins-domains}
\end{figure}
\clearpage

\begin{figure}[p]
    \centering
    \includegraphics[width=430.000bp]{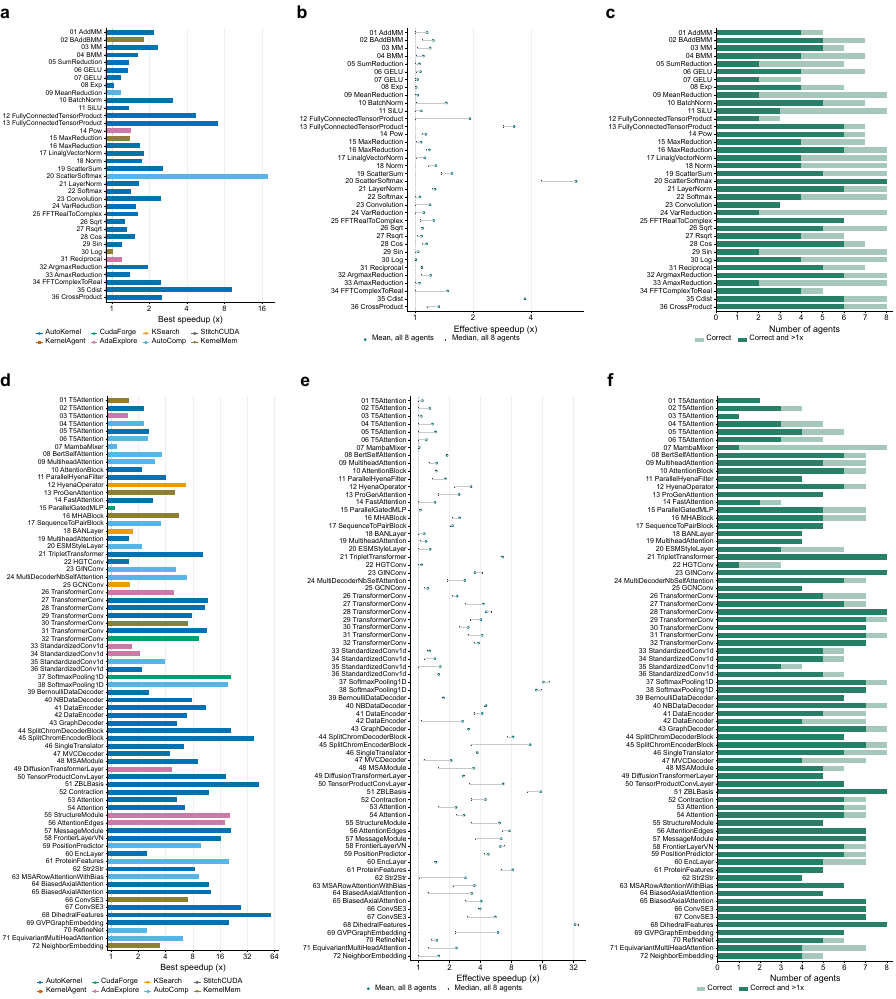}
    \captionsetup{font=footnotesize}
    \caption{\textbf{Per-task best speedup, typical effective performance, and passing-agent coverage.} \textbf{a,d}, Best correct speedup colored by winning agent (ties split visually) for Level~1 (\textbf{a}) and Level~2 (\textbf{d}). \textbf{b,e}, Mean and median effective speedup across all eight agents for Level~1 (\textbf{b}) and Level~2 (\textbf{e}). \textbf{c,f}, Total correct candidates and the subset achieving $>1\times$ for Level~1 (\textbf{c}) and Level~2 (\textbf{f}). Task indices distinguish repeated module families.}
    \label{fig:supp-task-results}
\end{figure}
\clearpage

\begin{figure}[p]
    \centering
    \includegraphics[width=430.000bp]{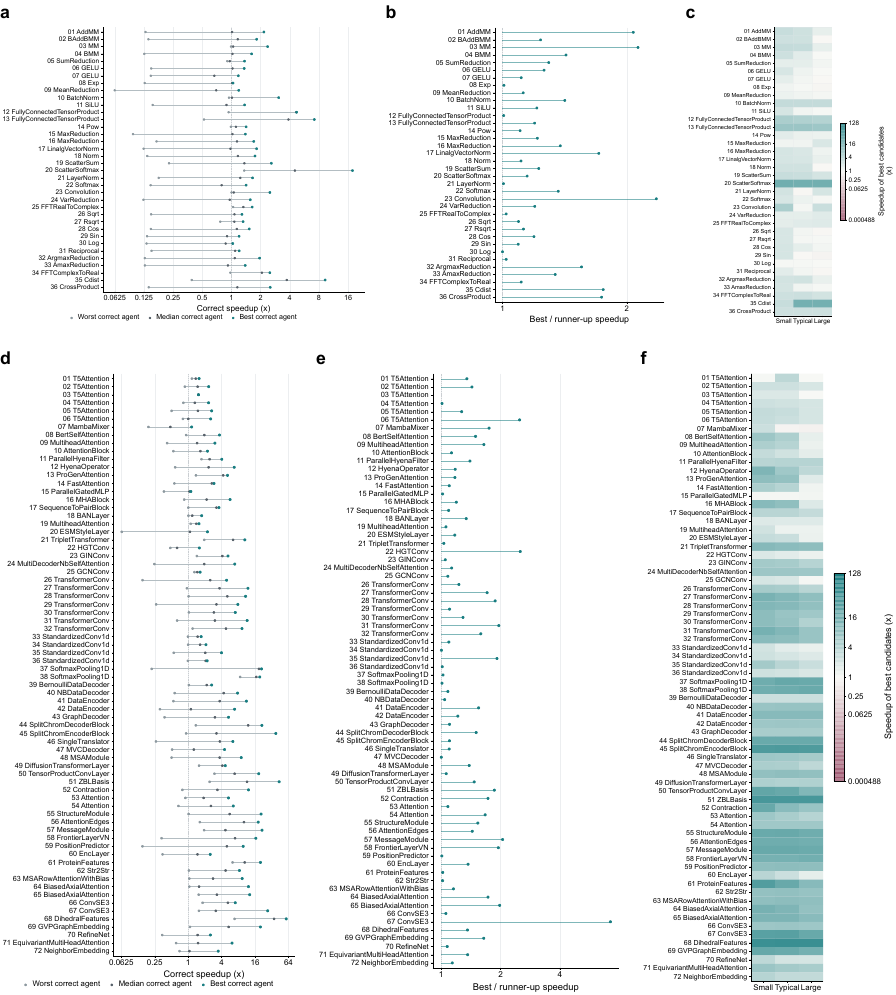}
    \captionsetup{font=footnotesize}
    \caption{\textbf{Within-task speedup spread across agents and workloads.} \textbf{a,d}, Minimum, median, and maximum speedups among passing agents for Level~1 (\textbf{a}) and Level~2 (\textbf{d}). \textbf{b,e}, Best-to-runner-up speedup ratio (shown whenever at least two agents pass) for Level~1 (\textbf{b}) and Level~2 (\textbf{e}). \textbf{c,f}, Small, Typical, and Large workload speedups for each task's overall winning candidate for Level~1 (\textbf{c}) and Level~2 (\textbf{f}).}
    \label{fig:supp-task-agent-workload-spread}
\end{figure}
\clearpage

\begin{figure}[p]
    \centering
    \includegraphics[width=420.000bp]{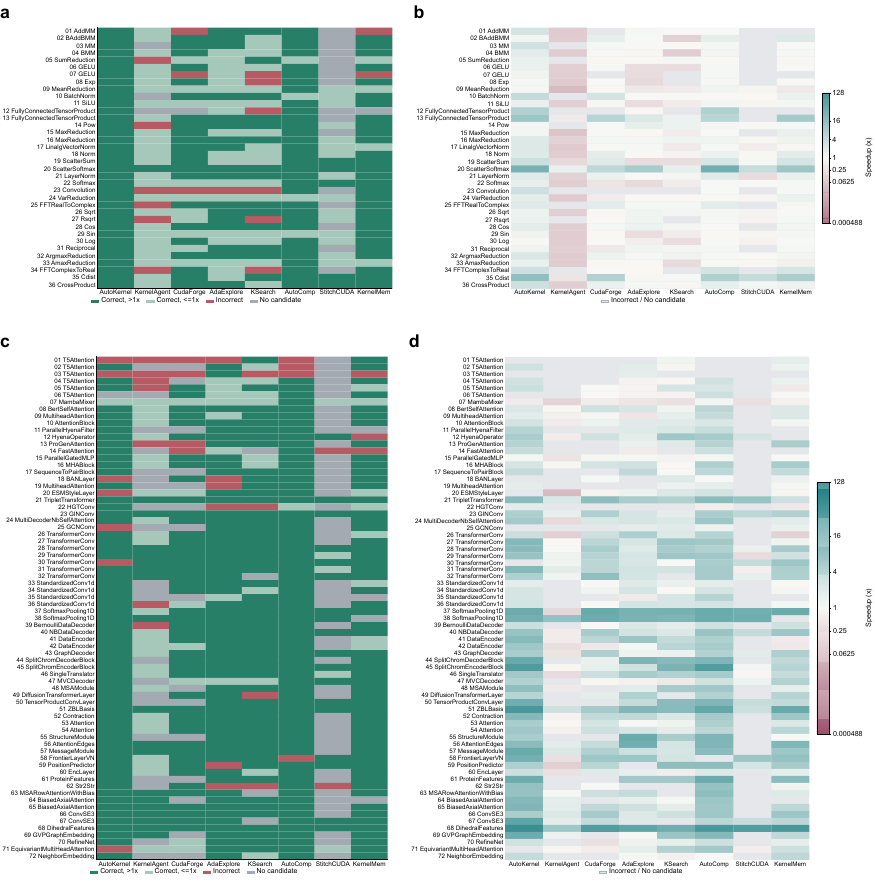}
    \captionsetup{font=footnotesize}
    \caption{\textbf{Per-agent, per-task outcome and speedup matrices.} \textbf{a,c}, Level~1 (\textbf{a}) and Level~2 (\textbf{c}) outcomes classified into Correct ($>1\times$), Correct ($\le 1\times$), Incorrect, and No candidate. \textbf{b,d}, Level~1 (\textbf{b}) and Level~2 (\textbf{d}) correct speedups for passing candidates on a shared color scale. Gray cells denote Incorrect or No candidate outcomes.}
    \label{fig:supp-candidate-outcomes}
    \label{fig:supp-candidate-speedups}
\end{figure}
\clearpage

\begin{figure}[p]
    \centering
    \includegraphics[width=430.000bp]{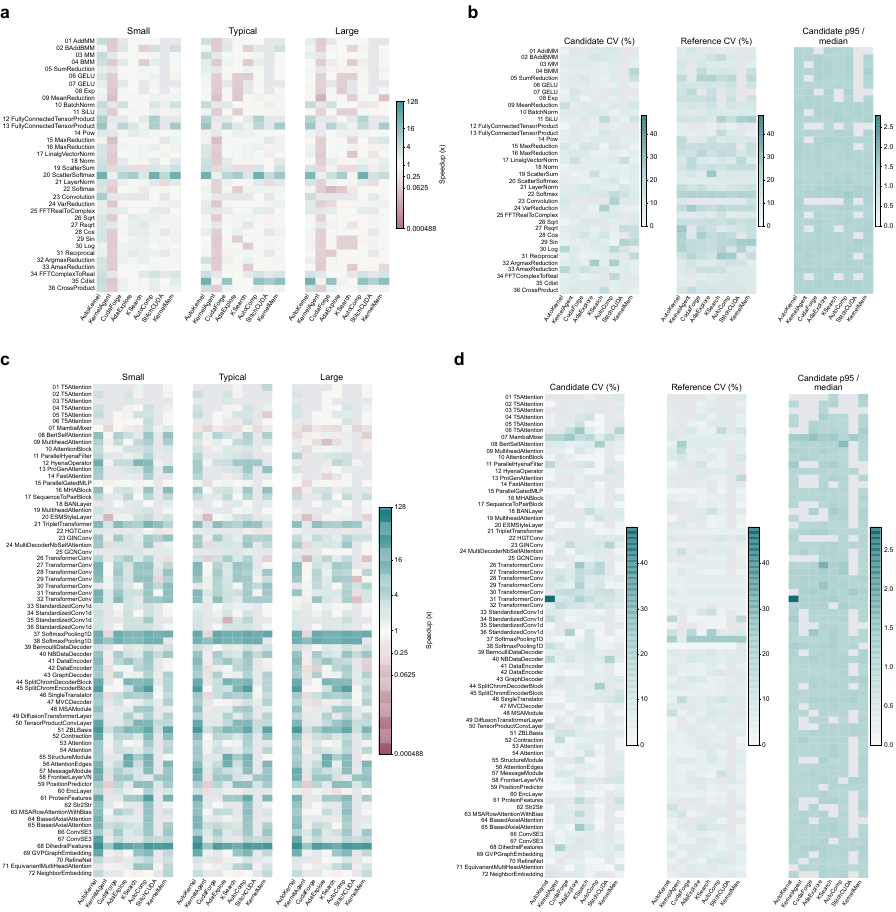}
    \captionsetup{font=footnotesize}
    \caption{\textbf{Workload-resolved speedups and within-run timing stability for every passing candidate.} \textbf{a,c}, Level~1 (\textbf{a}) and Level~2 (\textbf{c}) speedups across Small, Typical, and Large workloads. Gray cells have no valid timing. \textbf{b,d}, Level~1 (\textbf{b}) and Level~2 (\textbf{d}) timing stability matrices reporting the maximum across the three workload measurement blocks of candidate CV, reference CV, and candidate 95th-percentile-to-median latency ratio. Gray cells are unavailable.}
    \label{fig:supp-candidate-workloads}
    \label{fig:supp-timing-variability}
\end{figure}
\clearpage

\begin{figure}[p]
    \centering
    \includegraphics[width=325.973bp]{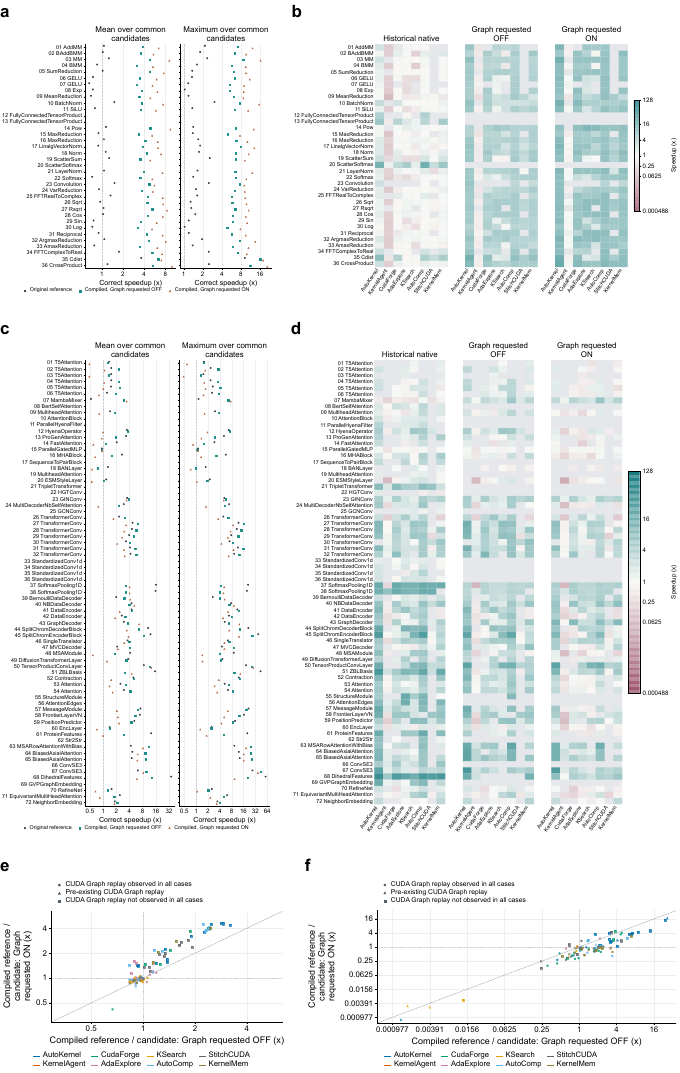}
    \captionsetup{font=footnotesize}
    \caption{\textbf{Speedup comparisons against community implementations and \texttt{torch.compile} baselines across CUDA Graph modes.} \textbf{a,c}, Task-level mean (left) and maximum (right) speedups over the common passing-candidate set against the community implementation and \texttt{torch.compile} references without and with CUDA Graphs enabled (labeled \emph{Graph requested OFF} and \emph{ON} in the plot) for Level~1 (\textbf{a}) and Level~2 (\textbf{c}). \textbf{b,d}, Candidate-level speedup matrices comparing each candidate against the community implementation (labeled \emph{Historical native} in the plot header) and against \texttt{torch.compile} references without and with CUDA Graphs for Level~1 (\textbf{b}) and Level~2 (\textbf{d}). Gray cells indicate unavailable comparisons. \textbf{e,f}, Compiled-candidate versus compiled-reference speedups without CUDA Graphs (horizontal) versus with CUDA Graphs (vertical) for Level~1 (\textbf{e}) and Level~2 (\textbf{f}). Markers indicate CUDA Graph capture status and dashed diagonals show parity.}
    \label{fig:supp-compiled-task-results}
    \label{fig:supp-compiled-candidate-results}
    \label{fig:supp-compiled-graph-modes}
\end{figure}
\clearpage

\begin{figure}[p]
    \centering
    \includegraphics[width=409.074bp]{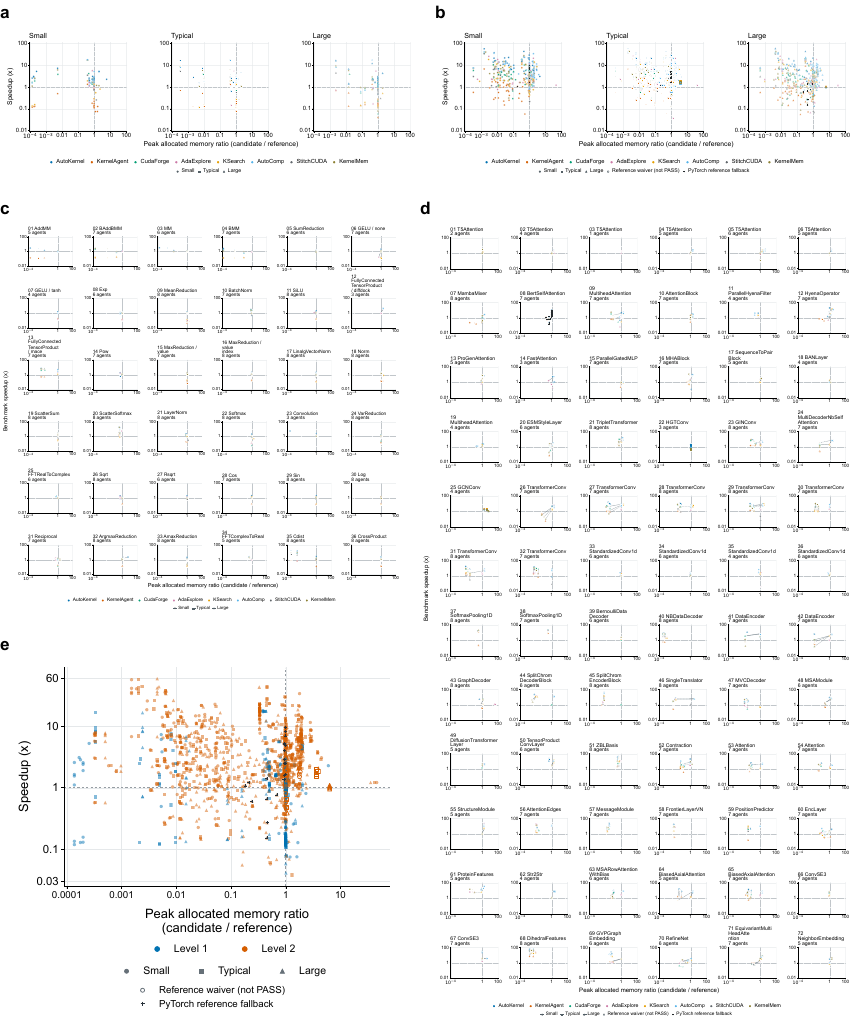}
    \captionsetup{font=footnotesize}
    \caption{\textbf{Joint distribution and task-wise frontiers of acceleration and peak allocated GPU memory.} \textbf{a,b}, Workload-level benchmark speedup versus candidate-to-reference peak allocated memory ratio for Level~1 (\textbf{a}) and Level~2 (\textbf{b}), colored by agent. \textbf{c,d}, Task-wise speedup and peak memory frontiers for Level~1 (\textbf{c}) and Level~2 (\textbf{d}). Points are colored by agent and shaped by workload, with lines connecting nondominated speed-memory points within each workload group. \textbf{e}, All 2,088 workload evaluations across 696 passing pairs (three workloads per pair), distinguishing track by color and workload scale by shape. Hollow markers in \textbf{b,d,e} mark recorded graph-reference validation caveats on MarsGT \texttt{HGTConv} and scPROTEIN \texttt{GCNConv} (labeled \emph{Reference waiver} in the legend) and plus markers denote DNABERT-2 \texttt{BertSelfAttention}'s upstream PyTorch fallback.}
    \label{fig:supp-memory-overview}
    \label{fig:supp-memory-by-task-l1}
    \label{fig:supp-memory-by-task-l2}
\end{figure}
\clearpage

\begin{figure}[p]
    \centering
    \includegraphics[width=414.879bp]{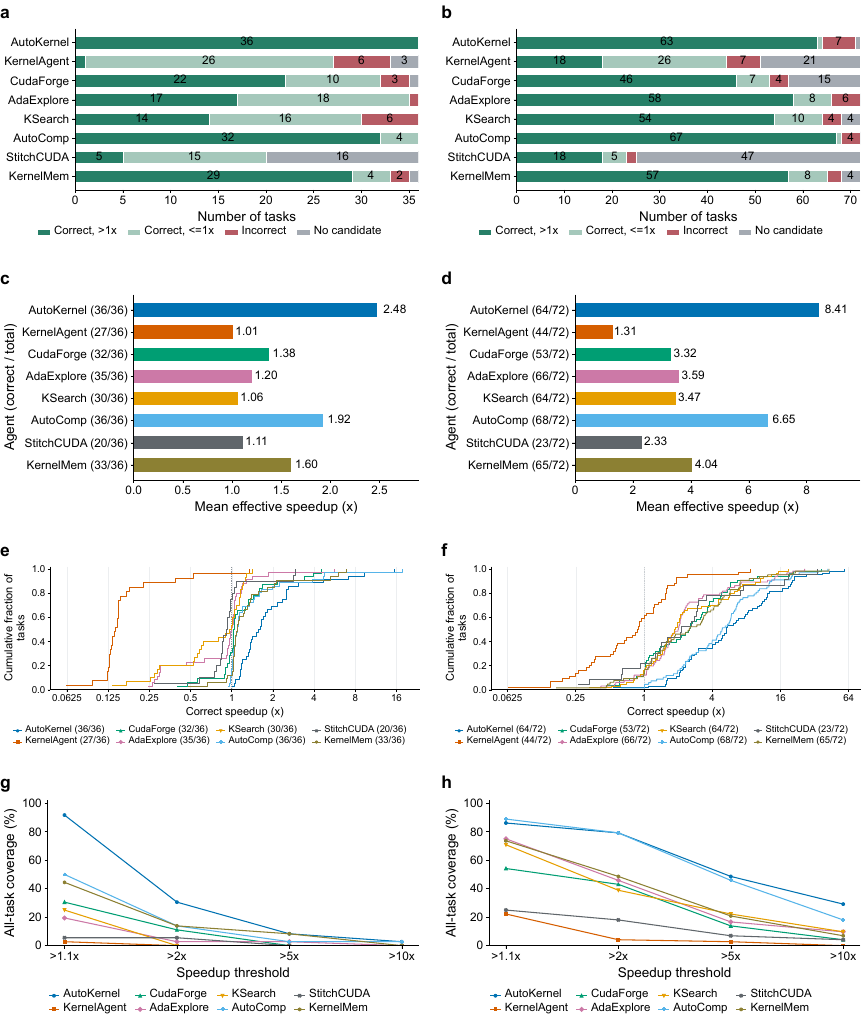}
    \captionsetup{font=footnotesize}
    \caption{\textbf{Per-agent outcome counts, mean effective speedups, and speedup distributions.} \textbf{a,b}, Raw outcome counts across all 36 Level-1 (\textbf{a}) and 72 Level-2 (\textbf{b}) tasks. \textbf{c,d}, Arithmetic mean effective speedup annotated with passing counts for Level~1 (\textbf{c}) and Level~2 (\textbf{d}). \textbf{e,f}, Empirical cumulative distribution functions (CDFs) of correct speedup over passing tasks for Level~1 (\textbf{e}) and Level~2 (\textbf{f}). Legends list correct and total counts. \textbf{g,h}, Fraction of all 36 Level-1 (\textbf{g}) and 72 Level-2 (\textbf{h}) tasks achieving a correct speedup strictly above each threshold.}
    \label{fig:supp-agent-outcomes-means}
    \label{fig:supp-agent-speedup-l1}
    \label{fig:supp-agent-speedup-l2}
\end{figure}
\clearpage

\begin{figure}[p]
    \centering
    \includegraphics[width=420.000bp]{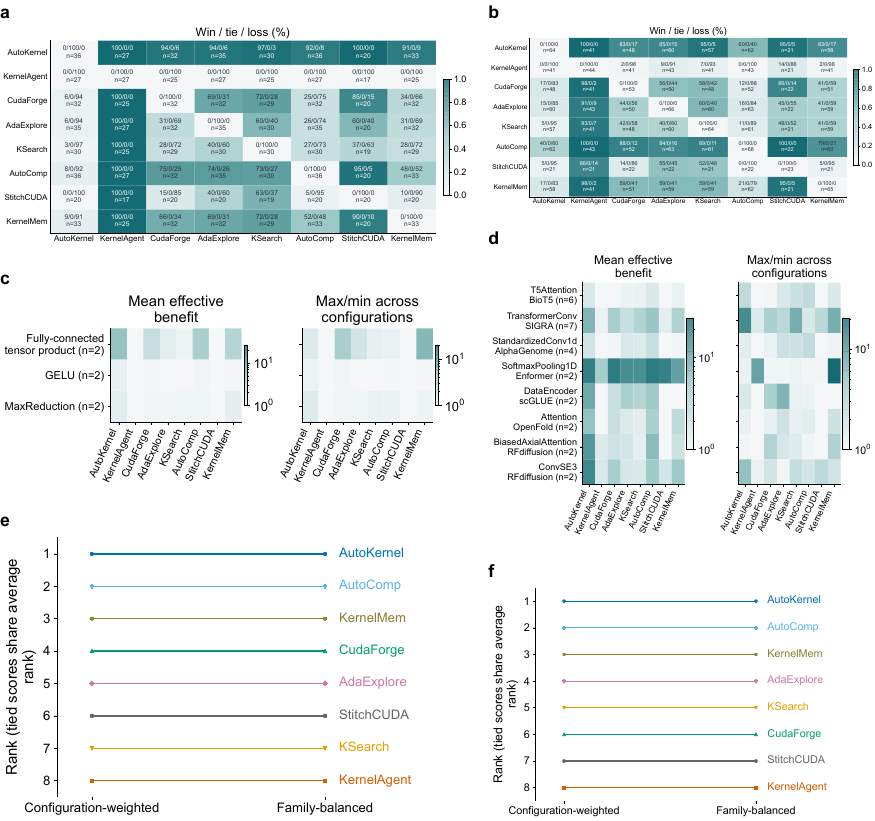}
    \captionsetup{font=footnotesize}
    \caption{\textbf{Pairwise agent comparisons, within-family spread, and weighting sensitivity.} Under each agent's official published budget: \textbf{a,b}, Head-to-head pairwise win, tie, and loss percentages and common-correct counts comparing every row agent against every column agent on shared passing tasks at Level~1 (\textbf{a}) and Level~2 (\textbf{b}). \textbf{c,d}, Mean effective speedup and maximum-to-minimum effective speedup ratios across tasks inside each multi-task Level-1 (\textbf{c}) and Level-2 (\textbf{d}) module family. \textbf{e,f}, Agent rank stability when all tasks receive equal weight versus when every module family receives equal weight (splitting family weight evenly across its tasks) at Level~1 (\textbf{e}) and Level~2 (\textbf{f}).}
    \label{fig:supp-pairwise-agents}
    \label{fig:supp-within-family}
    \label{fig:supp-family-weighting}
\end{figure}
\clearpage

\begin{figure}[p]
    \centering
    \includegraphics[width=420.000bp]{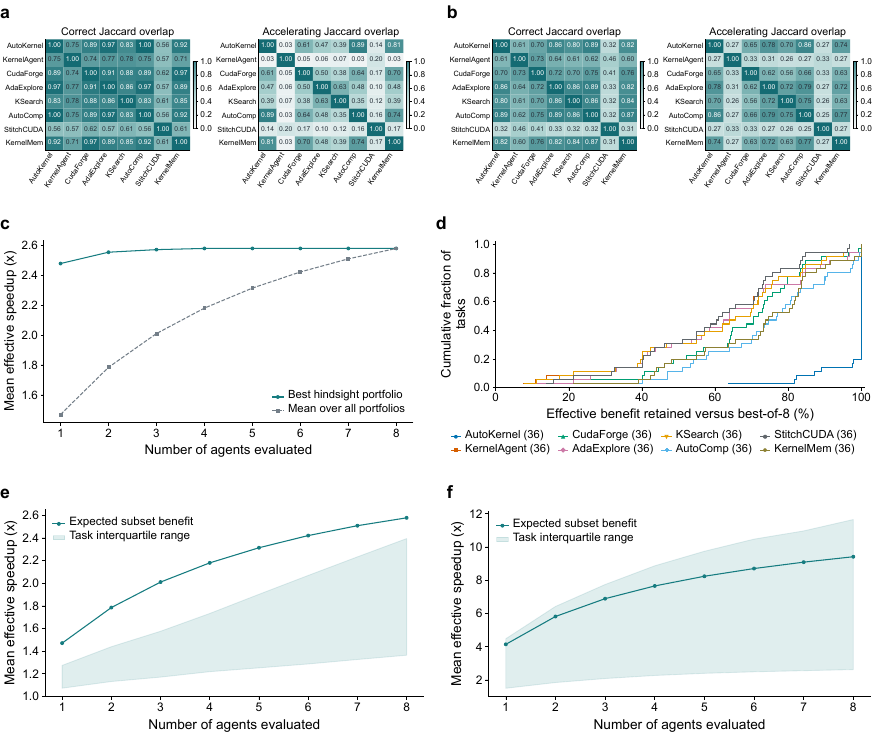}
    \captionsetup{font=footnotesize}
    \caption{\textbf{Agent task-coverage overlap and multi-agent portfolio gains.} \textbf{a,b}, Pairwise Jaccard similarity across Level~1 (\textbf{a}) and Level~2 (\textbf{b}), shown separately for passing correctness and for passing acceleration ($>1\times$). \textbf{c}, Level-1 best hindsight-selected and average portfolio effective speedup across subset sizes 1 to 8. \textbf{d}, Level-1 empirical CDF of each agent's effective speedup as a percentage of the per-task best-of-eight result. \textbf{e,f}, Expected portfolio effective speedup across subset sizes at Level~1 (\textbf{e}) and Level~2 (\textbf{f}). Shading denotes the task interquartile range across subset averages.}
    \label{fig:supp-coverage-complementarity}
    \label{fig:supp-portfolio-and-oracle}
\end{figure}
\clearpage

\begin{figure}[p]
    \centering
    \includegraphics[width=420.000bp]{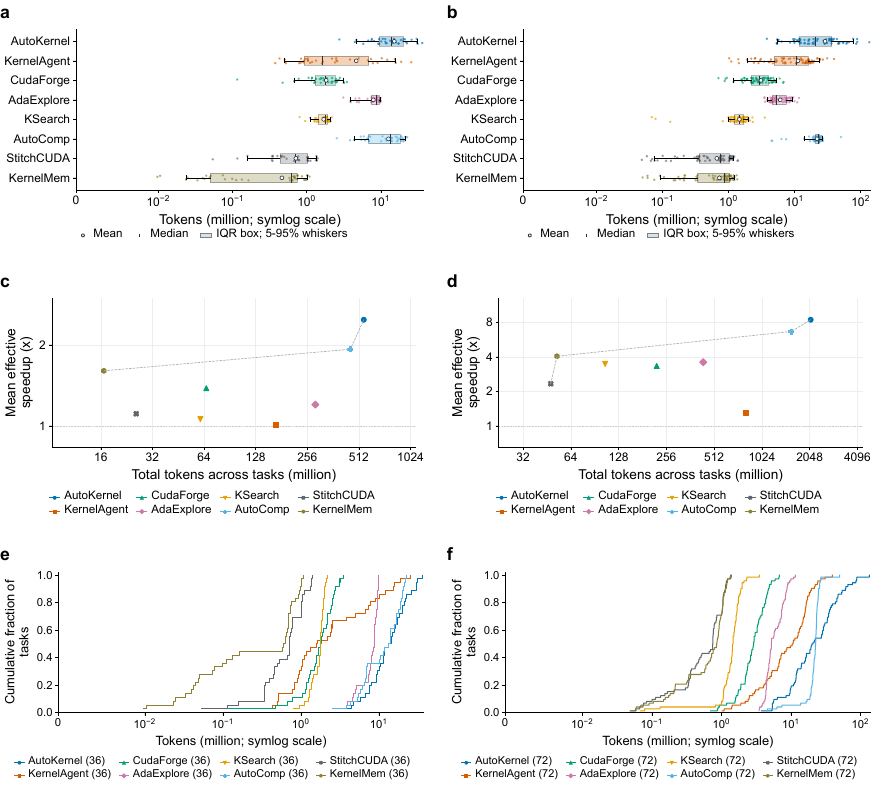}
    \captionsetup{font=footnotesize}
    \caption{\textbf{Per-task token effort and overall cost-performance trade-off.} \textbf{a,b}, Distribution of recorded input-plus-output tokens per task across Level~1 (\textbf{a}) and Level~2 (\textbf{b}). Circles show means, boxes and lines show interquartile ranges and medians, and whiskers span the 5th to 95th percentiles. \textbf{c,d}, Total tokens across all tasks versus mean effective speedup at Level~1 (\textbf{c}) and Level~2 (\textbf{d}), with dashed lines tracing the nondominated cost-performance frontier. \textbf{e,f}, Empirical CDFs of recorded input-plus-output tokens across all Level-1 (\textbf{e}) and Level-2 (\textbf{f}) runs for each agent.}
    \label{fig:supp-token-effort}
    \label{fig:supp-token-distributions}
\end{figure}
\clearpage

\begin{figure}[p]
    \centering
    \includegraphics[width=420.000bp]{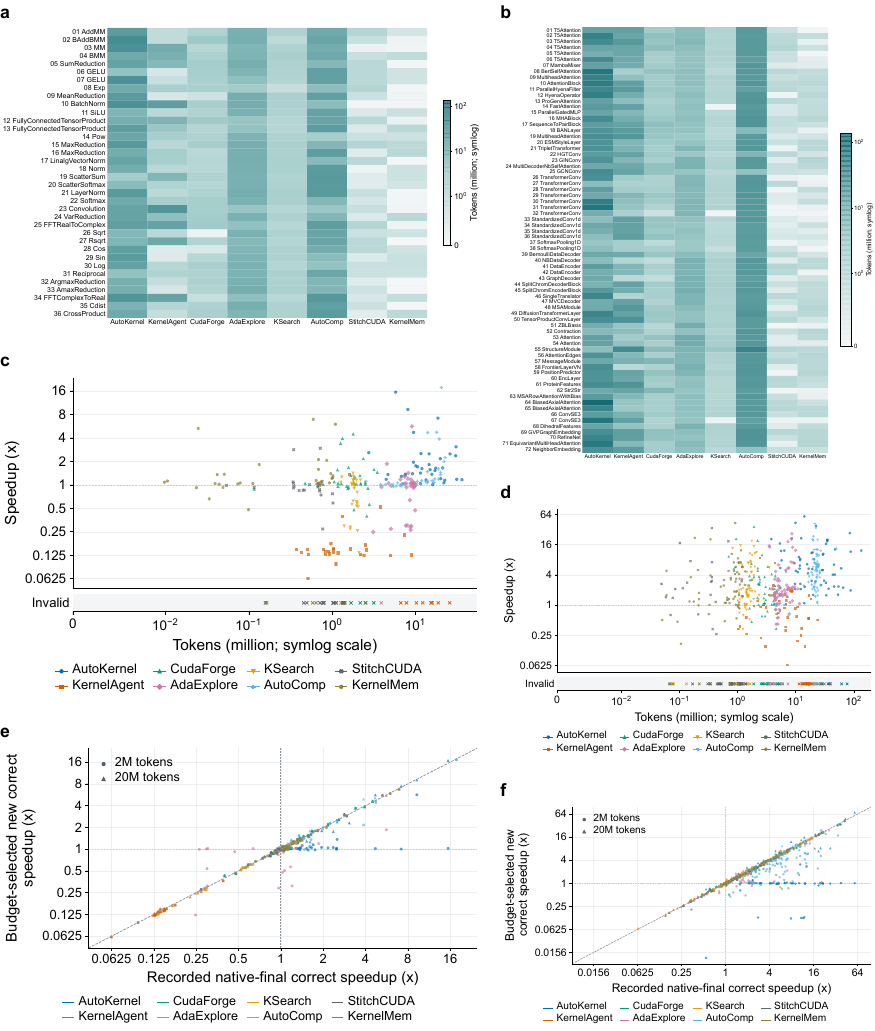}
    \captionsetup{font=footnotesize}
    \caption{\textbf{Pair-level token usage matrices, spend-versus-speedup scatter, and checkpoint fidelity.} \textbf{a,b}, Recorded input-plus-output tokens for every Level-1 (\textbf{a}) and Level-2 (\textbf{b}) agent-task run on a shared color scale. \textbf{c,d}, Recorded tokens versus final correct speedup in Level~1 (\textbf{c}) and Level~2 (\textbf{d}). Failing runs are plotted in the lower categorical strip. \textbf{e,f}, Passing 2M- and 20M-token retrospective checkpoints compared against each pair's full official-budget final speedup at Level~1 (\textbf{e}) and Level~2 (\textbf{f}).}
    \label{fig:supp-token-matrix}
    \label{fig:supp-effort-benefit-pairs}
\end{figure}
\clearpage

\begin{figure}[p]
    \centering
    \includegraphics[width=420.000bp]{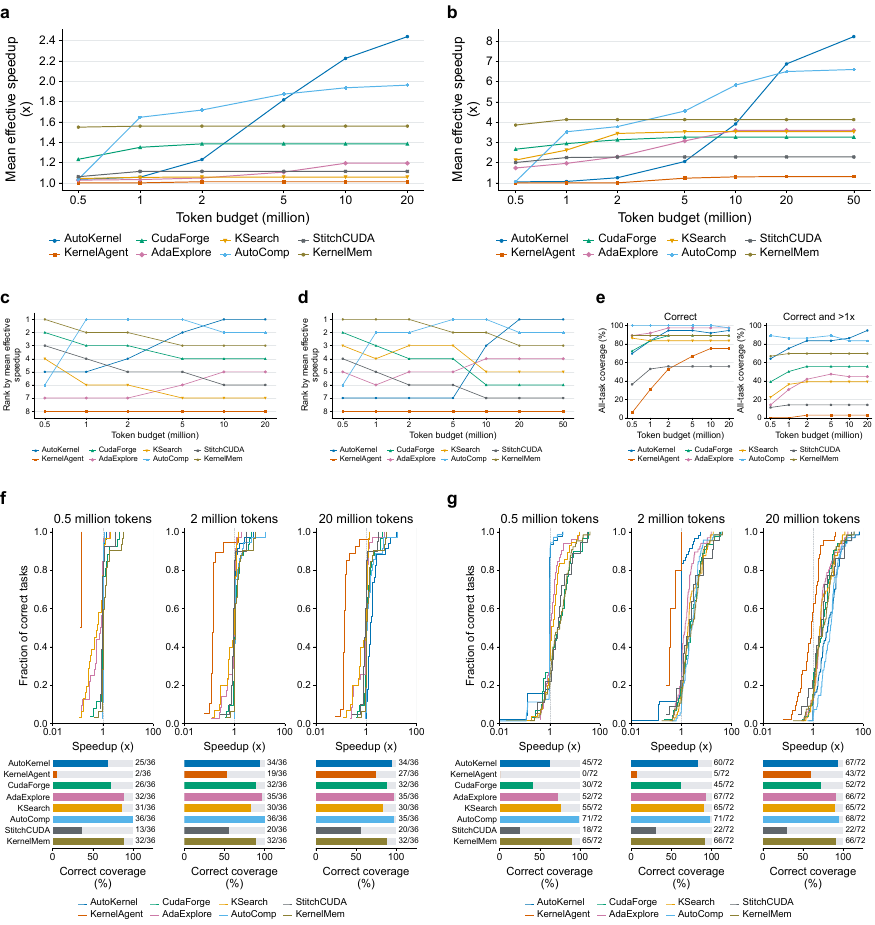}
    \captionsetup{font=footnotesize}
    \caption{\textbf{Retrospective equal-token-budget performance, rankings, coverage, and speedup distributions.} \textbf{a,b}, Mean effective speedup across cumulative token caps for Level~1 (\textbf{a}) and Level~2 (\textbf{b}). \textbf{c,d}, Corresponding agent rank trajectories (average tied ranks) for Level~1 (\textbf{c}) and Level~2 (\textbf{d}). \textbf{e}, Fractions of all 36 Level-1 tasks passing correctness and achieving $>1\times$ speedup at each retrospective token cap. \textbf{f,g}, Empirical CDFs conditioned on passing correctness at 0.5M, 2M, and 20M tokens for Level~1 (\textbf{f}) and Level~2 (\textbf{g}). Lower strips report passing fractions.}
    \label{fig:supp-budget-benefit-ranks}
    \label{fig:supp-budget-coverage-l1}
    \label{fig:supp-budget-distributions}
\end{figure}
\clearpage

\begin{figure}[p]
    \centering
    \includegraphics[width=420.000bp]{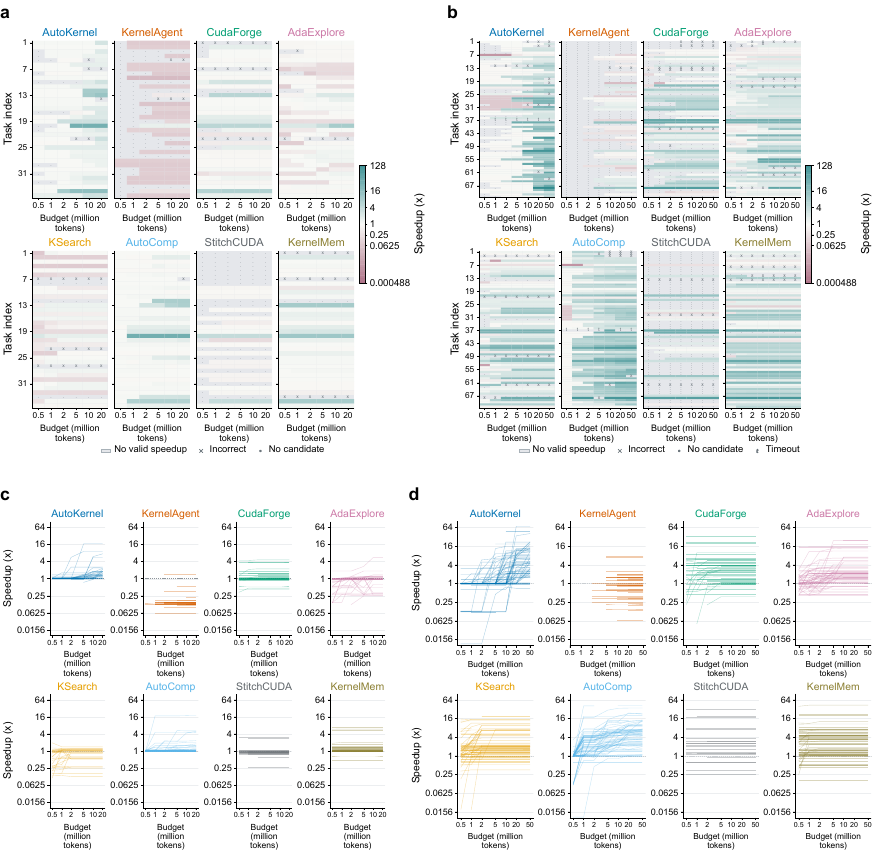}
    \captionsetup{font=footnotesize}
    \caption{\textbf{Budget-resolved outcome matrices and pair-level speedup trajectories.} \textbf{a,b}, Level~1 (\textbf{a}) and Level~2 (\textbf{b}) outcomes across cumulative token caps for every agent and task. Gray markers denote no eligible candidate (dot), incorrect (\texttt{x}), or timeout (\texttt{t}). \textbf{c,d}, Individual agent-task speedup trajectories across token budgets for Level~1 (\textbf{c}) and Level~2 (\textbf{d}), breaking lines at missing or failing checkpoints.}
    \label{fig:supp-budget-pair-outcomes}
    \label{fig:supp-budget-pair-trajectories}
\end{figure}
\clearpage

\begin{figure}[p]
    \centering
    \includegraphics[width=420.000bp]{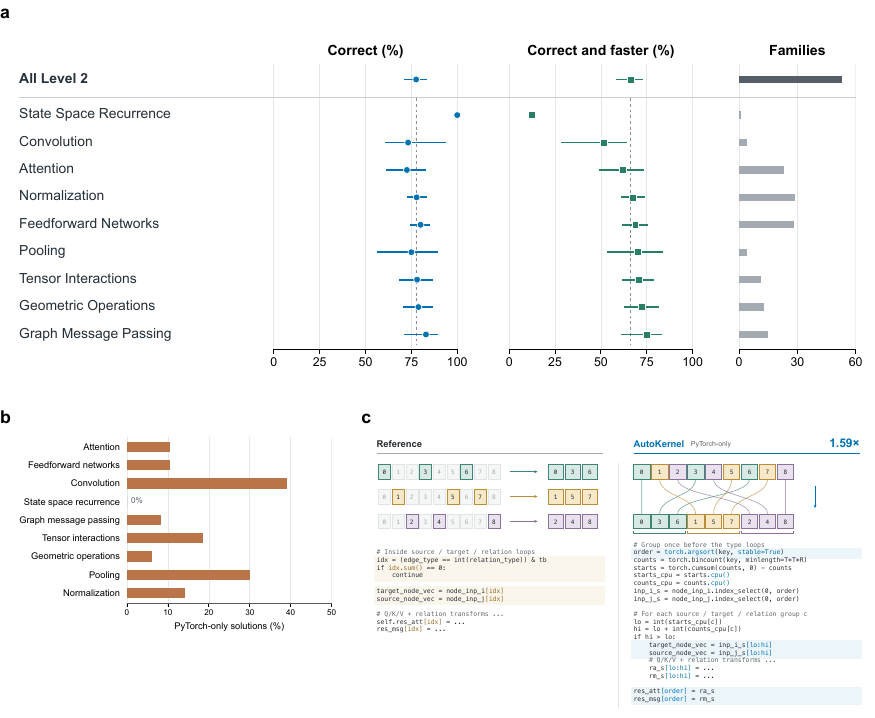}
    \captionsetup{font=footnotesize}
    \caption{\textbf{Level-2 computational taxonomy outcomes and PyTorch-only implementation routes.} \textbf{a}, Correctness and accelerating ($>1\times$) rates over all 576 runs by overlapping taxonomy category, with 95\% family-cluster bootstrap intervals (20,000 draws; dashed lines show overall averages; gray bars show family counts). \textbf{b}, Fraction of all 447 passing Level-2 candidates implemented solely with restructured PyTorch operations (56 of 447, or 12.5\% overall). \textbf{c}, PyTorch-only algorithmic restructuring on MarsGT \texttt{HGTConv}, comparing the community implementation (repeated mask construction and gathers inside nested source-type, target-type, and relation-type loops) against AutoKernel's PyTorch-only solution (one-time edge grouping into contiguous slices followed by output-order restoration), achieving $1.59\times$ whole-forward speedup under the recorded graph-reference validation caveat.}
    \label{fig:supp-taxonomy-outcomes}
    \label{fig:supp-pytorch-implementation-example}
\end{figure}
\clearpage

\begin{figure}[p]
    \centering
    \includegraphics[width=340.000bp]{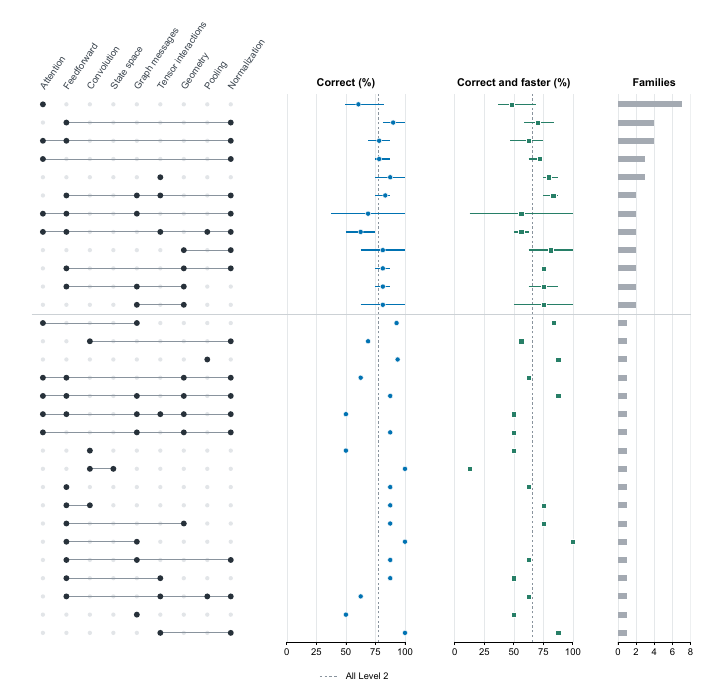}
    \captionsetup{font=footnotesize,width=340.000bp}
    \caption{\textbf{Level-2 outcomes partitioned across all 30 mutually exclusive computational combinations.} Rows partition all 72 tasks and 53 families, showing correctness and accelerating ($>1\times$) rates with family-cluster bootstrap intervals for multi-family combinations (above the horizontal divider) and family counts on the right.}
    \label{fig:supp-exact-outcomes}
\end{figure}
\clearpage

\begin{figure}[p]
    \centering
    \includegraphics[width=383.432bp]{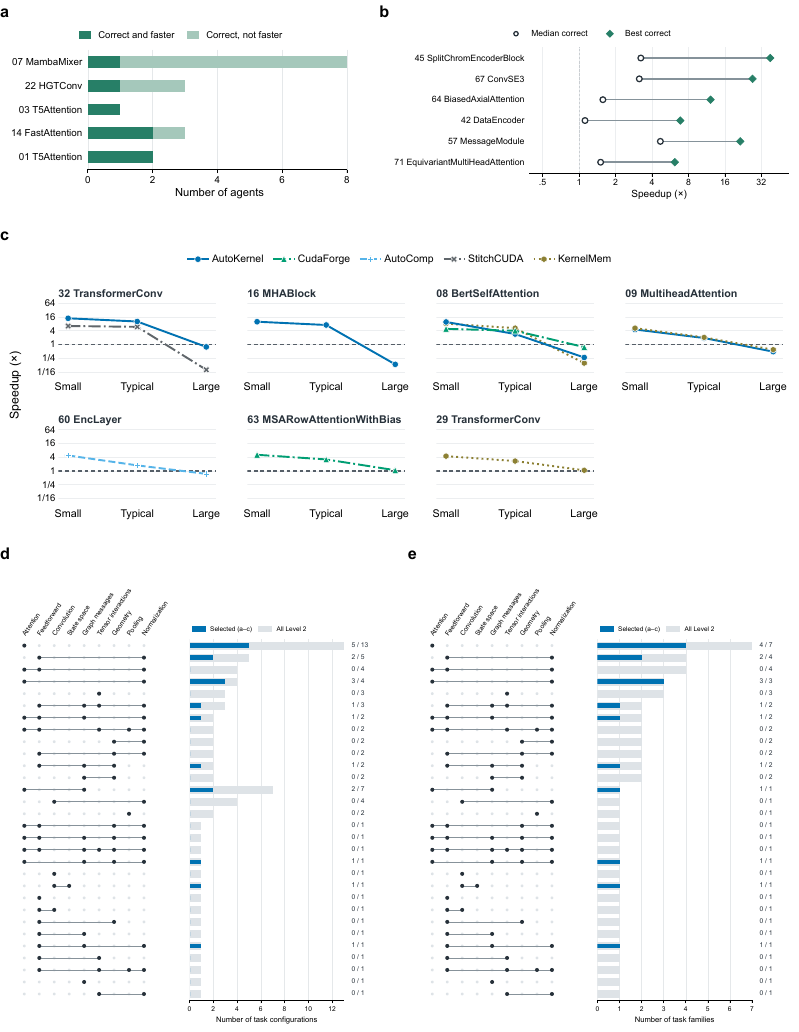}
    \captionsetup{font=footnotesize}
    \caption{\textbf{Diagnostic screens for heterogeneous Level-2 outcomes and their taxonomy composition.} \textbf{a}, All five tasks where at most two of eight agents achieve $>1\times$ speedup (total correct bars with accelerating dark segments). \textbf{b}, All six tasks where best correct speedup is at least $4\times$ the median correct speedup. \textbf{c}, All 11 passing candidates (across seven tasks) achieving at least a $4\times$ speedup on one workload and at most $1.10\times$ on another across Small, Typical, and Large workloads. \textbf{d}, Computational taxonomy breakdown of the 18 of 72 tasks selected by the union of the three screens in panels \textbf{a} to \textbf{c}. \textbf{e}, Corresponding 16 of 53 module families across the 30 mutually exclusive label combinations (blue: selected; gray: full Level-2 suite).}
    \label{fig:supp-relative-screens}
    \label{fig:supp-relative-taxonomy}
\end{figure}
\clearpage

\begin{figure}[p]
    \centering
    \includegraphics[width=420.000bp]{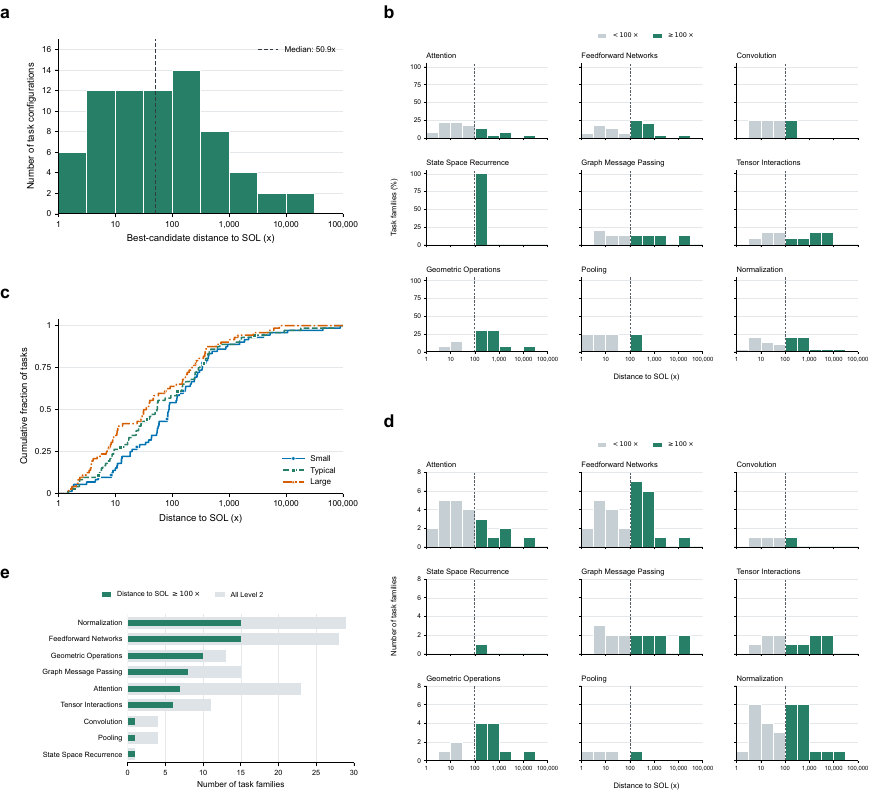}
    \captionsetup{font=footnotesize}
    \caption{\textbf{Task-level, workload-specific, and category-wise Distance to H100 SOL.} \textbf{a}, Distribution of minimum three-workload geometric-mean Distance to SOL across all 72 Level-2 tasks (median $50.9\times$). \textbf{b}, Normalized family-level histograms across all 53 families per overlapping computational category on common logarithmic bins. Dashed vertical lines and green bars highlight Distance to SOL $\ge 100\times$. \textbf{c}, Small, Typical, and Large workload CDFs evaluated on the same 72 selected best candidates. \textbf{d}, Unnormalized family-count companion to panel \textbf{b} using identical logarithmic bins and the $100\times$ threshold across all 128 overlapping category memberships from the 53 module families. \textbf{e}, Selected ($\ge 100\times$) versus total families per overlapping category (23 of 53 families and 30 of 72 tasks selected overall).}
    \label{fig:supp-sol-configurations}
    \label{fig:supp-sol-taxonomy}
    \label{fig:supp-sol-taxonomy-counts}
\end{figure}
\clearpage